\documentclass{article}

\usepackage{PRIMEarxiv}

\usepackage[utf8]{inputenc} % allow utf-8 input
\usepackage[T1]{fontenc}    % use 8-bit T1 fonts
\usepackage{hyperref}       % hyperlinks
\usepackage{url}            % simple URL typesetting
\usepackage{booktabs}       % professional-quality tables
\usepackage{amsfonts}       % blackboard math symbols
\usepackage{nicefrac}       % compact symbols for 1/2, etc.
\usepackage{microtype}      % microtypography
\usepackage{lipsum}
\usepackage{fancyhdr}       % header
\usepackage{graphicx}       % graphics
\graphicspath{{media/}}     % organize your images and other figures under media/ folder

\newcommand{\Mvol}{\ensuremath{M_{\mathrm{vol}}}}
\newcommand{\MvolAct}{\ensuremath{M_{\mathrm{vol}}^{\mathrm{act}}}}

\newcommand{\Mact}{\ensuremath{M_{\mathrm{act}}}}

\newcommand{\Msess}{\ensuremath{M_{\mathrm{sess}}}}      % session pattern
\newcommand{\Mrhy}{\ensuremath{M_{\mathrm{daily}}}}        % daily rhythm
\newcommand{\MsessAct}{\ensuremath{M_{\mathrm{sess}}^{\mathrm{act}}}}
\newcommand{\MrhyAct}{\ensuremath{M_{\mathrm{daily}}^{\mathrm{act}}}}

\newcommand{\Mprofile}{M_{\mathrm{profile}}}
\newcommand{\Mtraj}{M_{\mathrm{traj}}}
\newcommand{\MtrajAct}{M_{\mathrm{traj}}^{\mathrm{act}}}

\newcommand{\MprofileAct}{M_{\mathrm{profile}}^{\mathrm{act}}}

\newcommand{\Mstr}{\ensuremath{M_{\mathrm{tempo}}}}   % tempo and timing = session pattern + daily rhythm

\newcommand{\MstrAct}{M_{\mathrm{tempo}}^{\mathrm{act}}}

\newcommand{\Fvol}{\ensuremath{{F_{\mathrm{vol}}}}}

\newcommand{\FvolAct}{\ensuremath{F_{\mathrm{vol}}^{\mathrm{act}}}}
\newcommand{\Fact}{\ensuremath{F_{\mathrm{act}}}}

\newcommand{\Ftemp}{\ensuremath{F_{\mathrm{org}}}}   % temporal organization = session pattern + daily rhythm
\newcommand{\FtempAct}{\ensuremath{F_{\mathrm{org}}^{\mathrm{act}}}}

\newcommand{\Fstr}{\ensuremath{F_{\mathrm{tempo}}}}

\newcommand{\Fres}{F_{\mathrm{resp}}}

\newcommand{\Fsess}{\ensuremath{F_{\mathrm{sess}}}}      % session pattern
\newcommand{\Frhy}{\ensuremath{F_{\mathrm{daily}}}}        % daily rhythm
\newcommand{\FsessAct}{\ensuremath{F_{\mathrm{sess}}^{\mathrm{act}}}}
\newcommand{\FrhyAct}{\ensuremath{F_{\mathrm{daily}}^{\mathrm{act}}}}
\newcommand{\Fprofile}{F_{\mathrm{profile}}}
\newcommand{\Ftraj}{F_{\mathrm{traj}}}
\newcommand{\FtrajAct}{F_{\mathrm{traj}}^{\mathrm{act}}}

\newcommand{\FprofileAct}{F_{\mathrm{profile}}^{\mathrm{act}}}

\DeclareUnicodeCharacter{2264}{\ensuremath{\leq}}

\usepackage{graphicx}%
\usepackage{multirow}%
\usepackage{amsmath,amssymb,amsfonts}%
\usepackage{amsthm}%
\usepackage{mathrsfs}%
\usepackage[title]{appendix}%
\usepackage{xcolor}%
\usepackage{textcomp}%
\usepackage{manyfoot}%
\usepackage{booktabs}%
\usepackage{algorithm}%
\usepackage{algorithmicx}%
\usepackage{algpseudocode}%
\usepackage{listings}%

\usepackage{longtable}
\usepackage{booktabs}
\usepackage{array}
\usepackage{array}%

\usepackage{booktabs}
\usepackage{tabularx}
\usepackage{array}
\usepackage{booktabs}
\usepackage{graphicx}
\usepackage{booktabs}
\usepackage{enumitem}

\usepackage{threeparttable}
\usepackage{multirow}
\usepackage{xltabular}
\usepackage{booktabs}

\providecommand{\resizebox}[3]{#3}

\usepackage{xcolor}
\usepackage{soul}
\definecolor{blueish}{HTML}{0446b8}
\definecolor{magentish}{HTML}{dfa8e0}
\definecolor{greenish}{HTML}{a1d99b}
\definecolor{reddish}{HTML}{FBB4AE}

\title{Online behavioral change and perceived psychosocial well-being experiences for the adult population in Germany and France during the COVID-19 pandemic lockdown}
\author{
  Mohammad Belal\thanks{Equal contribution.} \\
  Department of Computer Science \\
  Aalto University \\
  Espoo, Finland \\
  \And
  Anna Kaygorodova\footnotemark[1] \\
  Department of Computer Science \\
  University of Exeter \\
  Exeter, United Kingdom \\
  \And
  Denis Bonnay \\
  Department of Philosophy \\
  Paris Nanterre University \\
  Nanterre, France \\
  \AND
  Marcos Oliveira \\
  Vrije Universiteit Amsterdam \\
  University of Exeter \\
  Amsterdam, Netherlands \\
  \And
  Juhi Kulshrestha \\
  Department of Computer Science \\
  Aalto University \\
  Espoo, Finland \\
}

\begin{document}
\maketitle

\begin{abstract}
The COVID-19 pandemic disrupted daily life and increased reliance on digital technologies for work, communication, and leisure. Previous research has documented deteriorating psychosocial well-being during the pandemic, yet it remains unclear how specific changes in digital behavior were associated with these outcomes.
This study examined changes in online behavior during the COVID-19 pandemic and investigated how changes in usage volume, session patterns, daily rhythms, and behavioral response patterns were associated with psychosocial well-being.
We analyzed longitudinal desktop and mobile digital trace data to examine within-person changes between corresponding periods in 2019 and 2020. Changes in volume, tempo and timing (session patterns, daily rhythms) were assessed both overall and across activity categories for two observation periods: the first lockdown and the broader COVID year. Behavioral responses to the first lockdown were further characterized through response trajectories and profiles. Associations with psychosocial well-being measures, including mental health, financial strain, sleep impact, and loneliness, were examined separately for each device using regression models controlling for sociodemographics.
Both usage volume and temporal organization changed during the first lockdown compared with 2019, with tempo and timing explaining additional variance beyond usage volume. Changes in volume showed limited associations with psychosocial outcomes, although increased desktop usage was associated with greater loneliness ($\beta=.127$, 95\% CI $[0.038, 0.217]$, $P=.005$, $N=794$). Increased mobile effective active hours were associated with greater mental health impact ($\beta=.751$, 95\% CI $[0.362, 1.140]$, $P_{\mathrm{FDR}}<.001$, N=238), financial strain ($\beta=.288$, 95\% CI $[0.065, 0.511]$, $P_{\mathrm{FDR}}=.023$, N=234), and negative sleep impact ($\beta=.643$, 95\% CI $[0.224, 1.062]$, $P_{\mathrm{FDR}}=.005$, N=140). Behavioral response dynamics revealed associations between lower financial strain and greater post-peak return in mobile gaming ($\beta=-0.279$, 95\% CI $[-0.464,-0.094]$, $P_{\mathrm{FDR}}=.045$, $N=200$), and between greater financial strain and a later peak in mobile shopping ($\beta=.305$, 95\% CI $[0.102,0.508]$, $P_{\mathrm{FDR}}=.045$, $N=233$). Country-specific analyses revealed additional associations.
Our findings suggest that screen time alone provides an incomplete account of the relationship between online behavior and psychosocial well-being. Temporal organization provided additional explanatory information beyond overall usage volume, while associations with psychosocial outcomes varied across devices, activities, and behavioral response patterns. Persistent changes in online activity were not consistently associated with poorer well-being, highlighting the importance of considering how behavior is organized and evolves. Although evaluated during the COVID-19 lockdowns, the proposed framework could also be applied to other disruptions of everyday routines to examine behavioral adaptation and its relationship with psychosocial well-being.
\end{abstract}

% keywords can be removed

\section{Introduction}

The COVID-19 pandemic and associated lockdown restrictions disrupted everyday routines, changing how people worked, communicated, accessed information, and used digital technologies \cite{Feldmann2020,Ohme2020,Wiciak2022,Liu2023,Katsumata2022,Sun2020}. Beyond these changes in daily activities, the pandemic created substantial psychological and social challenges. These disruptions affected psychosocial well-being, contributing to mental health difficulties, financial strain, sleep problems, and loneliness \cite{Huckins2020,Zhang2020,Kopila2021,Lu2022,Lakhan2020,Kovacs2021,Ernst2022,Kocevska2020,Marelli2020,Awao2022,Zhao2023,Winter2026,Alhomsi2023}.

These simultaneous disruptions provide an opportunity to examine how changes in digital behavior are associated with individuals' psychosocial experiences. 
Such changes can appear in two dimensions of digital behavior: \textit{usage volume}, which refers to the time people spend online overall or on particular activities; and \textit{temporal organization}, which refers to how that time is distributed across sessions and hours of the day, and how it evolves over the weeks after a disruption.
The same increases in volume, for example, can reflect longer sessions, more frequent but shorter interactions, activity spread across more hours of the day, or a rise that fades within a few weeks.
% 
% I find this following sentences a bit obvious?
% These changes may also vary in their magnitude, timing, and persistence across individuals. 
However, most studies of digital behavior and well-being have mainly focused on volume, which leaves open whether well-being during the lockdown related to how much people used digital technologies or to how that use was organized.

%gap 1 1) understanding lockdown self-reported experiences in combination with 1)

Research on digital technology use and psychosocial well-being during the pandemic has examined self-reported digital media use~\cite{Kopila2021,Lu2022,Kovacs2021,Awao2022,Jiang2025,Zhao2023}, passively recorded smartphone activity~\cite{Huckins2020}, and usage of specific communication applications~\cite{Wetzel2021}. Studies based on self-reports can provide insights into individuals' technology use and psychosocial experiences, but the survey responses may be subject to recall bias and offer limited detail on actual usage patterns. In contrast, passive records can capture usage patterns  but often focus on particular devices, applications, or aspects of usage, providing a less complete picture of how digital activity is organized across different activities and devices. Consequently, it remains unclear how changes in usage volume and structure of organization relate to psychosocial experiences during lockdown, particularly whether usage structure provides additional explanatory information after accounting for changes in overall and activity-specific usage volume.

%gap2 2)heterogeneous response 

Over the course of the pandemic, people changed their daily routines \cite{Murray2021}, movement patterns \cite{Luong2023}, sleep \cite{Luong2024}, and technology use \cite{Pahayahay2020}. Some of these changes, such as those in information seeking \cite{bento_evidence_2020}, were short-lived, while changes in working arrangements and shopping habits were expected to persist \cite{salon_potential_2021}. These findings highlight differences in how behavioral changes emerge and evolve over time. Examining these behavioral changes also requires considering individuals' pre-disruption behaviors, as the same level of digital activity during lockdown may represent a substantial increase for one individual but little change for another. Comparing behavior with pre-pandemic baselines therefore allows changes to be assessed relative to individuals' habitual usage patterns. Moreover, individuals with similar average changes in digital activity may follow different trajectories, such as a sharp but temporary increase or a smaller increase sustained over several weeks. Approaches focusing primarily on usage volume or average changes between observation periods may overlook these differences in behavioral adaptation. It therefore remains unclear whether the magnitude, timing, and persistence of individual digital behavioral changes are associated with psychosocial experiences during the lockdown.

\subsection{Contributions and Impact}

In this work, we investigate how psychosocial well-being during the pandemic was associated with changes in the volume and temporal organization of digital behavior. We use longitudinal, passively collected URL- and app-level digital traces from desktop and mobile devices in Germany and France, covering 2019 and 2020, linked to self-reported psychosocial well-being (PSW) experiences following the first COVID-19 lockdown. Our work makes two main contributions: one methodological and one empirical. 

First, we propose a framework to measure changes in usage volume and temporal organization, both overall and within activity categories, relative to each individual's pre-disruption baselines. We capture two components of temporal organization: \textit{tempo and timing}, which describe how time is distributed across sessions and hours of the day; and \textit{response dynamics}, which describe how the change in that time unfolds over the weeks after a disruption. With this framework, we can estimate how strongly psychosocial well-being is associated with changes in the time people spend online and in how they organize that time, and with how these changes unfold.

Second, we quantify changes in usage volume and temporal organization during the first COVID-19 lockdown and across the broader COVID-year period (February--December 2020). We examine how these changes relate to four psychosocial well-being outcomes: perceived mental health, financial strain, sleep impact, and loneliness. For each outcome, we assess how much additional variance changes in tempo and timing explain beyond changes in overall usage volume. We also estimate the association of each measure with each outcome separately for desktop and mobile use. Finally, we test whether these outcomes are associated with response dynamics after the first lockdown, such as a brief spike in online activity or a smaller increase that lasted several weeks.

Our results show that changes in total time online capture only part of the relationship between psychosocial well-being and digital behavior. We found that changes in overall usage volume showed few associations with well-being, but changes in tempo and timing added explanatory information. %, particularly on mobile devices. 
On mobile devices, for example, an increase in the spread of activity across the day was associated with greater mental-health impact, financial strain, and sleep impact. 
Likewise, the response dynamics after lockdown onset also added information beyond changes in usage volume. 
For instance, a greater return of mobile gaming to pre-lockdown levels was associated with lower financial strain, whereas, in France, a similar return of desktop information seeking was associated with greater loneliness. 
In contrast, changes in the volume of these activities showed no such associations.

These findings imply that changes in the temporal organization of online activity carry information about well-being beyond usage volume, and that studies or monitoring tools relying on screen time alone may miss how individuals respond to disruptions. In particular, our findings on response dynamics caution against interpreting a return to pre-disruption usage as a recovery in well-being. More broadly, our work expands the question of how much time people spend online to include how they adapt their digital routines when daily life is disrupted.

% \newpage

% \begin{verbatim}
% - Usage volume
% - Temporal organization
%     - Tempo and timing  
%     - Response dynamics  
%         - Response trajectory
%         - Response profiles
% \end{verbatim}

% - Usage volume
% - Temporal organization
%     - Within-day organization
%     - Across-week response
%         - Response trajectory
%         - Response profiles

\section{Methods}  % Level 1 Heading

\subsection{Study Design}
\label{study_design}

We conducted a longitudinal observational study that combined passively collected digital activity traces from 2019 and 2020 with survey measures of perceived psychosocial well-being among internet users in Germany and France. We used a within-person design: for each participant, we compare their online behavior with their previous behavior across different baselines.

Psychosocial well-being was assessed through surveys administered between mid-May and September 2020, covering four outcomes: perceived mental-health impact, financial strain, sleep impact, and loneliness (see Section \ref{psw}).

\subsection{Participants}

Participants were internet users in Germany and France. Recruitment and data collection were managed by Bilendi GmbH, a General Data Protection Regulation (GDPR)-compliant panel provider. Participants were drawn from an existing panel of internet users who had already installed tracking software on their devices. Bilendi also programmed and administered the surveys, inviting eligible participants by email. Participation was voluntary, and informed consent was obtained for both digital tracking and survey participation. Participants received compensation ranging from €1 to €3 per month, depending on the number of devices tracked, along with additional compensation for completing surveys, calculated at the panel provider's standard rate of €6 per hour.  The exchange rate at the time of the study was about 1€=\$1.08 USD.

The analytic samples after applying the exclusion criteria described below are reported in the Data Cleaning and Preprocessing section, and their sociodemographic composition is presented in Table~\ref{tab:data_overview_pooled}B.

\begin{table*}[!t]
\centering
\small
\setlength{\tabcolsep}{4pt}
\renewcommand{\arraystretch}{0.95}
\caption{Overview of the digital trace dataset and sociodemographic
composition of the analytic sample. Categorized active time is the
proportion of total active time assigned to an activity type.}
\label{tab:data_overview_pooled}

\resizebox{\textwidth}{!}{%
\begin{tabular}{lrrrr}
\toprule
\multicolumn{5}{l}{\textbf{A. Digital trace data}} \\
\midrule
& \multicolumn{2}{c}{\textbf{Desktop}} & \multicolumn{2}{c}{\textbf{Mobile}} \\
\cmidrule(lr){2-3}\cmidrule(lr){4-5}
& \textbf{2019} & \textbf{2020} & \textbf{2019} & \textbf{2020} \\
\midrule
Activity records            & 83,565,550 & 118,038,753 & 16,823,656 & 22,648,317 \\
Categorized active time (\%) & 80.6 & 80.5 & 73.8 & 76.4 \\
Unique users                & 971 & 1,439 & 551 & 822 \\
\midrule
\multicolumn{5}{l}{\textbf{B. Analytic sample after exclusion criteria}} \\
\midrule
& \multicolumn{2}{c}{\textbf{First lockdown}} & \multicolumn{2}{c}{\textbf{COVID year}} \\
\cmidrule(lr){2-3}\cmidrule(lr){4-5}
& \textbf{Desktop} & \textbf{Mobile} & \textbf{Desktop} & \textbf{Mobile} \\
\midrule
\multicolumn{5}{l}{\textit{Gender, N (\%)}} \\
\quad Female & 409 (50.9) & 115 (48.3) & 437 (50.1) & 174 (48.3) \\
\quad Male   & 395 (49.1) & 123 (51.7) & 436 (49.9) & 186 (51.7) \\
\multicolumn{5}{l}{\textit{Age group, N (\%)}} \\
\quad 18--30 & 124 (15.4) & 44 (18.5) & 139 (15.9) & 67 (18.6) \\
\quad 31--45 & 223 (27.7) & 89 (37.4) & 244 (28.0) & 144 (40.0) \\
\quad 46--60 & 309 (38.4) & 78 (32.8) & 330 (37.8) & 107 (29.7) \\
\quad 61+    & 148 (18.4) & 27 (11.3) & 160 (18.3) & 42 (11.7) \\
\bottomrule
\end{tabular}}
\end{table*}

\subsection{Data Collection}

Panelists had consented to the installation of tracking software on their desktop computers, mobile devices, or both. Through this software, the panel provider supplied fine-grained traces of visited URLs and, for mobile devices, of app usage, including the time of each visit and its duration. For desktop users the traces consisted of URL-level records, while for mobile users both URL-level and application-level records were available.
Across 2019 and 2020 we recorded 241,076,276 activity records: 201,604,303 from desktop devices and 39,471,973 from mobile devices (Table~\ref{tab:data_overview_pooled}A). The records cover 651,822 unique web domains and 21,774 unique mobile apps. In 2019 the data comprised 971 desktop and 551 mobile users, and in 2020 1,439 desktop and 822 mobile users.

\subsubsection{Data Cleaning and Preprocessing}

To ensure sufficient data for extracting meaningful changes in online usage behavior, analyses were restricted to participants with adequate activity in both 2019 and 2020. An active day was defined as a calendar day containing at least one visit. Separate activity thresholds were applied to desktop and mobile devices, with stricter thresholds for mobile data, as mobile usage tends to be more frequent \cite{Kaewpradit2025}.

For both observation periods (see Section~\ref{statistical_analysis}), participants were required to be active on approximately one-third of days for desktop and two-thirds for mobile in both 2019 and 2020. For the first-lockdown analysis, these thresholds were applied to the entire observation window, resulting in 804 desktop users (366 in Germany and 438 in France) and 238 mobile users (130 in Germany and 108 in France). For the broader COVID-year analysis (February--December 2020), participants were required to meet the corresponding monthly thresholds in at least three months of each year, resulting in 873 desktop users (399 in Germany and 474 in France) and 360 mobile users (191 in Germany and 169 in France). Among retained participants, median activity coverage in 2020 was 267 active days on desktop and 302 active days on mobile in Germany, compared with 271 active days on desktop and 261 active days on mobile in France.

\subsubsection{Data Enrichment}
\label{data_enrichment}
To understand how engagement changed across activities, we categorized domains, subdomains, and mobile apps into a common activity taxonomy comprising seven categories: entertainment, games, social communication, information seeking, productivity, shopping, and hedonic activity, drawing on prior research \cite{Belal2026}. Approximately 74--81\%  of total active time could be assigned to these categories (Table~\ref{tab:data_overview_pooled}A; see Table \ref{semantic_category} in Multimedia Appendix for category definitions and examples). 

\subsection{Ethical Considerations}

Data were collected through a European panel provider (Bilendi GmbH) that complies with GDPR. Participants gave informed consent to both the survey and the collection of their browsing traces and could withdraw their consent at any time, during or after the study. To protect participants' privacy, the panel provider anonymized the browsing data before transfer by removing directly identifying information such as email addresses and usernames. The data were stored and analyzed exclusively on secure university servers, accessible only to the research team. To support reproducibility and further research on internet use and well-being, we will make the aggregated data and analysis code openly available upon acceptance.

\subsection{Measures From Questionnaires}
\label{psw}

Psychosocial well-being (PSW) was assessed using survey responses collected between mid-May and September 2020. We examined four self-reported psychosocial well-being outcomes: perceived mental-health impact, financial strain, sleep impact, and loneliness (see Table~4 in Multimedia Appendix for details). Mental-health impact was assessed using the statement ``My mental health has suffered a lot from the lockdown period'', rated on a 10-point agreement scale. Financial strain was measured using the question ``Which of the following best describes the impact of the lockdown on your personal finances?'', with five ordered response categories ranging from negative to positive financial impact. Sleep impact was assessed using the question ``During lockdown, did you sleep well?'' on a 10-point scale, while loneliness was measured using the statement ``I felt lonely'' on a five-point agreement scale. Responses were recoded where necessary so that higher values consistently indicated poorer psychosocial well-being.

\subsection{Measures from Online Traces Data}
\label{measures}

\begin{table*}[!t]
\centering
\footnotesize
\setlength{\tabcolsep}{5pt}
\renewcommand{\arraystretch}{1.2}

\caption{Overview of behavioral feature families, their corresponding regression models, and measures derived from digital traces. Usage volume and tempo and timing capture changes between corresponding periods in 2019 and 2020, while behavioral responses describe changes following lockdown onset. Arrows indicate the corresponding regression models. All features were also constructed for seven activity categories: entertainment, games, social communication, information seeking, productivity, shopping, and hedonic activity.}

\label{tab:feature_overview}

\begin{tabular}{@{}p{0.32\textwidth}p{0.62\textwidth}@{}}

\toprule
\textbf{Feature family $\rightarrow$ Model} &
\textbf{Measures and interpretation} \\
\midrule

\multicolumn{2}{@{}l}{\textbf{1. Usage volume ($\Fvol$)}} \\
\addlinespace[2pt]

$\Fvol \rightarrow \Mvol$ &
Active time per active day, measuring the amount of digital activity. \\

\midrule

\multicolumn{2}{@{}l}{\textbf{2. Temporal organization ($\Ftemp$)}} \\
\addlinespace[3pt]

\multicolumn{2}{@{}l}{\hspace{1em}\textit{2.1 Tempo and timing ($\Fstr$)}} \\
\addlinespace[2pt]

\hspace{2em}\textbf{Session patterns}

\hspace{2em}$\Fsess \rightarrow \Msess$ &
Average session duration, brief check-ins per active day, and session-duration variability. Sessions use inactivity thresholds of 30 minutes (desktop) and 15 minutes (mobile). \\

\addlinespace

\hspace{2em}\textbf{Daily rhythm}

\hspace{2em}$\Frhy \rightarrow \Mrhy$ &
Effective active hours, measuring the spread of activity across 24 hours (range 1--24), and nighttime share, measuring the proportion of activity between 00:00 and 05:59. \\

\addlinespace[5pt]

\multicolumn{2}{@{}l}{\hspace{1em}\textit{2.2 Behavioral response dynamics   ($\Fres$)}} \\
\addlinespace[2pt]

\hspace{2em}\textbf{Response trajectories}

\hspace{2em}$\Ftraj \rightarrow M_{\mathrm{traj}}$ &
Peak magnitude (largest absolute deviation), time to peak (week of peak response), late displacement (mean signed deviation in the final two complete weeks), and post-peak return (proportion of peak deviation no longer present). \\

\addlinespace

\hspace{2em}\textbf{Response profiles}

\hspace{2em}$\Fprofile \rightarrow \Mprofile$ &
Categorical response patterns: limited or transient responses, persistent increases, and persistent decreases. \\

\bottomrule
\end{tabular}

\vspace{2mm}
\begin{minipage}{0.96\textwidth}
\footnotesize
\textit{Note.} Activity-specific versions of the features were analyzed using the corresponding activity-specific regression models. Further details on feature construction and transformations are provided in the Multimedia Appendix.
\end{minipage}

\end{table*}

We constructed features from URL- and app-level traces to characterize changes in digital behavior across two main families: usage volume ($\Fvol$) and temporal organization ($\Ftemp$) (see Table 2). Temporal organization was further divided into two categories: tempo and timing ($\Fstr$), covering session patterns ($\Fsess$) and daily rhythm ($\Frhy$); and behavioral responses ($\Fres$), covering response trajectories ($\Ftraj$) and response profiles ($\Fprofile$). Usage volume, tempo and timing captured differences between corresponding observation periods in 2019 and 2020. In contrast, behavioral responses described how activity changed over the weeks following lockdown onset (22 March in Germany and 17 March in France), relative to the pre-lockdown baseline (1 February until lockdown onset). All features were calculated separately for each participant and device.

\subsubsection{Usage volume ($\Fvol$)}
Overall usage volume was measured as total active time per active day, calculated by dividing cumulative active time by the number of days with activity. To reduce right skew and express differences as relative changes, active time (in seconds) was log-transformed using $\log(1+x)$. For each participant, device, and observation period, behavioral change was calculated as the difference between the 2020 and 2019 log-transformed values, $\Delta x = \log(1+x_{2020}) - \log(1+x_{2019})$, where a change of $0.1$ corresponds to approximately a 10\% increase in active time per active day. The resulting changes were then standardized (z-scored) separately for each device and observation period (more details in \ref{features_creation} in Multimedia Appendix ).

\subsubsection{Temporal organization ($\Ftemp$)}
\begin{figure}[!p]
\centering
\includegraphics[width=\textwidth]{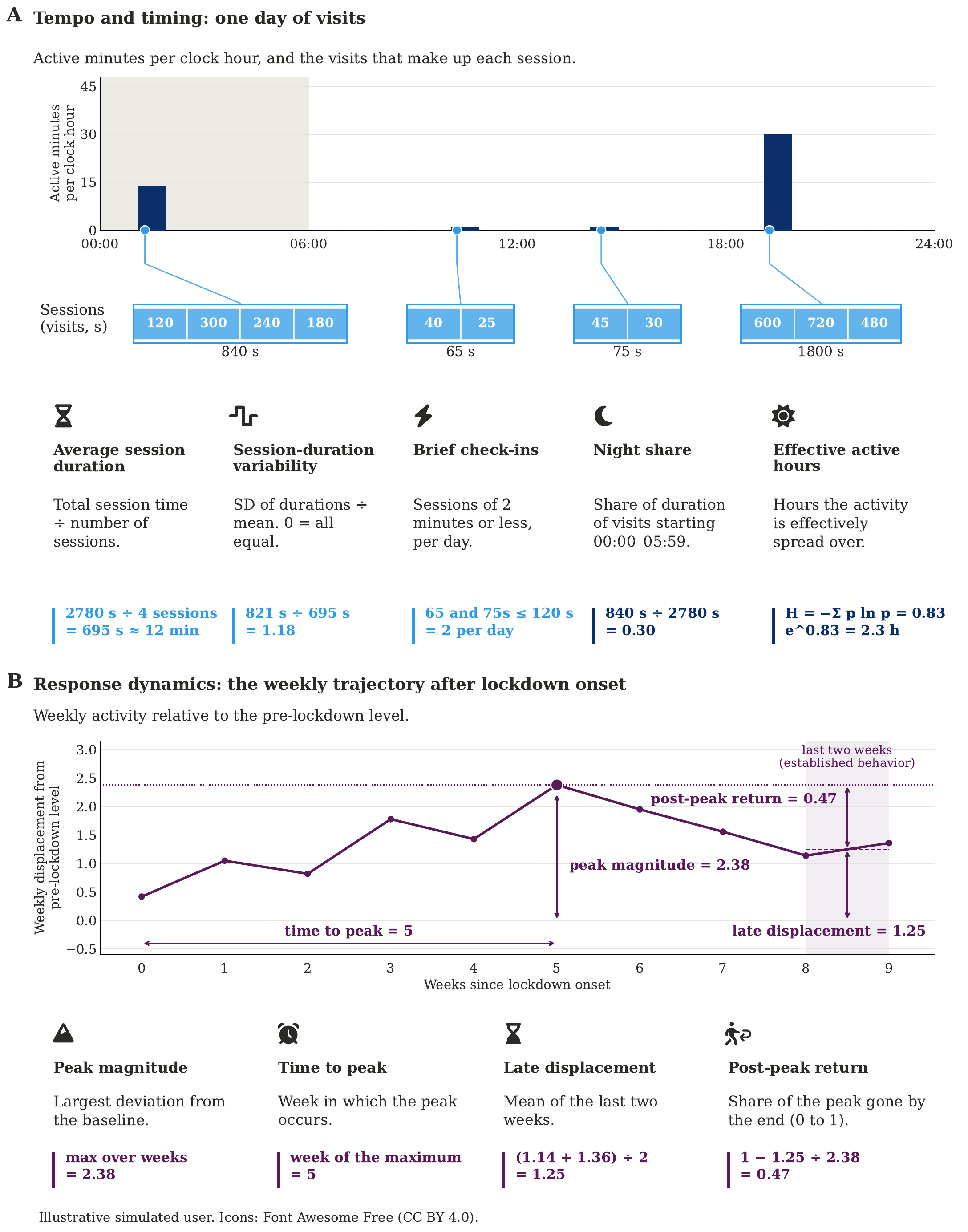}
\caption{\textbf{How the temporal organization features are constructed, illustrated data.}
\textbf{(A)}~Tempo and timing features from one day of visits. \emph{Top:} active minutes per clock hour (gray: night, 00:00--05:59). \emph{Bottom:} the day's sessions (runs of visits less than 30/15~minutes apart), each with its start time and duration, split into visits in seconds (not to scale). Each feature's calculation is shown below it.
\textbf{(B)}~Response dynamics from the weekly trajectory of activity after lockdown onset, as displacement from the seasonality-adjusted pre-lockdown level; the last two weeks are shaded. Post-peak return is $1-\text{late displacement}/\text{peak magnitude}$.
Values are illustrative. Definitions: Section~\ref{measures} in methods and Multimedia Appendix~\ref{features_creation}.}
\label{fig:feature-construction}
\end{figure}

Beyond changes in usage volume, we examined how online activity was organized over time (see Figure~\ref{fig:feature-construction}). %{fig:behavioral_response_metrics}). 
This included two aspects: tempo and timing ($\Fstr$), which describe patterns of activity within days, and behavioral response dynamics   ($\Fres$), which capture how activity changed over the weeks following lockdown onset.

\subsubsubsection{Tempo and timing ($\Fstr$)}
We characterize tempo and timing using two sets of features: session patterns ($\Fsess$), describing the duration, frequency, and variability of activity sessions, and daily rhythm ($\Frhy$), describing when and how widely activity was distributed across the day.

\textbf{Session pattern ($\Fsess$)}
Drawing on previous research on engagement and habitual technology use \cite{Lassila2026,Oulasvirta2011,wang2025lonely}, we constructed three features to describe how online activity was organized into sessions: average session duration, brief check-ins per active day, and session-duration variability.
Sessions were identified by grouping consecutive visits, with a new session starting after a gap of at least 30 minutes on desktop or 15 minutes on mobile \cite{google,Bonneux2022}. Brief check-ins were defined as short sequences of activity lasting no more than two minutes, with gaps of at most five seconds between
visits. Session-duration variability measured how much the duration of individual sessions varied, calculated as the standard deviation of session durations divided by their mean (coefficient of variation).
As for usage volume, each feature was computed separately for 2019 and 2020 and entered the models as the change between the two years. Average session duration and brief check-ins were log-transformed ($\log(1+x)$) before calculating the changes to capture relative rather than absolute changes. The coefficient of variation was not log-transformed, as its values were generally between 0 and 1 in our data, and the change was calculated directly from its original values. All changes were standardized (z-scored) as described above (see \ref{features_creation} in the Multimedia Appendix for further details).

\textbf{Daily rhythm ($\Frhy$)}
Building on research examining temporal patterns of digital behavior \cite{wang2025lonely,Schnauber_Stockmann2023}, we constructed two measures of when during the day people were active. Night share was the proportion of active time attributed to visits beginning between 00:00 and 05:59. Effective active hours were calculated as the exponential of the Shannon entropy of active-time shares across the 24 hours of the day, following the effective-number formulation \cite{Hill1973}; activity spanning an hour boundary was split across the hours it covered. Effective active hours therefore range from 1 (all activity in a single clock hour) to 24 (activity spread evenly across the day), with higher values indicating that active time was distributed more evenly across a larger number of clock hours (see Figure 1 and multimedia appendix \ref{feature_rhythm} for details). As for the other features, each measure was computed separately for 2019 and 2020 and entered the models as the change between the two years. Because both measures are bounded (night share between 0 and 1, effective active hours between 1 and 24), they were not log-transformed; their changes were taken as plain differences (2020 minus 2019, in share and in hours, respectively) and then standardized.

\subsubsubsection{Behavioral response dynamics ($\Fres$)}
To examine how online activity changed following lockdown onset, we constructed two sets of features: response trajectories ($\Ftraj$), capturing the magnitude, timing, and persistence of changes relative to pre-lockdown activity, and response profiles ($\Fprofile$), grouping participants according to combinations of these trajectory measures.

\textbf{Response trajectories ($\Ftraj$)}

% To characterize the magnitude, timing, and persistence of behavioral responses during and after the first lockdown,
We constructed weekly activity trajectories for each participant, device, and year (2019 and 2020). We first aggregated recorded active time by calendar day and assigned zero activity to days without recorded visits.
Daily activity was then log-transformed as $\log(1+x)$, where $x$ denotes active time in seconds for desktop and minutes for mobile devices. For each participant and year, we calculated a pre-lockdown baseline as the mean daily log-transformed activity from 1 February until the day before the country-specific lockdown date (22 March in Germany and 17 March in France). 

To examine behavioral changes over time while reducing short-term daily fluctuations, we calculated mean daily log-transformed activity within consecutive seven-day intervals, 
% relative to the lockdown onset, 
retaining only complete weeks available in both years.
%day's deviation from its year-specific baseline and averaged these deviations within consecutive seven-day intervals relative to lockdown onset.
Week 0 represents the first seven days following the lockdown onset. 

To account for seasonal changes in activity, we first subtracted the year-specific pre-lockdown baseline from each weekly mean, then subtracted the corresponding baseline-relative change in 2019 from that in 2020. We define the resulting adjusted weekly displacement as:

% Both the pre-lockdown baseline and the weekly means therefore represent mean daily log-transformed activity, calculated over equal time intervals.
% For each year we subtracted the corresponding year-specific pre-lockdown baseline from these weekly means to get a weekly deviation relative to the baseline. Finally, we subtracted the baseline relative weekly deviation in 2019 from the of the corresponding week in 2020. 
% % We thus define displacement as: 
% We define the resulting adjusted weekly difference from the baseline as:
\begin{equation}
D_{iw} =
\left(\overline{\ell}_{i,2020,w}-B_{i,2020}\right)
-
\left(\overline{\ell}_{i,2019,w}-B_{i,2019}\right),
\end{equation}

where $\overline{\ell}_{i,y,w}$ is participant $i$'s mean daily log-transformed activity in relative week $w$ of year $y$, and $B_{i,y}$ is the corresponding pre-lockdown baseline. A value of $D_{iw}=0$ indicates that the change relative to baseline was identical in both years. 
% in 2020 was identical to the corresponding change in 2019. 
Positive and negative values indicate activity above and below the level expected from the corresponding change in 2019, respectively. 
% greater and lower activity compared with the corresponding change in 2019. 

From each adjusted weekly trajectory, we derived four measures describing different aspects of the behavioral response (Figure 1B):

\begin{enumerate}
    \item \textit{Peak magnitude} ($P_i$), measures the largest absolute displacement during the observation period, irrespective of its direction:
    % deviation from the pre-lockdown baseline. For each participant we identified the week with the largest absolute displacement during the observation period. Higher values indicate a greater deviation from the adjusted baseline.
    
     \[
    P_i=\max_w |D_{iw}|.
    \]

    Higher values indicate a greater behavioral deviation from the adjusted baseline.
    
    \item \textit{Time to peak} ($T_i$) measures when the largest absolute displacement occurred:
    
    % behavioral response occurred. We found the week in which the absolute displacement reached its maximum (1) and calculated the number of weeks since the lockdown onset. Lower values indicate that the largest deviation occurred shortly after the lockdown onset, and higher values indicate a later peak.

    \[
    T_i=\arg\max_w |D_{iw}|.
    \]

    Lower values indicate that the largest deviation occurred shortly after the lockdown onset, while higher values indicate a later peak.
    
    \item \textit{Late displacement}  ($L_i$) measures the extent and direction of behavioral change remaining toward the end of the observation period. We calculated the mean displacement over the final two complete weeks of the first lockdown observation window:

     \[
    L_i=\frac{D_{i,W-1}+D_{i,W}}{2},
    \]
    
    where $W$ denotes the final complete matched week.
    % week in the observation window of the first lockdown.
    Positive and negative values indicate activity above and below the adjusted baseline, respectively,
    % and negative values indicate activity below it. 
    while values near zero indicate little remaining net displacement.
    
    \item \textit{Post-peak return}  ($R_i$) measures 
    the proportion of the maximum behavioral deviation that was no longer present toward the end of the observation period:
    \[R_i=(P_i-|L_i|)/P_i, for P_i>0
    \]

    Values range from 0, indicating that the absolute late displacement was as large as the peak magnitude, to 1, indicating that the mean late displacement was zero. Higher values indicate a greater return toward the adjusted baseline. Post-peak return is treated as missing when peak magnitude is zero or negligible. Higher post-peak return indicates a smaller remaining absolute displacement relative to peak magnitude, rather than a faster rate of behavioral recovery.
    
    % We compared the absolute late displacement with the peak magnitude: $R_i=(P_i-|L_i|)/P_i$, for $P_i>0$. A value of 0 indicates that the absolute late displacement was as large as the maximum observed deviation with little return towards baseline. And value of 1 indicates that the mean late displacement was zero. Higher values indicate a greater return towards baseline. Post-peak return is undefined when peak magnitude is zero, and such values are treated as missing. 
    
\end{enumerate}

Peak magnitude and late displacement were measured in log-activity units, time to peak in weeks, and post-peak return as a proportion (see Table 16 in the Multimedia Appendix).

\textbf{Response profiles ($\Fprofile$)}
%\red{To xxx, we ...}.Anna: updated 
To examine how different dimensions of behavioral change combine within individuals, we grouped participants into behavioral response profiles using the four trajectory measures described above.
% individual trajectories into behavioral profiles, defined by combinations of the four seasonality-adjusted behavioral response dynamics measures. For each country device and activity category 
We standardized these measures to zero mean and unit variance, and
% across all eligible participants. We 
applied $k$-means clustering 
separately for each country, device, and activity category, including overall online activity.

We selected three clusters ($k=3$) to obtain a simplified representation of behavioral responses, motivated by three broad patterns of change, including limited/transient responses, persistent increases and persistent decreases. Clustering was performed only when at least 30 participants had complete values for all four measures. We used 50 initializations and a fixed random seed (42). 

Clusters were subsequently labeled based on the proportion of peak displacement remaining toward the end of the observation period, calculated from the cluster means on their original scales:

\[r_c = |L_c|/P_c
\]

where Lc and Pc denote the mean late displacement and mean peak magnitude of cluster c, respectively.
% using their mean peak magnitude and mean signed late displacement. 
%%We calculated the ratio of absolute mean displacement to mean peak magnitude, and clusters with ratio below 0.40 were classified as limited/transient responses. 
We used an operational threshold of 0.40 to distinguish between clusters with relatively limited remaining displacement from those exhibiting more persistent changes. Clusters with $r_c<0.40$ were classified as limited/transient responses. The remaining clusters were classified as persistent increases or persistent decreases according to the sign of the mean late displacement.

% , showing that their absolute mean late displacement was less than 40\% of their mean peak magnitude. The remaining clusters were classified as persistent increase or persistent decrease according to the to the sign of mean late displacement. 

All three clusters were retained as distinct profiles, even when multiple clusters received the same descriptive classification. Where relevant, directional descriptions (increase-like or decrease-like) were assigned according to the sign of mean late displacement without altering the original classification. Further details are provided in Table 18 in the Multimedia Appendix.

% Such clusters were distinguished as persistent increase-like or persistent-decrease like according to the direction of their mean late displacement. 

\subsubsection{Activity-specific features ($\FvolAct$, $\FtempAct \in \{\FsessAct, \FrhyAct, \FtrajAct, \FprofileAct\}$)}
\label{activity_specific}

The features described above for volume ($\Fvol$) and temporal organization ($\Ftemp$) were computed separately for each of the seven activity categories (see \ref{data_enrichment}), using only visits assigned to the respective category in the trace data. Activity-specific volume ($\FvolAct$) measured time spent per active day in each category. Session patterns ($\FsessAct$) included average session duration, brief check-ins per active day, and session-duration variability, with sessions constructed separately for each category's traces. Daily rhythms ($\FrhyAct$) included effective active hours and night share. Behavioral response trajectories ($\FtrajAct$) were derived from weekly trajectories constructed from each category's traces.
Activity-specific behavioral response profiles ($\FprofileAct$) were derived by applying k-means clustering to the four standardized trajectory measures separately for each country, device, and activity category. %As activity-specific trajectories were not sufficient for every participant and category, the eligible samples differed across activities. 
Activity-specific trajectory analyses required complete values for all four trajectory measures.
Profile-based analyses further required participants with successfully assigned activity-specific profiles (i.e., complete values for four trajectory measures and sufficient sample size for clustering).
%\red{what that means?}).

All activity-specific features followed the same construction, transformation, and standardization procedures as their overall counterparts. Participants with no activity in a category in both years were not part of the analyses.  

\subsubsection{Country-specific features}

For the country-specific sub-group analysis, features were constructed separately for participants in Germany and France, following the same definitions and transformations as above. Features were standardized within each country, separately by device and observation period.

\subsection{Statistical analysis}
\label{statistical_analysis}

We examined within-person behavioral changes between corresponding periods in 2019 and 2020. Volume ($\Fvol$) and tempo and timing features ($\Fstr$) were computed over two observation windows: the first lockdown, spanning 22 March--7 May in Germany \cite{Menze2022} and 17 March--10 May in France \cite{Garcia2021}, and the broader COVID-year period from 1 February to 31 December. Behavioral response-dynamics features ($\Fres$) describe the shape and trajectory of the behavioral response to the onset of the lockdown and are therefore defined over a different window (1st Feb- end of lockdown), relative to the same window in 2019. Feature construction, transformation, and standardization procedures are described in the feature subsections above.

\subsubsection{Changes in digital behavior.}
We compared each participant's behavior in 2020 with their own behavior in 2019, separately for desktop and mobile, using paired $t$-tests on the within-person differences. We report their changes as percentages, with 95\% confidence intervals from the paired $t$-test. As a standardized effect size, we report $d_z$, the mean within-person difference divided by its standard deviation, with its own 95\% confidence interval. The figures show $d_z$ and its interval (see Figure \ref{fig:feature_change}). The tables (Tables 5-8 in Multimedia Appendix) show the percentage changes and their intervals. $P$-values were corrected for multiple testing within each device and observation period (Benjamini--Hochberg).

\subsubsection{Does tempo and timing add explanatory information beyond volume?}
\label{nested_method}
To test whether the tempo and timing of use explains additional variance in psychosocial well-being beyond volume, we compared a set of nested models. For each outcome, device, and observation period, we added the session pattern ($\Msess$), the daily rhythm ($\Mrhy$), or both together (tempo and timing, $\Mstr$) to a model containing overall volume ($\Mvol$, change in time per active day). For each of the seven activities, we likewise added the activity-specific session pattern ($\MsessAct$), daily rhythm ($\MrhyAct$), or both ($\MstrAct$) to a model containing only the volume of that activity ($\MvolAct$, change in time spent on the activity per active day). All models controlled for gender, age group, and country, and each comparison was fitted on one common sample. We report the gain in $R^2$ and test the added block jointly with a heteroskedasticity-robust (HC3) Wald $F$ test. Benjamini--Hochberg correction was applied across the four outcomes within each device, observation period, and test for the overall models, and across the seven activities within each outcome, device, observation period, and test for the activity-specific models (detailed formulas in Multimedia Appendix Section \ref{app:model_comparison_lockdown}). 

\subsubsection{Associations with psychosocial well-being.}

We examined associations between changes in digital behavior and psychosocial well-being using multivariable linear regression models covering two main feature families: usage volume ($\Fvol$) and temporal organization ($\Ftemp$). Usage volume was examined through overall ($\Mvol$) and activity-specific ($\MvolAct$) models. Temporal organization was divided into tempo and timing ($\Fstr$) and behavioral responses ($\Fres$). Tempo and timing included session patterns ($\Msess$) and daily rhythm ($\Mrhy$), along with their activity-specific models ($\MsessAct$ and $\MrhyAct$). Behavioral responses included four continuous measures of response trajectories ($\Ftraj$; model $\Mtraj$) and categorical response profiles ($\Fprofile$; model $\Mprofile$), together with their activity-specific models ($\MtrajAct$ and $\MprofileAct$). Activity-specific models were fitted separately for each activity and feature among participants with recorded activity in that category. Response-profile models were restricted to participants with successfully assigned profiles.

Models were estimated separately for each psychosocial outcome, device, and observation period, adjusting for gender, age group, and country. We used ordinary least-squares regression with heteroskedasticity-robust (HC3) standard errors. Country-specific sub-group analyses were also conducted separately for Germany and France, following the same modeling procedures but adjusting only for gender and age group. Because the predictors are standardized changes, regression coefficients represent differences in psychosocial outcomes associated with a one-standard-deviation greater change in digital behavior. Categorical profile coefficients represent adjusted differences relative to the reference behavioral response profile.

Behavioral-predictor $P$-values were adjusted using the Benjamini--Hochberg procedure within each outcome, device, and feature family, separately for the combined and country-specific analyses. The single predictor of $\Mvol$ therefore forms a family of one and is not adjusted. Sociodemographic covariates, the change in overall volume used as a control, and model intercepts were excluded from the correction sets. Associations with $P_{\mathrm{FDR}}<.05$ were considered statistically significant, while those with $.05\le P_{\mathrm{FDR}}<.10$ were reported as weak. Confidence intervals were not adjusted for multiple comparisons.

\textbf{Behavioral response trajectories and response profiles.}
We additionally examined associations between psychosocial well-being and four behavioral responses to the first lockdown (peak magnitude, time to peak, late displacement, and post-peak return). Separate regression models examined behavioral response profiles, including pairwise comparisons between profiles. 

For behavioral response trajectories (($\Mtraj$), we used the four continuous response trajectory measures jointly in a multivariable linear regression model. Each trajectory coefficient represents the association between an increase in the corresponding measure and the psychosocial outcome, conditional on the other three trajectory measures, usage-volume change and demographic covariates.
Response profiles were examined in a separate categorical model ($\Mprofile$). Both models adjusted for changes in overall usage volume. Activity-specific models ($\MtrajAct$) and ($\MprofileAct$) were estimated separately for each of the seven activity categories, including the four continuous measures jointly or the corresponding categorical profile contrasts. These primary models adjusted for changes in activity-specific usage volume and were restricted to participants with complete values for all four trajectory measures and sufficient sample size for clustering.  
%trajectory measures or assigned profiles for the respective activity. 
%Supplementary \textbf{joint} models simultaneously included response-dynamics measures or profile contrasts across multiple activity categories, adjusting for changes in overall usage volume. 
For continuous measures, these models included indicators of activity-specific trajectory eligibility. Profile models distinguished participants without eligible trajectories or assigned clusters. These supplementary analyses were used to show associations when multiple activity-specific behavioral responses were considered together.

Benjamini–Hochberg FDR correction was applied separately within each psychosocial outcome, device, country, feature family, and model. For activity-specific models, correction was applied across behavioral coefficients from the seven activity categories. Continuous behavioral response trajectory measures and categorical response profiles formed distinct testing families. Additional pairwise profile comparisons were evaluated using HC3-robust contrasts, with FDR correction applied across all profile comparisons within each outcome, device, country and model. 

\subsection{Regression models}
\label{regression_models}

We used ordinary least-squares regression with heteroskedasticity-robust (HC3) standard errors to examine associations between changes in online behavior and psychosocial outcomes ($Y_i$). The five feature sets were usage volume ($\Fvol$), session patterns ($\Fsess$), daily rhythm ($\Frhy$), response trajectories ($\Ftraj$), and response profiles ($\Fprofile$), corresponding to models $\Mvol$, $\Msess$, $\Mrhy$, $\Mtraj$, and $\Mprofile$, respectively (Table~2). All models included gender, age group, and country as covariates ($\mathbf{C}_i$), with country omitted from country-specific analyses.

% \paragraph{Overall models ($m \in \{\Mvol, \Msess, \Mrhy, \Mtraj, \Mprofile\}$).}

% For each feature set $m$, we fitted the following model:

% \begin{equation}
% Y_i = \beta_0 + \boldsymbol{\beta}_m^{\top}\mathbf{F}_{m,i}
%       + \mathbb{1}[m \neq \Mvol]\,\theta\,\Fvol_i
%       + \boldsymbol{\gamma}^{\top}\mathbf{C}_i + \varepsilon_i,
% \label{eq:overall}
% \end{equation}
% where $\mathbf{F}_{m,i}$ represents the features included in model $m$, and $\Fvol_i$ is the change in overall active time per active day. Overall volume was the main predictor in $\Mvol$ and was included as a control in the remaining models, as differentiated by the $\mathbb{1}$ indicator. \red{it might be helpful to describe the other variables? }

\subsubsection{Overall models ($m \in \{\Mvol, \Msess, \Mrhy, \Mtraj, \Mprofile\}$).}

For each feature set $m$, we fitted the following model:

\begin{subequations}
\label{eq:overall}
\begin{align}
Y_i &= \beta_0 + \beta_{\mathrm{vol}}\Fvol_i
      + \boldsymbol{\gamma}^{\top}\mathbf{C}_i 
      + \varepsilon_i,
\label{eq:overall_volume}\\
Y_i &= \beta_0 
      + \boldsymbol{\beta}_m^{\top}\mathbf{F}_{m,i}
      + \theta\Fvol_i
      + \boldsymbol{\gamma}^{\top}\mathbf{C}_i 
      + \varepsilon_i,
\label{eq:overall_temporal}
\end{align}
\end{subequations}

where $Y_i$ denotes the psychosocial outcome for participant 
$i$, $\beta_0$ is the intercept, and $\Fvol_i$ is the change 
in overall active time per active day. 
$\mathbf{F}_{m,i}$ represents the temporal organization 
features included in model 
$m \in \{\Msess, \Mrhy, \Mtraj, \Mprofile\}$, 
with corresponding coefficients $\boldsymbol{\beta}_m$.
$\mathbf{C}_i$ denotes the vector of sociodemographic 
covariates, $\boldsymbol{\gamma}$ their coefficients, and 
$\varepsilon_i$ the residual error. Overall usage volume 
was the main predictor in Equation~\ref{eq:overall_volume} 
and was included as a control in 
Equation~\ref{eq:overall_temporal}, with coefficient $\theta$.

% \paragraph{Activity-specific models ($m \in \{\MvolAct, \MsessAct, \MrhyAct, \MtrajAct, \MprofileAct\}$).}

% For each of the seven activity categories ($a \in \{1,\ldots,7\}$), we fitted a separate model for each feature $k$, using participants with recorded activity in that category in either 2019 or 2020 ($i \in \mathcal{U}_a$):

% \begin{equation}
% Y_i = \beta_0 + \beta_{ak}\,F^{\mathrm{act}}_{iak}
%       + \theta_a\left[\delta\,\FvolAct_{ia} + (1-\delta)\,\Fvol_i\right]
%       + \boldsymbol{\gamma}^{\top}\mathbf{C}_i + \varepsilon_i,
% \label{eq:activity}
% \end{equation}

% where $F^{\mathrm{act}}_{iak}$ represents feature $k$ within activity $a$, drawn from the corresponding activity-specific feature set. The volume control depends on the model: $\delta=0$ for $\MvolAct$, which adjusts for overall volume ($\Fvol_i$), and $\delta=1$ for the remaining models, which adjust for volume within the same activity ($\FvolAct_{ia}$).

\subsubsection{Activity-specific models ($m \in \{\MvolAct, \MsessAct, \MrhyAct, \MtrajAct, \MprofileAct\}$).}

For each of the seven activity categories ($a \in \{1,\ldots,7\}$), we fitted a separate model for each feature $k$, using participants with recorded activity in that category in 2019 or 2020 ($i \in \mathcal{U}_a$):

\begin{subequations}
\label{eq:activity}
\begin{align}
Y_i &= \beta_0 + \beta_a\FvolAct{ia}
      + \theta_a\Fvol_i
      + \boldsymbol{\gamma}^{\top}\mathbf{C}_i 
      + \varepsilon_i,
\label{eq:activity_volume}\\
Y_i &= \beta_0 + \beta_{ak}F^{\mathrm{act}}_{iak}
      + \theta_a\FvolAct{ia}
      + \boldsymbol{\gamma}^{\top}\mathbf{C}_i 
      + \varepsilon_i,
\label{eq:activity_temporal}
\end{align}
\end{subequations}

where $\FvolAct{ia}$ denotes the change in usage volume 
for activity category $a$, and $F^{\mathrm{act}}_{iak}$ 
denotes temporal organization feature $k$ for participant 
$i$ in category $a$. The coefficients $\beta_a$ and 
$\beta_{ak}$ represent their respective associations with 
the psychosocial outcome. Activity-specific volume models (equation \ref{eq:activity_volume}) 
controlled for overall usage volume, whereas 
activity-specific temporal organization models (equation \ref{eq:activity_temporal})  controlled 
for usage volume within the corresponding activity category.
The remaining terms are defined as in the overall models.

Models were fitted separately for each psychosocial outcome, device, and observation period. Benjamini--Hochberg correction was applied within each outcome, device, and feature family. For the overall session-pattern and daily-rhythm models, the correction covered 3 and 2 tests, respectively. For the activity-specific models, it covered 7 tests for $\MvolAct$, 21 for $\MsessAct$, and 14 for $\MrhyAct$, corresponding to the number of features across seven activity categories. Multicollinearity was assessed using variance inflation factors (VIF $<5$). All analyses were conducted in Python using statsmodels (version 0.15.0) \cite{seabold2010statsmodels}.

\section{Results}

\subsection{Overview}

Our study combined longitudinal digital activity traces from desktop and mobile devices in Germany and France, collected in 2019 and 2020, with self-reported psychosocial well-being (PSW) measures assessing participants' experiences after the first COVID-19 lockdown (Section~\ref{psw}). From these traces, we derived two feature families: usage volume and temporal organization, with the latter comprising tempo and timing (session patterns and daily rhythm) and behavioral response dynamics (response trajectories and response profiles) (Section~\ref{measures}). Usage volume and tempo and timing capture within-person differences between 2020 and the corresponding period in 2019. These features were computed over two observation periods: the first lockdown and the broader COVID year (February--December 2020) (Section~\ref{statistical_analysis}). Behavioral responses, in contrast, characterize weekly activity trajectories following lockdown onset relative to pre-lockdown activity and therefore refer to the first lockdown only. Associations between these measures and PSW outcomes were examined separately for each device using regression models adjusted for sociodemographic covariates, with robust standard errors and multiple-testing correction (Sections~\ref{statistical_analysis} and~\ref{regression_models}).
Sample sizes varied across analyses depending on device and country coverage, as well as availability of behavioral predictors and psychosocial well-being outcomes required for each model. Profile-based analysis additionally required clustering eligibility criteria described in Section~\ref{measures}.
%\red{$N$ changes considerably depending on the analysis; it would be good to have a short sentence to explain why this is the case (I don't remember this is mentioned in Methods, apart from the mention of "valid" trajectories, which I assume that's why)}
%Anna:corrected 

\subsection{Online behavior changed in Usage Volume, Activity-Specific Usage, Tempo and timing during lockdown}

\begin{figure}[t]
  \centering
  \includegraphics[width=\textwidth]{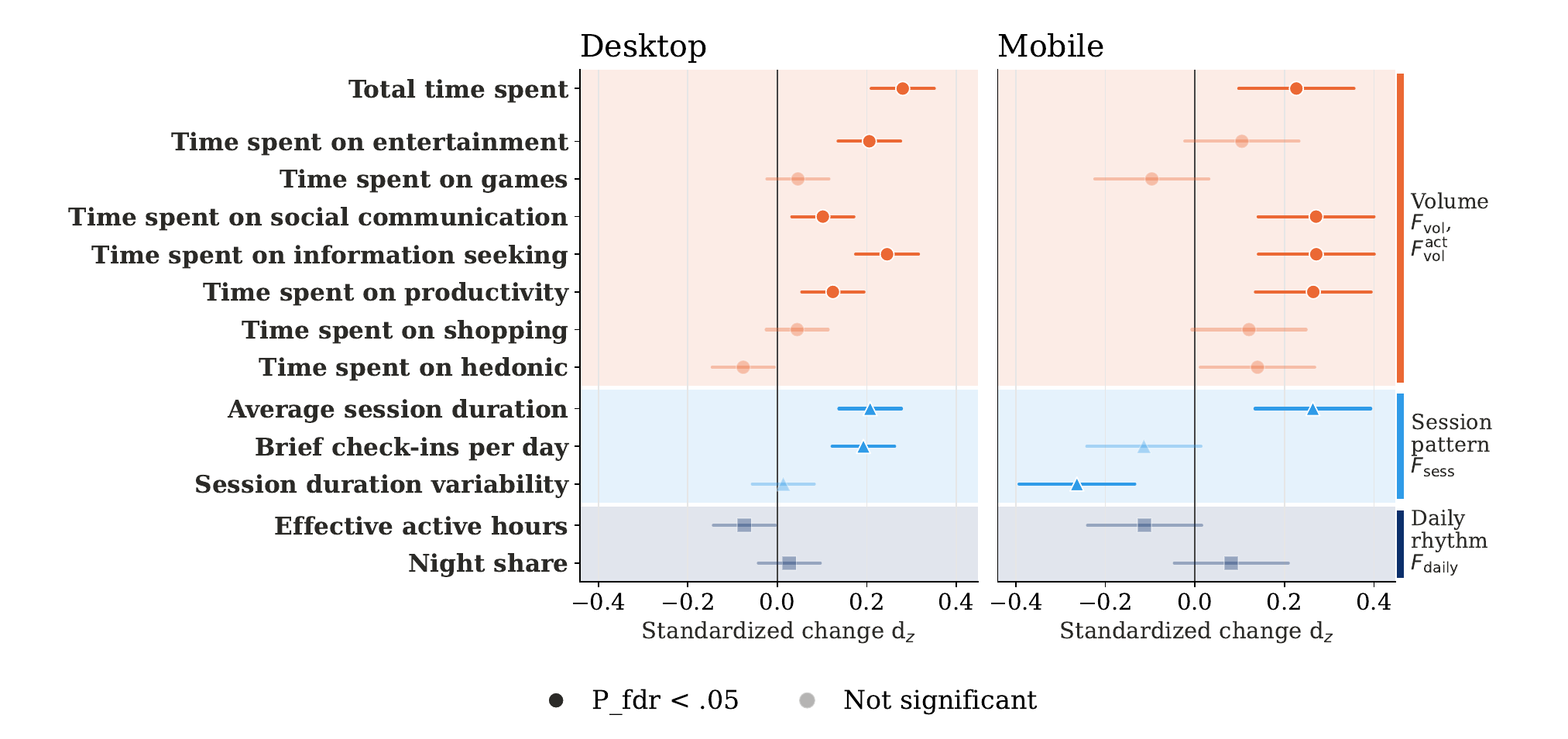}
  \caption{\textbf{Changes in digital behavior between 2019 and 2020 during the first lockdown.}
Standardized mean paired differences ($d_z$, with $d_z>0$ indicating higher in 2020) with 95\% CI, for desktop and mobile activity, comparing the first lockdown period in 2020 with the corresponding calendar period in 2019. Overall and activity-specific volume were measured as active time per active day. Feature families are distinguished by color, marker shape and shaded band: volume ($F_{\mathrm{vol}}$ and $F^{\mathrm{act}}_{\mathrm{vol}}$; orange circles), session pattern ($F_{\mathrm{sess}}$; light blue triangles) and daily rhythm ($F_{\mathrm{daily}}$; dark blue squares). Filled markers indicate $P_{\mathrm{FDR}}<.05$ (paired $t$-test, Benjamini--Hochberg correction across features within each device); faded markers indicate $P_{\mathrm{FDR}}\geq.05$.}
  \label{fig:feature_change}
\end{figure}

We first examined changes in digital behavior during the first lockdown relative to the corresponding calendar period in 2019 (Figure~\ref{fig:feature_change}), before considering changes across the broader February--December period. Figure~\ref{fig:feature_change} shows standardized within-person changes ($d_z$) across behavioral features, separately for desktop and mobile devices. Positive values indicate increases in 2020 relative to 2019, whereas negative values indicate decreases. Error bars represent 95\% confidence intervals, filled markers indicate changes that remained statistically significant after correction for multiple comparisons ($P_{\mathrm{FDR}}<0.05$).

During the first lockdown, time spent online per active day increased by 17\% on desktop (95\% CI [12.5\%, 21.6\%]; $d_z=0.28$, $P_{\mathrm{FDR}}<0.001$, $N=804$) and 15\% on mobile (95\% CI [6.1\%, 23.7\%]; $d_z=0.23$, $P_{\mathrm{FDR}}=0.001$, $N=238$) (Tables 5 and 6 in the Multimedia Appendix). Changes in activity-specific use were most pronounced for information seeking, which increased by 25\% on desktop (95\% CI [17.4\%, 33.1\%]; $P_{\mathrm{FDR}}<0.001$) and 57\% on mobile (95\% CI [26.8\%, 93.4\%]; $P_{\mathrm{FDR}}<0.001$). Mobile productivity and social communication increased by 42\% (95\% CI [19.8\%, 67.8\%]; $P_{\mathrm{FDR}}<0.001$) and 41\% (95\% CI [19.9\%, 65.8\%]; $P_{\mathrm{FDR}}<0.001$), respectively, while desktop entertainment increased by 45\% (95\% CI [27.8\%, 63.9\%]; $P_{\mathrm{FDR}}<0.001$). Hedonic usage decreased by 13\% on desktop (95\% CI [-23.2\%, -1.3\%]; $P_{\mathrm{FDR}}=0.050$) and increased by 26\% on mobile (95\% CI [2.0\%, 56.4\%]; $P_{\mathrm{FDR}}=0.060$), although both showed only weak evidence after correction for multiple comparisons. All activity-specific comparisons used $N=804$ for desktop and $N=238$ for mobile.

The tempo and timing of use also changed. On desktop ($N=804$), average session duration increased by 9\% (95\% CI [6.2\%, 12.7\%]; $d_z=0.21$, $P_{\mathrm{FDR}}<0.001$), and brief check-ins, defined as short episodes of activity lasting no more than two minutes, increased by 13\% (95\% CI [7.9\%, 17.5\%]; $P_{\mathrm{FDR}}<0.001$). On mobile ($N=238$), session duration increased by 13\% (95\% CI [6.3\%, 19.2\%]; $d_z=0.26$, $P_{\mathrm{FDR}}<0.001$), while session-duration variability decreased by 0.10 CV units (95\% CI [-0.151, -0.052]; $d_z=-0.26$, $P_{\mathrm{FDR}}<0.001$), indicating less variation in session durations. Brief check-ins decreased by 7\% on mobile (95\% CI [-13.4\%, 0.8\%]; $P_{\mathrm{FDR}}=0.109$), but this change was not significant after correction. Changes in daily rhythm were smaller. 
Effective active hours decreased slightly on desktop (change = $-0.172$ hours, 95\% CI $[-0.335, -0.010]$; $P_{\mathrm{FDR}}=0.054$, $N=804$) and mobile (change = $-0.312$ hours, 95\% CI $[-0.667, 0.042]$; $P_{\mathrm{FDR}}=0.109$, $N=238$). Only the desktop change showed weak evidence after multiple-testing correction, while nighttime share showed no statistically significant change on either device.

These average changes nevertheless concealed substantial individual differences. Even for features showing the largest increases, only around 60--70\% of participants changed in the same direction as the overall estimate (Tables~\ref{tab:first_lockdown_table_desktop} and~\ref{tab:first_lockdown_table_mobile} in the Multimedia Appendix).

The direction of changes was similar across Germany and France (Figure~\ref{fig:first_lockdow_indiv_country_feature_change} in the Multimedia Appendix), although their magnitude differed. Time per active day increased by 16\% ($P_{\mathrm{FDR}}<0.05$) in Germany and 18\%  ($P_{\mathrm{FDR}}<0.05$) in France on desktop, and by 13\% ($P_{\mathrm{FDR}}=ns$) and 17\% on mobile ($P_{\mathrm{FDR}}<0.05$), respectively.

Over the broader February--December period, increases in time spent online per active day were smaller. Desktop usage increased by 3\% (95\% CI [0.6\%, 5.4\%]; $P_{\mathrm{FDR}}=0.057$, $N=873$), showing weak evidence, while mobile usage increased by 10\% (95\% CI [4.4\%, 15.7\%]; $P_{\mathrm{FDR}}<0.001$, $N=360$). Average session duration increased by 7\% on mobile (95\% CI [3.4\%, 11.3\%]; $P_{\mathrm{FDR}}<0.001$) and 2\% on desktop (95\% CI [0.0\%, 3.9\%]; $P_{\mathrm{FDR}}=0.091$), with the latter showing only weak evidence. Mobile brief check-ins decreased by 7\% (95\% CI [-11.6\%, -2.4\%]; $P_{\mathrm{FDR}}=0.006$). 
Effective active hours decreased by 0.137 hours on desktop (95\% CI $[-0.249, -0.026]$; $P_{\mathrm{FDR}}=0.057$, $N=873$), showing weak evidence, whereas the change on mobile was not statistically significant (change = $-0.160$ hours, 95\% CI $[-0.348, 0.029]$; $P_{\mathrm{FDR}}=0.114$, $N=360$).

    %\red{could we have this in pdf and also: we need only one legend box, currently both are on the top of curves, but there is space available to move them...}

\begin{figure}[t]
  \centering
  \includegraphics[width=\textwidth]{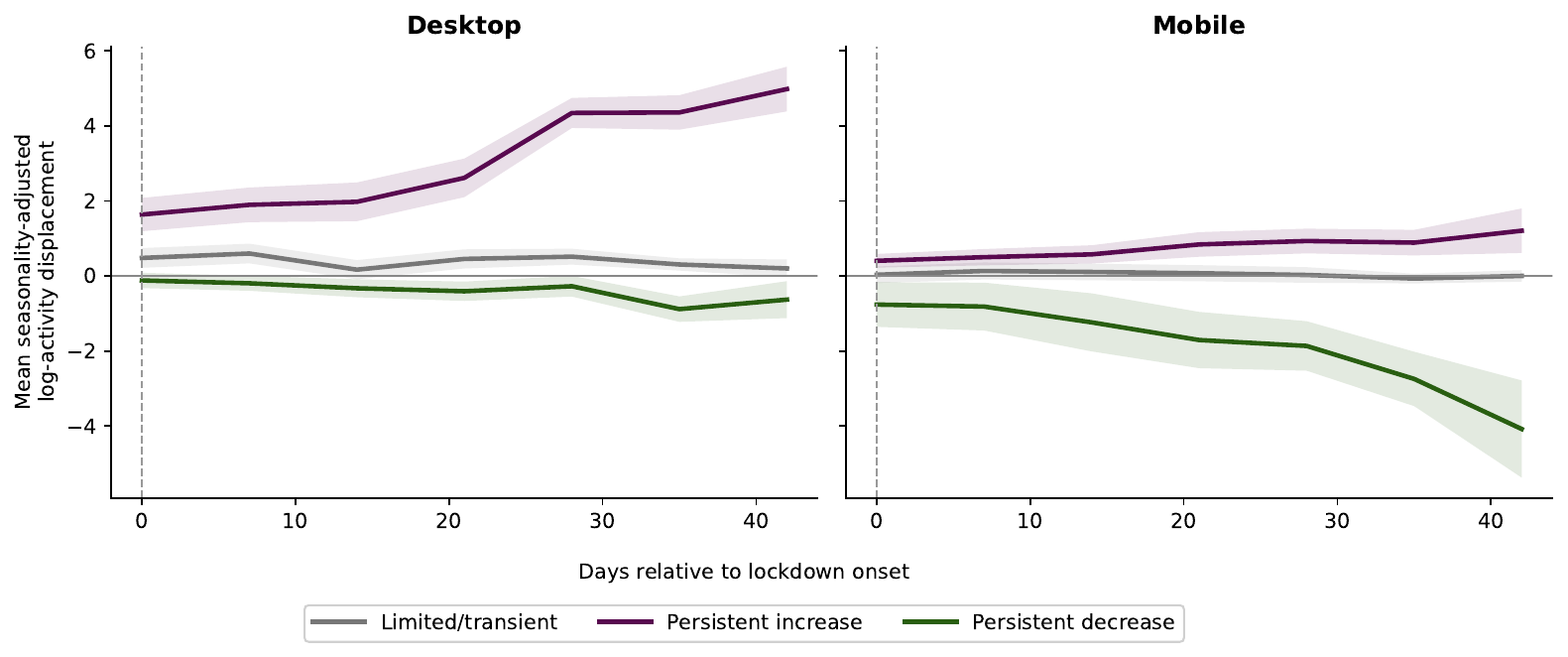}
  \caption{\textbf{Behavioral response trajectories across mobile and desktop devices.}
 Mean seasonality-adjusted log-activity displacement relative to individual pre-lockdown baselines, shown for three illustrative behavioral response profiles. Lines represent mean weekly displacement, calculated from daily log-transformed activity within consecutive seven-day intervals and adjusted for the corresponding baseline-relative changes in 2019. Shaded bands represent approximate 95\% confidence intervals. Purple indicates persistent increases, green indicates persistent decreases, and gray indicates limited/transient responses. Where a persistent increase or decrease profile was not identified, a directionally corresponding limited/transient profile (persistent increase-like or persistent decrease-like) was displayed using the respective color. The vertical dashed line marks lockdown onset (day 0), and the horizontal line indicates zero seasonality-adjusted displacement.}
\label{fig:behavioral_response_profiles}
\end{figure}

We further examined how digital behavior evolved after the onset of the first lockdown using weekly behavioral trajectories
(Figure~\ref{fig:behavioral_response_profiles}). Weekly activity was expressed relative to each participant's pre-lockdown baseline and adjusted for the corresponding baseline-relative displacement in 2019. Behavioral response profiles were identified using k-means clustering of four standardized trajectory measures (see Section~\ref{measures}). The figure displays participant-weighted mean weekly trajectories for three representative response patterns per device, combining participants from the corresponding clusters. Displacements are shown on the original log-activity scale, rather than standardized clustering scores. 

The profiles illustrated heterogeneous behavioral responses. On desktop 80.7\% of participants belonged to limited/transient profiles and 19.3\% to persistent
increase profiles, with no persistent decrease profile identified in either country. For visualization, three representative response patterns are shown for each device, directionally corresponding limited/transient clusters used where a persistent increase or persistent decrease profile was not identified. On mobile, persistent increases (38.7\%) and decreases (10.9\%) together accounted for nearly half of the participants, while 50.4\% exhibited limited/transient responses.

%On desktop, the persistent-increase profile showed activity remaining above baseline after the onset of lockdown, and the limited/transient profiles remained closer to baseline. On mobile, persistent increases and decreases showed contrasting trajectories, while limited or transient responses remained relatively close to baseline. These patterns illustrate differences in the direction, magnitude, and persistence of behavioral change that are not captured by average changes in usage volume.

\subsection{Tempo and timing added explanatory value beyond usage volume, especially for mobile}

% We next examined whether changes in session structure and daily timing explained additional variation in psychosocial well-being beyond changes in digital-use volume (see \ref{nested_method} in Methods). Figure~\ref{fig:nested} shows the resulting gain in explained variance ($\Delta R^2$) for each outcome, separately for desktop and mobile use and the two observation periods; asterisks mark $P_{\mathrm{FDR}}<.05$ and daggers mark $.05\le P_{\mathrm{FDR}}<.10$.

\begin{figure}[t!]
  \centering
  \includegraphics[width=1\linewidth]{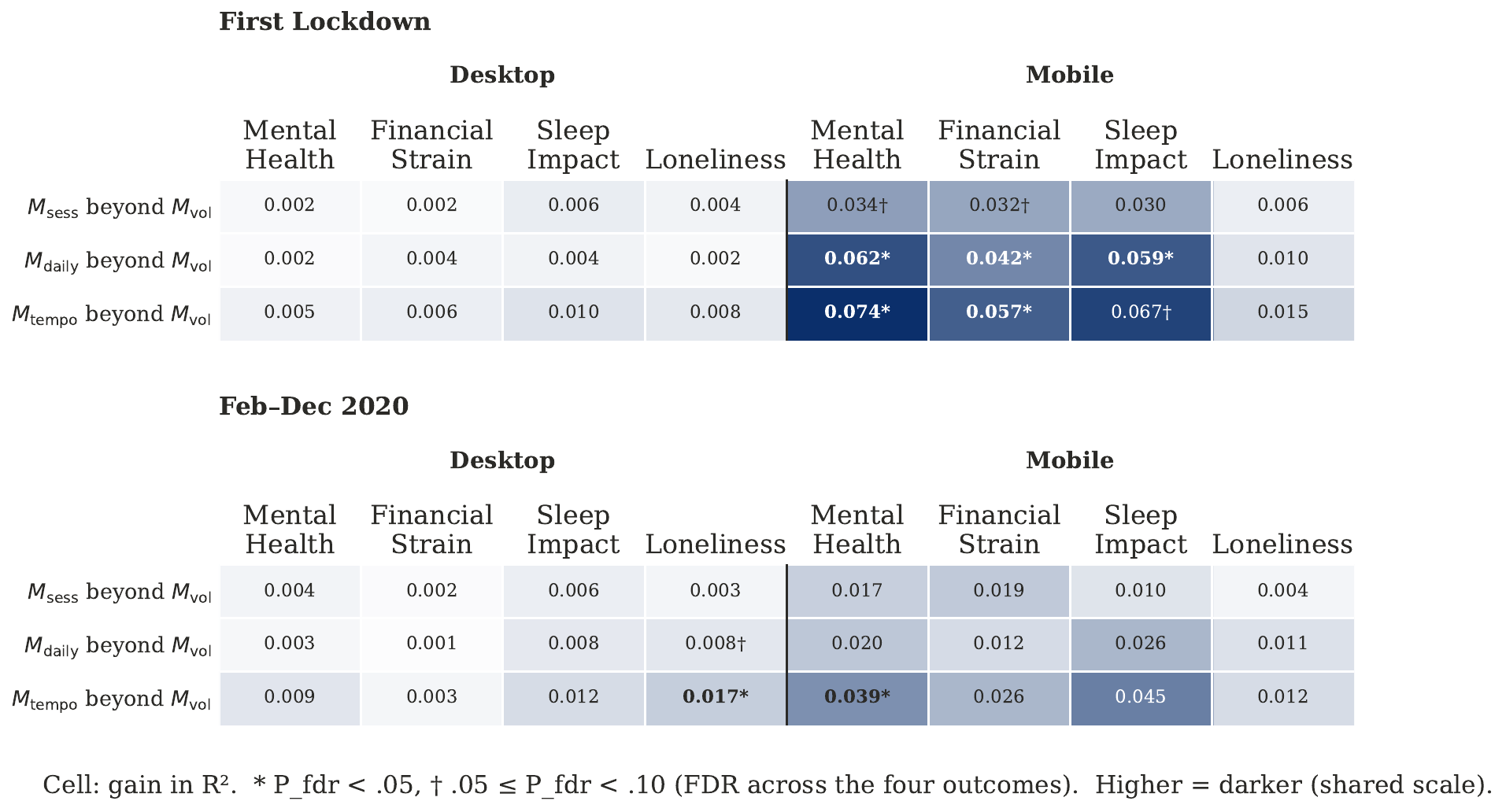}
\caption{\textbf{Additional variance explained by usage structure beyond digital-use volume.}
% {Temporal organization adds explanatory value beyond usage volume, particularly on mobile.}
Session pattern ($\Msess$), daily rhythm ($\Mrhy$), and their combination (tempo and timing, $\Mstr$) were added to total time per active day ($\Mvol$). Cell colors and values indicate the gain in $R^2$ when each feature block is added to the base model. Columns represent psychosocial outcomes by device (desktop and mobile), while panel rows represent the first lockdown and February--December 2020. All models adjust for gender, age group, and country and are compared using a common sample. Statistical significance was assessed using joint HC3-robust Wald tests, with Benjamini--Hochberg correction across the four outcomes: $^{*}P_{\mathrm{FDR}}<.05$ and $^{\dagger}.05\leq P_{\mathrm{FDR}}<.10$. The color scale is shared across all panels.}
\label{fig:nested}
\end{figure}

We next examined whether changes in session structure and daily rhythms explained additional variation in psychosocial well-being beyond changes in digital-use volume (see \ref{nested_method} in Methods). To assess their additional contribution, we used $\Delta R^2$, which measures the increase in the proportion of variance explained when any of these feature sets are added to a model already accounting for usage volume. Figure~\ref{fig:nested} shows this gain for each outcome, separately for desktop and mobile use and the two observation periods; asterisks mark $P_{\mathrm{FDR}}<.05$ and daggers mark $.05\le P_{\mathrm{FDR}}<.10$.

During the first lockdown, daily rhythm ($\Mrhy$) improved model fit beyond overall usage volume on mobile for perceived mental-health impact ($\Delta R^2=.062$, $P<.001$, $P_{\mathrm{FDR}}=.003$), sleep impact ($\Delta R^2=.059$, $P=.007$, $P_{\mathrm{FDR}}=.009$) and financial strain ($\Delta R^2=.042$, $P=.006$, $P_{\mathrm{FDR}}=.009$), but not for loneliness ($P_{\mathrm{FDR}}=.26$). Across the four outcomes, daily rhythm explained an additional 4.3 percentage points of variance on average (Figure~\ref{fig:nested}). Session pattern ($\Msess$) did not significantly improve fit beyond usage volume after correction, although it showed weak evidence for mental-health impact ($\Delta R^2=.034$, $P=.033$, $P_{\mathrm{FDR}}=.080$) and financial strain ($\Delta R^2=.032$, $P=.040$, $P_{\mathrm{FDR}}=.080$). Tempo and timing ($\Mstr$) improved fit for mental-health impact ($\Delta R^2=.074$, $P=.004$, $P_{\mathrm{FDR}}=.015$) and financial strain ($\Delta R^2=.057$, $P=.014$, $P_{\mathrm{FDR}}=.027$), with weak evidence for sleep impact ($\Delta R^2=.067$, $P=.067$, $P_{\mathrm{FDR}}=.089$), and explained 5.3 percentage points of additional variance on average. No feature block significantly improved model fit on desktop during the first lockdown ($P_{\mathrm{FDR}}\geq.52$; Table \ref{tab:nested_first_lockdown_desktop} in Multimedia Appendix and Figure 4).

Over the broader February--December period, the tempo and timing measures generally explained less additional variance beyond overall usage volume than they did during the first lockdown. On mobile, tempo and timing ($\Mstr$) improved fit beyond overall usage volume for perceived mental-health impact ($\Delta R^2=.039$, $P=.008$, $P_{\mathrm{FDR}}=.032$), whereas daily rhythm alone did not reach significance after correction (mental-health impact: $\Delta R^2=.020$, $P=.026$, $P_{\mathrm{FDR}}=.103$; sleep impact: $\Delta R^2=.026$, $P=.083$, $P_{\mathrm{FDR}}=.124$) and session pattern did not either ($P_{\mathrm{FDR}}\geq.28$). On desktop, a significant improvement was found only for loneliness, and only when session pattern and daily rhythm were combined ($\Mstr$: $\Delta R^2=.017$, $P=.002$, $P_{\mathrm{FDR}}=.006$); daily rhythm alone showed weak evidence ($\Delta R^2=.008$, $P=.022$, $P_{\mathrm{FDR}}=.089$) and session pattern none ($P_{\mathrm{FDR}}\geq.44$), as shown in Multimedia Appendix Table \ref{tab:nested_full_year_desktop} and \ref{tab:nested_full_year_mobile}

\subsubsection{Country Specific analysis}

We next repeated these model comparisons separately for Germany and France.
The additional explanatory value of tempo and timing differed between the two countries, particularly on mobile devices. During the first lockdown, in Germany, the tempo and timing ($\Mstr$) model showed a significant improvement for mental-health impact ($\Delta R^2=0.107$,$P_{\mathrm{FDR}}<.05$), while daily-rhythm measures showed weaker evidence for mental-health impact, financial strain, and sleep impact.  Daily-rhythm measures in France provided significant additional explanatory information beyond overall usage volume for mental-health impact ($\Delta R^2=0.082$, $P_{\mathrm{FDR}}<.05$) and sleep impact ($\Delta R^2=0.085$, $P_{\mathrm{FDR}}<.05$). Across the broader February--December period, combined tempo and timing provided significant additional explanatory information for mental-health impact ($\Delta R^2=0.080$,$P_{\mathrm{FDR}}<.05$) and financial strain ($\Delta R^2=0.082$, $P_{\mathrm{FDR}}<.05$) in Germany, whereas no model improvements reached FDR-adjusted significance in France. On desktop, none of the country-specific model comparisons reached statistical significance after multiple-testing correction (see Figures 9 and 10 in Multimedia Appendix). 

\subsection{Changes in daily rhythm are associated with psychosocial well-being}

\begin{figure}
    \centering
    \includegraphics[width=1\linewidth]{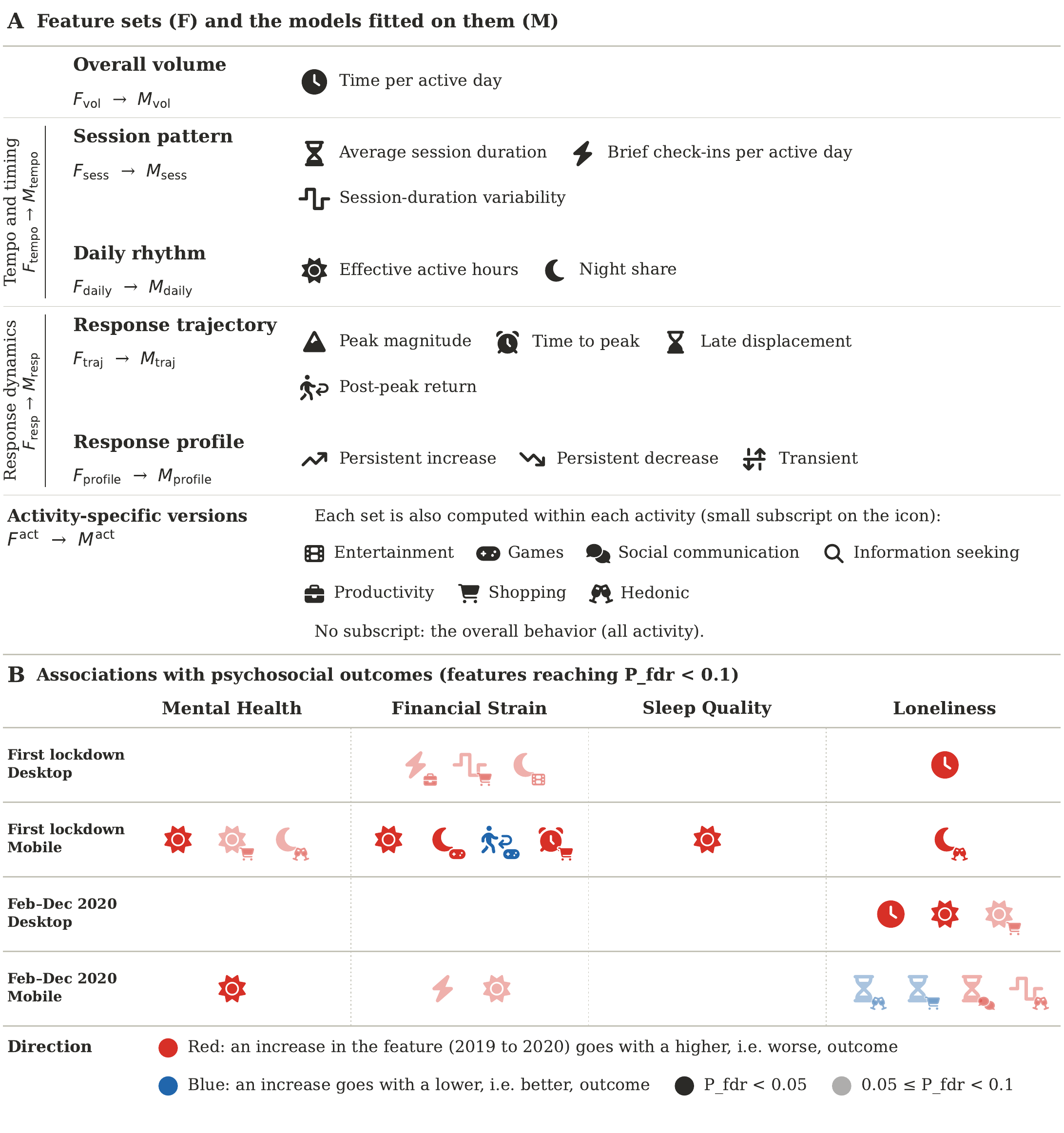}
  \caption{\textbf{Changes in digital behavior associated with psychosocial outcomes}. Panel (A) describes Feature sets ($F$) and the models fitted on them ($M$): overall volume ($\Fvol$, $\Mvol$); tempo and timing ($\Fstr$, $\Mstr$), comprising session pattern ($\Fsess$, $\Msess$) and daily rhythm ($\Frhy$, $\Mrhy$); further behavioral response dynamics including, response trajectories ($\Ftraj$, $\Mtraj$) and response profile ($\Fprofile$, $\Mprofile$). Each set is also computed within seven activity categories ($\Fact$, $\Mact$), shown as a small subscript on the icon; no subscript means overall behavior. (B) Features associated with psychosocial outcomes (columns; higher = worse) by period and device (rows). An icon marks a feature with FDR $<.1$ (Benjamini--Hochberg within outcome $\times$ device $\times$ feature family). Red: an increase in the feature goes with a higher (worse) outcome score; blue: with a lower (better) score. Solid: FDR $<.05$; faded: $.05 \le$ FDR $<.1$. Icons: Font Awesome Free (CC BY 4.0).}

    \label{fig:combine_changes}
\end{figure}

We next examined which changes in digital behavior were associated with psychosocial well-being. Figure~\ref{fig:combine_changes} shows the behavioral features associated with each psychosocial well-being outcome during the first lockdown and the broader February--December period, separately for desktop and mobile. 

\subsubsection{Usage Volume}

Changes in usage volume were not significantly associated with psychosocial well-being, with one exception: greater desktop time spent online per active day was associated with greater loneliness during the first lockdown ($\beta=0.127$, 95\% CI $[0.038, 0.217]$, $P=0.005$, $N=794$; Table~\ref{tab:sig_country_first_lockdown}) and the broader February--December period ($\beta=0.110$, 95\% CI $[0.020, 0.200]$, $P=0.016$, $N=862$; Table~\ref{tab:sig_country_full_year}). No other overall usage volume association was significant. Activity-specific volume changes showed neither significant nor weak associations after FDR correction on either device or observation periods. 

\subsubsection{Tempo and timing}

Tempo and timing showed more associations with psychosocial well-being, particularly for daily rhythm measures on mobile devices. Increases in mobile effective active hours were associated with greater perceived mental-health impact during the first lockdown ($\beta=0.751$, 95\% CI $[0.362, 1.140]$, $P_{\mathrm{FDR}}<0.001$, $N=238$) and the broader February--December period ($\beta=0.422$, 95\% CI $[0.091, 0.752]$, $P_{\mathrm{FDR}}=0.025$, $N=360$). During the first lockdown, increases were also associated with poorer sleep impact ($\beta=0.643$, 95\% CI $[0.224, 1.062]$, $P_{\mathrm{FDR}}=0.005$, $N=140$) and greater financial strain ($\beta=0.288$, 95\% CI $[0.065, 0.511]$, $P_{\mathrm{FDR}}=0.023$, $N=234$). The association with financial strain was weaker in the broader period ($\beta=0.179$, 95\% CI $[0.013, 0.345]$, $P_{\mathrm{FDR}}=0.070$, $N=355$). On desktop, increases in effective active hours were associated with greater loneliness in the broader period ($\beta=0.132$, 95\% CI $[0.036, 0.229]$, $P_{\mathrm{FDR}}=0.015$, $N=862$).

Overall session patterns showed no significant associations after FDR correction, although more frequent mobile brief check-ins showed a weak association with greater financial strain in the broader period ($\beta=0.207$, 95\% CI $[0.027, 0.387]$, $P_{\mathrm{FDR}}=0.073$, $N=355$).

Activity-specific tempo and timing showed additional associations. During the first lockdown, a greater nighttime share of mobile gaming was associated with greater financial strain ($\beta=0.196$, 95\% CI $[0.070, 0.322]$, $P_{\mathrm{FDR}}=0.032$, $N=190$), while a greater nighttime share of mobile hedonic use was associated with greater loneliness ($\beta=0.277$, 95\% CI $[0.095, 0.458]$, $P_{\mathrm{FDR}}=0.040$, $N=126$). Weak associations with greater mental-health impact were observed for a greater nighttime share of hedonic usage and more effective active hours in shopping on mobile. On desktop, more brief check-ins in productivity, greater variability in shopping session durations, and a greater nighttime share of entertainment showed weak associations with financial strain ($P_{\mathrm{FDR}}\in[0.072, 0.096]$).

Across the broader period, no activity-specific association remained significant after FDR correction. However, weak associations with mobile loneliness were observed for shorter average sessions in hedonic usage ($\beta=-0.307$, 95\% CI $[-0.521, -0.093]$, $P_{\mathrm{FDR}}=0.070$, $N=252$) and shopping ($\beta=-0.181$, 95\% CI $[-0.329, -0.034]$, $P_{\mathrm{FDR}}=0.097$, $N=355$), longer average sessions in social communication ($\beta=0.209$, 95\% CI $[0.058, 0.360]$, $P_{\mathrm{FDR}}=0.070$, $N=357$), and greater variability in hedonic usage session durations ($\beta=0.240$, 95\% CI $[0.040, 0.439]$, $P_{\mathrm{FDR}}=0.097$, $N=252$). On desktop, more effective active hours in shopping showed a weak association with greater loneliness ($\beta=0.150$, 95\% CI $[0.046, 0.254]$, $P_{\mathrm{FDR}}=0.067$, $N=862$). No other overall or activity-specific associations survived correction for multiple comparisons.

\subsubsection{Country-specific analyses}

We repeated all analyzes separately for Germany and France (see Table~\ref{tab:country_results} in the Multimedia Appendix) and examined the overlap in significant associations ($P_{\mathrm{FDR}}<.05$) with the above analysis. Of the nine significant associations identified above, four were also significant in France and none in Germany. Additional significant associations were observed, varying across outcomes, devices, and observation periods.

During the first lockdown period, for mental-health in Germany, greater mobile time spent on social communication ($\beta=0.741$, 95\% CI $[0.378, 1.103]$, $P_{\mathrm{FDR}}<0.001$, $N=129$) and less desktop time spent on games ($\beta=-0.511$, 95\% CI $[-0.799, -0.224]$, $P_{\mathrm{FDR}}=0.004$, $N=236$) were associated with greater reported mental-health impact. Greater effective active hours in desktop gaming were associated with lower mental-health impact ($\beta=-0.844$, 95\% CI $[-1.394, -0.294]$, $P_{\mathrm{FDR}}=0.037$, $N=236$). In France, greater effective active hours of mobile entertainment ($\beta=0.885$, 95\% CI $[0.358, 1.413]$, $P_{\mathrm{FDR}}=0.014$, $N=106$) and desktop productivity ($\beta=0.418$, 95\% CI $[0.166, 0.669]$, $P_{\mathrm{FDR}}=0.016$, $N=438$) were associated with greater mental-health impact.

For financial strain, associations were observed in France, where greater effective active hours of mobile entertainment ($\beta=0.552$, 95\% CI $[0.206, 0.899]$, $P_{\mathrm{FDR}}=0.025$, $N=104$) and desktop gaming ($\beta=0.351$, 95\% CI $[0.119, 0.583]$, $P_{\mathrm{FDR}}=0.042$, $N=298$) were associated with greater financial strain.

For sleep impact, a higher nighttime share of desktop social communication ($\beta=-0.426$, 95\% CI $[-0.695, -0.157]$, $N=255$), productivity ($\beta=-0.452$, 95\% CI $[-0.745, -0.158]$, $N=258$), and shopping ($\beta=-0.312$, 95\% CI $[-0.529, -0.095]$, $N=258$) were associated with better sleep in France ($P_{\mathrm{FDR}}=0.018$, $0.018$, and $0.023$, respectively).

For loneliness, greater effective active hours of desktop shopping ($\beta=0.346$, 95\% CI $[0.176, 0.516]$, $P_{\mathrm{FDR}}<0.001$), productivity ($\beta=0.256$, 95\% CI $[0.115, 0.397]$, $P_{\mathrm{FDR}}=0.003$), and information seeking ($\beta=0.218$, 95\% CI $[0.074, 0.363]$, $P_{\mathrm{FDR}}=0.014$) were associated with greater loneliness in France (all $N=433$).

During the broader COVID-year, for mental-health impact, greater mobile time spent on productivity ($\beta=0.923$, 95\% CI $[0.474, 1.372]$, $P_{\mathrm{FDR}}<0.001$, $N=191$) and more mobile brief check-ins in information seeking ($\beta=0.897$, 95\% CI $[0.336, 1.457]$, $P_{\mathrm{FDR}}=0.036$, $N=191$) were associated with greater mental-health impact in Germany. In France, greater effective active hours of desktop shopping ($\beta=0.431$, 95\% CI $[0.166, 0.697]$, $P_{\mathrm{FDR}}=0.021$, $N=474$) and productivity ($\beta=0.374$, 95\% CI $[0.110, 0.637]$, $P_{\mathrm{FDR}}=0.038$, $N=474$) were associated with greater mental-health impact.

For financial strain, more overall mobile brief check-ins ($\beta=0.284$, 95\% CI $[0.056, 0.512]$, $P_{\mathrm{FDR}}=0.044$, $N=188$) and greater mobile time spent on productivity ($\beta=0.346$, 95\% CI $[0.101, 0.591]$, $P_{\mathrm{FDR}}=0.040$, $N=188$) were associated with greater strain in Germany. In France, a higher nighttime share of overall mobile activity ($\beta=-0.248$, 95\% CI $[-0.447, -0.050]$, $P_{\mathrm{FDR}}=0.029$, $N=167$) and mobile social communication ($\beta=-0.301$, 95\% CI $[-0.472, -0.130]$, $P_{\mathrm{FDR}}=0.008$, $N=167$) were associated with lower financial strain.

\subsection{Associations between behavioral response trajectories and response profiles with psychosocial well-being}

Building on the tempo and timing results and the heterogeneous behavioral trajectories illustrated in Figure~\ref{fig:behavioral_response_profiles}, we next examined whether the magnitude, timing, and persistence of behavioral changes after the onset of the first lockdown were associated with retrospectively reported psychosocial experiences during lockdown. We analyzed four response trajectory measures separately and additionally described response profiles and its associations with psychosocial well-being. 

\subsubsection{Behavioral response trajectories}

We first characterized individual behavioral trajectories using four continuous measures: peak magnitude, time to peak, late displacement, and post-peak return (see Methods).
%(1) peak magnitude, the largest absolute deviation from the pre-lockdown baseline activity;
% , where baseline activity was calculated as mean pre-lockdown time spent online;
%(2) time to peak, the time between lockdown onset and the maximum deviation;
% measuring how quickly this maximum deviation occurred after the lockdown onset; 
%(3) late displacement, the signed deviation from baseline
% indicating whether the digital activity remained above or below baseline 
%during the final two observation weeks; (4) and post-peak return, the extent to which digital activity returned towards baseline after its maximum deviation.
% during the final observational period. 
These measures were adjusted for the corresponding changes in 2019 to account for seasonal variation (see Section~\ref{measures} in Measures). Associations with psychosocial well-being were examined using separate regression models for overall behavior and for each activity category, estimated separately for desktop and mobile trajectories. Models controlled for age group, gender, and country.
% were adjusted for age group and gender with additional adjustment for country. 
Overall models controlled for changes in total volume, and activity-specific model controlled for changes in time spent on the corresponding activity.

% These measures were adjusted for corresponding changes in 2019 to account for seasonal variation (see Section 1.3.5 in Measures). Associations with psychosocial well-being were examined using separate regression models for overall behavior and for each activity category, estimated separately for desktop and mobile trajectories. Models were adjusted for age group and gender, with additional adjustment for country in main analyses. Overall models controlled for changes in total volume, and activity-specific models controlled for changes in time spent on the corresponding activity.

For overall desktop and mobile behavior, none of the four continuous response-dynamics measures showed associations with psychosocial well-being after FDR correction in the main sample ($P_{\mathrm{FDR}} \geq .10$). Activity-specific analyses highlighted two associations on mobile devices. Greater post-peak return in gaming activity was associated with lower financial strain ($\beta=-0.279$, 95\% CI $[-0.464,-0.094]$, $P_{\mathrm{FDR}}=.045$, $N=200$), and a later peak in shopping activity was associated with greater financial strain ($\beta=0.305$, 95\% CI $[0.102,0.508]$, $P_{\mathrm{FDR}}=.045$, $N=233$). No desktop activity-specific continuous associations survived FDR correction in the main model.

Country-specific analyses revealed additional associations. In Germany, greater peak magnitude in overall desktop activity was associated with higher reported mental-health impact ($\beta=0.374$, 95\% CI $[0.060,0.687]$, $P_{\mathrm{FDR}}=.078$, $N=366$). For overall mobile behavior, greater late displacement was associated with poorer sleep impact ($\beta=0.727$, 95\% CI $[0.113,1.340]$, $P_{\mathrm{FDR}}=.081$, $N=75$). In France, a later peak in overall mobile activity was associated with poorer sleep impact ($\beta=0.922$, 95\% CI $[0.182,1.662]$, $P_{\mathrm{FDR}}=.058$, $N=65$).

Activity-specific analyses identified further associations. In Germany, greater post-peak return in mobile gaming was associated with lower financial strain ($\beta=-0.409$, 95\% CI $[-0.654,-0.164]$, $P_{\mathrm{FDR}}=.030$, $N=109$). In France, greater post-peak return in desktop information seeking was associated with greater loneliness ($\beta=0.247$, 95\% CI $[0.097,0.398]$, $P_{\mathrm{FDR}}=.036$, $N=433$), while greater late displacement in mobile shopping showed weaker evidence of an association with greater perceived mental-health impact ($\beta=0.627$, 95\% CI $[0.210,1.044]$, $P_{\mathrm{FDR}}=.090$, $N=107$).

\subsubsection{Response profiles}

We next examined whether combinations of these trajectory metrics were associated with psychosocial well-being outcomes by identifying behavioral response profiles. Using k-means clustering ($k=3$) on the four standardized, seasonality adjusted trajectory measures, separately by country, device and activity category, we identified groups of participants with similar behavioral responses. The choice of three clusters was motivated by three broad patterns of behavioral change: limited/transient, persistent increase, and persistent decreases. Limited/transient responses involved relatively small or short-lived deviations from baseline, and persistent increases and decreases were characterized by activity remaining above or below baseline later in the observation period.
We then compared psychosocial well-being outcomes across these profiles using regression models adjusted for age group, gender and country. Individual profiles was entered as a categorical predictor in the regression models ($\Mprofile$ and $\MprofileAct$). Regression coefficients represent differences between participants belonging to a given profile and reference profile, using HC3 robust standard errors and correction for multiple comparisons (see Section~\ref{statistical_analysis}). 
% \red{need to describe this model here high-level (not sure where cluster goes in the model specification; is there a equation in Methods? which one? ; also it would be good to be clear in this paragraph why $k=3$. Anna: updated}

Country-specific analyses identified several activity-specific profile associations. In France, persistent decreases in desktop shopping were associated with lower perceived mental-health impact relative to limited/transient responses ($\beta=-1.001$, 95\% CI $[-1.675,-0.328]$, $P_{\mathrm{FDR}}=.050$, $N=438$). Persistent increases in desktop social communication showed weaker evidence of an association with greater loneliness ($\beta=0.556$, 95\% CI $[0.163,0.950]$, $P_{\mathrm{FDR}}=.078$, $N=431$).

In Germany, a close to a baseline persistent increase-like profile in desktop hedonic activity was associated with poorer sleep impact relative to the reference limited/transient profile ($\beta=1.574$, 95\% CI $[0.584,2.563]$, $P_{\mathrm{FDR}}=.026$, $N=126$). Persistent increases in mobile gaming were associated with greater financial strain relative to limited/transient responses ($\beta=1.413$, 95\% CI $[0.554,2.272]$, $P_{\mathrm{FDR}}=.018$, $N=109$). Close to a baseline persistent decrease-like profile in mobile information seeking was associated with greater loneliness relative to the reference limited/transient profile ($\beta=0.710$, 95\% CI $[0.194,1.227]$, $P_{\mathrm{FDR}}=.099$, $N=129$).

Overall, associations between behavioral trajectories and reported psychosocial well-being were more prominent for specific activities than for overall desktop or mobile behavior. More broadly, the profile results indicated that neither the direction nor the persistence of behavioral change was consistently associated with better or worse psychosocial well-being. These associations should be interpreted cautiously given the smaller samples in some activity-specific analyses and the observational nature of the data.

\section{Discussion}

%%%% MO's notes:
%%% Across the four outcomes, daily rhythm explained an additional 4.3 percentage points of variance on average (Figure~\ref{fig:nested}).

Our results show that the COVID-19 pandemic was accompanied by changes in both usage volume and temporal organization of digital behavior. During the first lockdown, usage volume increased on both desktop and mobile devices, alongside changes in the tempo and timing. These changes varied across individuals and were generally smaller over the broader February--December period. Despite these shifts, changes in overall usage volume showed few associations with self-reported psychosocial well-being during the first lockdown. Instead, associations more often involved changes in tempo and timing, overall and within specific activities, with differences across psychosocial outcomes, devices, and observation periods. The analyses on response dynamics further showed that behavioral changes unfolded differently across individuals, with some activity-specific patterns associated with psychosocial well-being. Together, these findings suggest that understanding digital behavior during the pandemic requires examining not only how much time people spent online, but also how their activity was organized and how it evolved over time.

\subsection{Temporal organization across different timescales}

Overall usage duration is a conventional measure of digital activity \cite{Ryding2020,Ren2026,Bekalu2023}, but it provides limited information about how that activity is organized. Recent research has emphasized the importance of examining different patterns and contexts of digital behavior, beyond time spent online \cite{Belal2026,Choi2024}. Our findings support this distinction, as measures of tempo and timing provided additional explanatory information about psychosocial well-being beyond overall usage volume, particularly on mobile devices. Similar amounts of time online may reflect different patterns of activity, such as longer sessions, more frequent brief interactions, or activity spread across different hours of the day. These findings are consistent with previous research suggesting that associations between digital behavior and well-being depend on both the amount and organization of online activity \cite{Wang2026,Belal2026,Wang2026_acta,Joinson2025}.

Another important distinction is the timescale of digital behavior. While session patterns and daily rhythms describe how activity is organized within days, behavioral response dynamics capture how activity evolves over the weeks following lockdown onset. We observed considerable variation in these trajectories, including persistent increases, persistent decreases, and limited or temporary changes in activity. These measures capture different aspects of behavior: individuals with similar average changes in usage volume may differ in the magnitude, timing, and persistence of their responses, while those with similar response trajectories may organize their daily activity differently.

Examining both timescales therefore provides a more complete picture of digital behavior, capturing how activity is organized within days and how it evolves following a disruption. Our findings also highlight the importance of the observation period. Changes in usage volume and tempo and timing were generally more pronounced during the first lockdown than across the broader February--December period, while their associations with psychosocial well-being also varied between periods. This is consistent with previous research suggesting that some behavioral changes during the pandemic gradually returned toward pre-pandemic levels \cite{Nutley2023,Polyakova2024}. Together, these findings indicate that the duration of the observation period matters when interpreting changes in digital behavior, as patterns observed during the initial lockdown may differ from those seen over a longer period.

\subsection{Different dimensions of online behavior and psychosocial well-being}

Associations with psychosocial well-being varied across behavioral measures and outcomes. During the first lockdown, increases in mobile effective active hours were associated with greater perceived mental health impact, financial strain, and sleep impact. Unlike usage duration, effective active hours capture how widely and evenly activity is distributed across the day rather than how much time is spent online. Previous research has linked persistent checking, problematic smartphone use, and fear of missing out to poorer mental health \cite{Elhai2016,Tng2024,Yang2020}, although effective active hours do not directly measure these behaviors. Changes in daily routines may offer another explanation, as disruptions to these routines during lockdown have been associated with poorer mental health \cite{Lees2023,Cepni2025}. Changes in sleep routines may also have influenced the timing and distribution of digital activity \cite{Gupta2020}. Future research should aim to disentangle these associations by examining how changes in digital activity and daily routines relate to one another and to psychosocial well-being.

Loneliness showed a different pattern, with associations mainly involving desktop usage volume and temporal organization. Greater overall desktop usage was associated with greater loneliness in both observation periods, while greater desktop effective active hours were associated with loneliness over the broader COVID-year period. These findings are consistent with previous research linking greater screen exposure with loneliness \cite{Qirtas2023}. In contrast to the mobile daily-rhythm associations observed for mental health, financial strain, and sleep, the findings for loneliness suggest that different behavioral measures may be informative for different psychosocial outcomes. Desktop use is often more sustained than mobile use \cite{Brhl2018,Nawaz2024}, and changes in desktop activity may partly reflect shifts in work, information seeking, or opportunities for interaction during lockdown. However, browsing traces alone provide limited information about the reasons behind these changes.

Financial strain was associated with several activity-specific measures. During the first lockdown, increases in mobile effective active hours and the nighttime share of mobile gaming were associated with greater financial strain. On desktop, a higher nighttime share of entertainment, more frequent brief check-ins in productivity, and greater variability in shopping session durations showed weaker evidence of associations after multiple-testing correction. Research on the relationship between digital behavior and financial uncertainty remains limited, although studies conducted during the pandemic have linked financial uncertainty to increased social media use \cite{Bartosiak2026} and identified it as a source of stress \cite{Zhang2026}. Previous studies have also reported increased engagement with gaming and entertainment during stressful periods and lockdowns \cite{Pahayahay2020,Barr2022}, including their potential role in coping with stress and supporting well-being \cite{Khalili-Mahani2019,Nilsson2022}. Our findings suggest that financial strain may also be related to when and how people engage with them. Further research is needed to understand how different dimensions of digital behavior change in response to financial uncertainty and how these changes relate to financial strain.

Behavioral response dynamics provided another perspective by capturing the magnitude, timing, and persistence of changes following lockdown onset. For example, greater post-peak return in mobile gaming was associated with lower financial strain, whereas a later peak in mobile shopping was associated with greater financial strain. Response profiles further showed that persistent behavioral changes were associated with different psychosocial outcomes depending on the activity. Previous research on smartphone usage during COVID-19 similarly documented differences in the timing and persistence of behavioral changes across activities, with some activities returning to pre-lockdown levels, and others remaining elevated \cite{liu_shock_2023}. Our finding extend this idea by examining how these different patterns of behavioral change relate to psychosocial well-being. 

% \red{we need literature here in similar style of the previous paragraphs. Anna:added here and next line } 

%In France, persistent decreases in desktop shopping were associated with lower perceived mental-health impact than limited or transient responses. In Germany, a persistent increase in desktop hedonic activity was associated with more sleep problems than a limited or transient response. 

These findings suggest that the persistence or direction of behavioral change alone provides limited information about its relationship with psychosocial well-being. Similarly, a return toward pre-lockdown activity levels describes a change in browsing behavior rather than necessarily indicating an improvement in well-being. Previous longitudinal study on COVID-19 highlighted heterogeneous mental health responses \cite{pierce_mental_2021}. And changes in health behaviors, including screen time, physical activity and snacking generally did not predict changes in symptoms of anxiety, depression and loneliness \cite{mata_health_2021}. 

\subsection{Variation across devices, activities, and countries}

Differences across devices and activities suggest that online behavior should not be treated as a uniform form of digital engagement. On mobile devices, associations involving tempo and timing were more evident for mental-health impact, financial strain, and sleep impact, whereas desktop usage volume and rhythm were more closely associated with loneliness. Associations also varied by activity type and psychosocial outcome. For example, response trajectories in information seeking and social communication were associated with loneliness, whereas mobile gaming and shopping dynamics were associated with financial strain. Most of these activity-specific associations were not observed in overall usage measures, suggesting that combining different activities into total usage time may obscure associations related to specific types of online behavior. These findings indicate that both device type and activity type are important when examining relationships between digital behavior and psychosocial well-being. Country-specific analyses further identified associations that were not consistently observed across Germany and France. These findings highlight the importance of examining whether associations identified in one country can be generalized.

\subsection{Implications}

Our findings have several implications for research on digital behavior and psychosocial well-being. First, they highlight the importance of moving beyond overall screen time as the only measure of digital behavior. Usage duration provides a useful summary of behavioral change but may conceal differences in session patterns, daily rhythms, and activity-specific engagement. The additional explanatory information provided by tempo and timing suggests that these measures should be examined alongside usage volume when investigating associations with psychosocial well-being.

Second, behavioral change should be studied as a process rather than solely as a difference between two observation periods. Measures of peak magnitude, timing, late displacement, and post-peak return help distinguish temporary changes from sustained behavioral patterns, while behavioral response profiles summarize combinations of these characteristics. Such measures may be useful for understanding how individuals adapt their digital behavior following disruptions to everyday routines.

Third, associations between digital behavior and psychosocial well-being should be examined with a multidimensional framework, considering usage volume, temporal organization, activity type, device and country. Future work should consider them all to distinguish how much time individuals spend online, how they organize that time and how this behavior evolves. Associations with psychosocial well-being differed across feature families, activity types, and devices. Greater usage duration, activity distributed across more hours of the day, or persistent changes were not consistently associated with better or worse outcomes. Activity-specific analyses also identified associations that were not evident in overall measures, indicating the importance of considering both the type of activity and how it is organized. The framework proposed in this study provides a methodological basis for such analyses. 
%Therefore....needs to be check together as a complex ....check methodological ocntribution
%ourth, country-specific analyses revealed further variation between Germany and France, although country itself was not a significant covariate in the combined models. Differences in population characteristics, cultural context, and lockdown restrictions may partly explain these findings. Larger and more diverse samples, together with formal tests of country-level differences, are needed to examine these possible explanations.

Fourth, changes in digital behavior should not be interpreted as necessarily beneficial or harmful to psychosocial well-being. Return to pre-disruption activity levels should not necessarily be interpreted as better well-being, and persistent behavioral changes should not necessarily be interpreted as poorer well-being. Future studies can account for individual patterns and activity contexts rather than solely rely on usage duration or deviations from baseline behaviour as indicators of well-being. 

Finally, the proposed framework may be useful for studying behavioral adaptation beyond the COVID-19 pandemic. Natural disasters, economic or political uncertainty, and major life transitions can disrupt everyday routines and change how people engage with digital technologies. Longitudinal digital traces, combined with individual baselines, could help examine how these changes develop over time and relate to psychosocial well-being.

\subsection{Limitations}

  Our analyses are observational and therefore do not establish the direction of the relationship between digital behavior and psychosocial well-being. Changes in digital use may reflect responses to poorer well-being, contribute to it, or both. Psychosocial outcomes were assessed using single survey items rather than multi-item clinical scales, which limits measurement precision to self-reported perception of psychosocial well-being. Although the trace data provide detailed longitudinal records of digital activity, they do not capture the motivational context in which a behavior occurred; the same activity may therefore reflect very different underlying experiences across individuals. The desktop and mobile samples were not identical, and device-specific findings should not be interpreted as direct within-person comparisons across devices. Country-specific and activity-specific analyses involved smaller analytical samples, potentially reducing the precision of regression estimates. Although some associations were identified in only one of the two countries, differences in associations between Germany and France were not formally tested. These differences may reflect variations in cultural context, lockdown restrictions, or population characteristics, but the contribution of each factor remains unclear \cite{indexmundiGermanyFrance,Grothaus2021,Lopez-Fernandez2023}. Larger and more diverse country samples, together with formal tests of cross-country differences could shed more light on this issue in future.
  % , are needed to establish whether these associations are context-specific or generalizable across national settings. 
  Finally, the behavioral response profiles provide a simplified representation of individual response trajectories. The number of clusters and the threshold used to distinguish limited/transient from persistent responses were operational choices. Future research could examine the robustness of these profiles to alternative clustering specifications and classification thresholds, or explore alternative approaches to characterizing behavioral adaptation over time. 
  %several associations differed across Germany and France, indicating that some behavioral patterns may be context-specific rather than generalizable across national settings. Several activity-specific associations were estimated on small samples. Future work can highlight better ways of trajectories classifications and recovery profiling. 

%reads as limitation, move/check
%Country-specific analyses also showed differences between Germany and France, although country was not a statistically significant covariate in the combined models. These differences may reflect variations in cultural context, lockdown restrictions, or population characteristics, but the contribution of each factor remains unclear \cite{indexmundiGermanyFrance,Grothaus2021,Lopez-Fernandez2023}. As differences in associations between countries were not formally tested, these findings should not be interpreted as evidence of country-level effects, but they highlight the importance of examining whether associations identified in one population generalize to others. 

%Larger studies involving more diverse populations and accounting for these contextual factors could help explain how associations between digital behavior and psychosocial well-being vary across countries. Together, these findings emphasize the importance of considering activity type and national context when interpreting associations between digital behavior and psychosocial well-being.

\section{Conclusions}
In conclusion, our findings suggest that changes in overall usage volume alone provide an incomplete picture of the relationship between digital behavior and psychosocial well-being during the COVID-19 lockdown. Temporal organization and activity-specific patterns provided additional information about mental-health impact, financial strain, sleep impact, and loneliness, with associations varying across devices, activities, and observation periods. Response trajectories  analyses further showed that the timing and persistence of behavioral changes were associated with psychosocial experiences in activity-specific ways. These results highlight the importance of examining not only how much people use digital technologies, but also how their usage patterns change over time. Future research could extend this approach through repeated assessments using validated psychological measures and longitudinal designs better suited to investigating potential causal relationships.

% \subsubsection{Future work}

% === Body text Ends ===

\section{Acknowledgments}  % somehow the acknowledgements section is "level 2" in JMIR

%Anna: removed for blind review

 This work was supported by the Helsinki Institute for Information Technology (HIIT) and the Research Council of Finland (RCF). We acknowledge the computational resources provided by the Aalto Science-IT project.

% Acknowledgments and funding information removed for blind review.

% Put the author contributions here

\section{Authors' Contributions}

 All authors contributed to the conceptualization of the study, data curation, and methodology. MB and AK developed and validated the software, performed the data analysis, created the visualizations, and wrote the original draft. JK, MO, MB, and AK carried out the investigation. All authors reviewed and edited the manuscript. JK and MO supervised the project, acquired funding, and provided the resources.

% All authors contributed to the conceptualization of the study, data curation, and methodology. XX and XX developed and validated the software, performed the data analysis, created the visualizations, and wrote the original draft. XX, XX, XX, and XX carried out the investigation. All authors reviewed and edited the manuscript. XX, XX, and XX supervised the project, acquired funding, and provided the resources.

\section{Conflicts of Interest}
Nothing to disclose.

% % \subsubsection{Abbreviations}  % You need to manually change the paragraph style to "Normal" in Word

% % PSw: Natural Language Processing

% % NER: Named Entity Recognition

% % 

% % \subsection{References}

% \bibliographystyle{ama}
% \bibliography{jmir}

% \clearpage
% \subsection{Multimedia Appendix}
% \input{appendix}

% \end{document}

%Bibliography
\bibliographystyle{unsrt}  
\bibliography{references}

\clearpage

\subsection{Data Description}\label{secA1}
Domain and subdomain classifications were initially based on taxonomies used in previous research \cite{Belal2026}. These classifications were then extended by identifying and classifying additional domains and subdomains observed in the German and French datasets, with country-specific additions incorporated where necessary to capture locally relevant digital activity.

\begin{table*}[ht]
\renewcommand{\arraystretch}{1.3}
\centering
\small

\caption{\textbf{Categorization of web domains and mobile applications based on semantic usage type}. 
The table lists representative examples of domains and apps across various categories, grouped separately for desktop web domains and mobile applications. 
The hedonic categories consist of adult and gambling domains and applications.}

\label{semantic_category}

\begin{tabular}{|p{1.5cm}|p{3.2cm}|p{8cm}|}
\hline
\textbf{Platform} & \textbf{Category} & \textbf{Examples of Domains and Apps in the Category} \\
\hline

Domains & Entertainment & youtube.com, twitch.tv, fanfox.net, netflix.com \\
\hline
 & Shopping & amazon.de, ebay.de, vinted.fr, temu.com \\
\hline
 & Social Communication & facebook.com, whatsapp.com, instagram.com, meetic.fr \\
\hline
 & Productivity  & mail.google.com, outlook.live.com, webmail.sfr.fr, docs.google.com \\
\hline
 & Hedonic & pornhub.com, xvideos.com, chaturbate.com, casino770.com    \\
\hline
 & Information seeking & google.com, google.fr, bild.de, lequipe.fr \\
\hline
 & Games & forgeofempires.com, spielaffe.de, ludokado.com, guerretribale.fr \\
\hline
 & Other & gewinn-portal.de, dhl.de, credit-agricole.fr \\
\hline

Apps & Entertainment & YouTube, Netflix, Spotify Music, iTunes Podcasts \\
\hline
 & Shopping & Amazon Shopping, eBay, Vinted.fr, Lidl Plus \\
\hline
 & Social Communication & Facebook, Instagram, Telegram, TikTok, WhatsApp \\
\hline
 & Productivity  & Gmail, GMX Mail, WEB.DE Mail, Google Calendar \\
\hline
 & Information seeking & Google, Yahoo Search, N24 News, n-tv Nachrichten \\
\hline
 & Games & Clash of Clans, Quizduell, Mafia City, 8 Ball Pool, Angry Birds 2 \\
 \hline

  & Other & CM (Cleanmaster) Security FREE, netzclub+, Waze social GPS traffic \& gas, Clock \\

\hline

\end{tabular}

\end{table*}

\begin{table}[htbp]
\centering
\small
\setlength{\tabcolsep}{5pt}
\renewcommand{\arraystretch}{1.15}
\caption{Survey measures of psychosocial well-being. Higher coded values indicate poorer psychosocial well-being.}
\label{tab:psw_measures}
\begin{tabularx}{\textwidth}{
    @{}
    l
    >{\raggedright\arraybackslash}X
    >{\raggedright\arraybackslash}p{3.2cm}
    >{\raggedright\arraybackslash}p{3.2cm}
    @{}
}
\toprule
\textbf{Outcome} & \textbf{Survey item} & \textbf{Response scale} & \textbf{Analysis coding} \\
\midrule
Mental-health  &
``My mental health has suffered a lot from the lockdown period'' &
1 = Not agree at all; 10 = Absolutely agree &
Higher values indicate greater mental-health decline \\

\addlinespace

Financial strain &
``Which of the following best describes the impact of the lockdown on your personal finances?'' &
Five ordered categories ranging from a negative to a positive financial impact &
Coded so that higher values indicate greater financial strain \\

\addlinespace
Sleep Quality &
``During lockdown, did you sleep well?'' &
1 = Not at all; 10 = Absolutely &
Reverse-coded so that higher values indicate poorer sleep \\

\addlinespace

Loneliness &
``I felt lonely'' &
1 = Not agree at all; 5 = Totally agree &
Higher values indicate greater loneliness \\

\bottomrule
\end{tabularx}
\end{table}

\subsection{Digital trace data and activity categorization}

Behavioural features were constructed from longitudinal desktop web-browsing and mobile application-use logs collected in 2019 and 2020. Each activity record contained a participant identifier, timestamp and the number of active seconds associated with the observation. For desktop activity, observed domains and subdomains were assigned activity labels, whereas mobile applications were categorized according to the same classification framework.

\subsection{Construction of behavioural change measures}
\label{features_creation}

All behavioural predictors represent within-person changes
between the relevant observation periods in 2019 and 2020.
For the broader COVID-year analysis, both years were
restricted to 1 February--31 December. For the first
lockdown analysis, the corresponding country-specific
calendar periods were used in both years.

Count and duration measures were transformed using
$\log(1+x)$ before calculating the between-year difference:

\begin{equation}
\Delta \log X_i =
\log(1+X_{i,2020}) -
\log(1+X_{i,2019}).
\end{equation}

Session-duration variability was differenced directly
between years. The transformations of the daily-rhythm
measures are described below.

For the analyses, raw change scores from Germany
and France were combined and standardized across the
combined sample, separately for each device and observation
period. Thus, a one-unit difference in a standardized
predictor represents a one-standard-deviation difference
in behavioural change.

\subsubsection{Overall and activity-specific usage volume ($\Fvol$ and $\FvolAct$)}
\label{feature_volume}

Overall usage volume was measured as average active time
per active day. For each participant and observation period,
active seconds were summed across all recorded activity and
divided by the number of active days. An active day was
defined as a calendar day containing at least one recorded
event with positive active time.

Activity-specific usage volume was calculated separately
for seven categories: entertainment, games, social
communication, information seeking, productivity, shopping,
and hedonic activity. For each category, total active time
was divided by the number of active days in the observation
period.

Both overall and activity-specific volume measures were
log-transformed before calculating the 2020--2019
difference. These measures therefore captured relative
changes in average daily usage rather than differences
in cumulative activity across observation periods.

\subsubsection{ Session Pattern ($\Fsess$) }
\label{feature_sessions}

Session-structure features described how digital activity
was distributed across sessions, independently of total usage duration.

\paragraph{Session construction.}
Activity records were ordered chronologically, and sessions
were reconstructed using device-specific inactivity
thresholds. A new session began when the interval between
the start of an observation and the end of the preceding
observation was at least 30 minutes on desktop or
15 minutes on mobile \cite{google,Bonneux2022}.
Session duration was defined as the elapsed time between
the start of the first observation and the end of the
last observation within a session.

\paragraph{Average session duration.}
For participant $i$ with $N_i$ sessions, average session
duration was calculated as

\begin{equation}
\overline{D}_i =
\frac{1}{N_i}
\sum_{j=1}^{N_i} D_{ij},
\end{equation}

where $D_{ij}$ is the duration of session $j$.
Average session duration was log-transformed before
calculating the between-year difference.

\paragraph{Session-duration variability.}
Variability in session duration was measured using the
coefficient of variation:

\begin{equation}
CV_i^D =
\frac{\operatorname{SD}(D_i)}
{\overline{D}_i}.
\end{equation}

The measure was defined for participants with at least
two sessions and a positive mean session duration.
Higher values indicate greater variability relative
to mean session duration. Between-year changes were
calculated by direct subtraction.

\paragraph{Brief check-ins.}
Brief check-ins were constructed independently of the
session definition. Consecutive activity records were
chained when the gap between them was no more than
5 seconds. A chain was classified as a brief check-in
if its total duration was no more than 2 minutes.

The number of brief check-ins was divided by the number
of active days to obtain the average number of brief
check-ins per active day. This measure was log-transformed
before calculating the between-year difference.

\subsubsection{Daily rhythm of digital activity ($\Frhy$)}
\label{feature_rhythm}

Daily-rhythm features captured how digital activity was
distributed across different hours of the day.

\paragraph{Night-time share.}
Night-time activity was defined as visits started
between 00:00 and 05:59. The proportion of total active
time occurring during this interval was calculated as

\begin{equation}
P^{night}_{it} =
\frac{T^{night}_{it}}{T_{it}},
\end{equation}

where $T^{night}_{it}$ denotes active time during
night-time hours and $T_{it}$ represents total active
time for participant $i$ in observation period $t$.

\paragraph{Effective active hours.}
Effective active hours measured the dispersion of active
time across the 24 hours of the day. For each participant,
the proportion of total active time occurring in each hour
was calculated, and the effective number of active hours
was derived from Shannon entropy:

\begin{equation}
E_i =
\exp\left(
-\sum_{h=1}^{24} p_{ih}\ln p_{ih}
\right),
\end{equation}

where $p_{ih}$ represents the proportion of the
participant's active time occurring during hour $h$,
with zero-probability terms contributing zero.

The measure ranges from 1 to 24, representing the
equivalent number of equally used hours. Higher values
indicate that active time was distributed more evenly
across hours of the day.

\subsubsection{Activity-specific usage structure ($\FsessAct$ and $\FrhyAct$)}
\label{feature_activity_structure}

Activity-specific structural features were calculated
separately for each of the seven activity categories,
using only records assigned to the corresponding category.

Five structural measures were constructed for each category:
average session duration, session-duration variability,
brief check-ins per active day, effective active hours,
and night-time share.

Category-specific sessions were reconstructed from
chronologically ordered records belonging to that category,
using the same inactivity thresholds of 30 minutes for
desktop and 15 minutes for mobile. Average session duration,
session-duration variability, and brief check-ins were
then calculated from the category-specific activity
sequences following the definitions above.

Effective active hours and night-time share were calculated
from the distribution of active time within each category,
rather than from overall digital activity.

All activity-specific features followed the same
transformations and between-year differencing procedures
as their corresponding overall measures.

% \subsection{Joint model Specifications}
% \label{sec:joint_model}

% As a secondary analysis, we estimated joint models that include all seven activities in a single regression. One model was fitted per feature family: time per activity ($\MvolAct$; 7 predictors), session pattern ($\MsessAct$; 3 features $\times$ 7 activities = 21 predictors) and daily rhythm ($\MrhyAct$; effective active hours and night share $\times$ 7 activities = 14 predictors). Unlike the individual models, the joint models use all participants, so a participant who did not use an activity has no value for that activity's features. For such participants, the missing activity-specific change scores were set to zero, and an indicator for non-use of the activity in both years was added to the model, so that the zero does not act as a real change. Participants who started or stopped using an activity between years are not flagged, because that change is itself informative. All joint models adjusted for gender, age group, country and the change in overall time per active day, and used heteroskedasticity-robust (HC3) standard errors. $p$-values were corrected with the Benjamini--Hochberg procedure within each outcome, device and feature family (7, 21 and 14 tests, respectively). 

\clearpage

\section{Additional Results}
\label{additional_results}

\subsection{Changes in Digital Behaviour across years and Country}
\label{additional_changes_in_behaviour}

\begin{table}[htbp]
\centering
\scriptsize
\setlength{\tabcolsep}{3pt}
\caption{Behaviour in 2020 compared with 2019, \textbf{desktop},\textbf{ First lockdown} (same days in 2019 and 2020); the participants of the regressions (combined Germany and France). Paired $t$-test on the regression scale of each feature (log1p for times and check-ins; plain difference for effective active hours, night share and variability). Change: \% change of the typical user for log1p features, difference 2020 $-$ 2019 in the feature unit otherwise, with 95\% CI; the 2019 and 2020 columns are means of the raw feature, which a few heavy users pull up, whereas the change is that of the typical user, so for times and check-ins the two can differ in size or even in direction. Same sign: share of users whose own change has the same direction as the mean change (the sign of the test). $q$: BH-FDR across the features of this table; * $q<.05$, $^{\dagger}$ $.05\le q<.10$ (weak evidence).}
\resizebox{\textwidth}{!}{%
\begin{tabular}{lrrrrrrr}
\toprule
Feature & $N$ & 2019 & 2020 & Change [95\% CI] & Same sign [\%] & $p$ & $q$ \\
\midrule
\multicolumn{8}{l}{\textit{Volume ($\Mvol$)}} \\
Time per active day [min] & 804 & 144.54 & 168.34 & +17.0\% [+12.5, +21.6] & 64 & $<$0.001 & $<$0.001* \\
\addlinespace
\multicolumn{8}{l}{\textit{Time per activity ($\MvolAct$)}} \\
Entertainment [min] & 804 & 20.21 & 25.85 & +44.7\% [+27.8, +63.9] & 62 & $<$0.001 & $<$0.001* \\
Games [min] & 804 & 8.36 & 9.91 & +9.6\% [-4.5, +25.8] & 36 & 0.193 & 0.248 \\
Social communication [min] & 804 & 29.44 & 35.63 & +18.3\% [+5.5, +32.6] & 59 & 0.004 & 0.008* \\
Information seeking [min] & 804 & 11.09 & 14.12 & +25.0\% [+17.4, +33.1] & 63 & $<$0.001 & $<$0.001* \\
Productivity [min] & 804 & 24.72 & 27.52 & +14.2\% [+6.0, +22.9] & 57 & $<$0.001 & $<$0.001* \\
Shopping [min] & 804 & 11.27 & 12.24 & +6.1\% [-3.3, +16.3] & 53 & 0.210 & 0.248 \\
Hedonic [min] & 804 & 4.20 & 3.80 & -12.9\% [-23.2, -1.3] & 34 & 0.031 & 0.050$^{\dagger}$ \\
\addlinespace
\multicolumn{8}{l}{\textit{Session pattern ($\Msess$)}} \\
Average session duration [min] & 804 & 67.36 & 74.30 & +9.4\% [+6.2, +12.7] & 60 & $<$0.001 & $<$0.001* \\
Brief check-ins [per day] & 804 & 12.42 & 14.82 & +12.6\% [+7.9, +17.5] & 58 & $<$0.001 & $<$0.001* \\
Session duration variability [CV] & 804 & 1.03 & 1.03 & +0.003 [-0.014, +0.020] & 50 & 0.708 & 0.708 \\
\addlinespace
\multicolumn{8}{l}{\textit{Daily rhythm ($\Mrhy$)}} \\
Effective active hours [hours] & 804 & 13.47 & 13.30 & -0.172 [-0.335, -0.010] & 54 & 0.037 & 0.054$^{\dagger}$ \\
Night share [share] & 804 & 0.045 & 0.047 & +0.002 [-0.003, +0.006] & 37 & 0.448 & 0.486 \\
\bottomrule
\end{tabular}%
}
\label{tab:first_lockdown_table_desktop}
\end{table}

\begin{table}[htbp]
\centering
\scriptsize
\setlength{\tabcolsep}{3pt}
\caption{Behaviour in 2020 compared with 2019, \textbf{mobile, First lockdown} (same days in 2019 and 2020); the participants of the regressions (combined Germany and France). Paired $t$-test on the regression scale of each feature (log1p for times and check-ins; plain difference for effective active hours, night share and variability). Change: \% change of the typical user for log1p features, difference 2020 $-$ 2019 in the feature unit otherwise, with 95\% CI; the 2019 and 2020 columns are means of the raw feature, which a few heavy users pull up, whereas the change is that of the typical user, so for times and check-ins the two can differ in size or even in direction. Same sign: share of users whose own change has the same direction as the mean change (the sign of the test). $q$: BH-FDR across the features of this table; * $q<.05$, $^{\dagger}$ $.05\le q<.10$ (weak evidence).}
\resizebox{\textwidth}{!}{%
\begin{tabular}{lrrrrrrr}
\toprule
Feature & $N$ & 2019 & 2020 & Change [95\% CI] & Same sign [\%] & $p$ & $q$ \\
\midrule
\multicolumn{8}{l}{\textit{Volume ($\Mvol$)}} \\
Time per active day [min] & 238 & 150.04 & 181.35 & +14.6\% [+6.1, +23.7] & 65 & $<$0.001 & 0.001* \\
\addlinespace
\multicolumn{8}{l}{\textit{Time per activity ($\MvolAct$)}} \\
Entertainment [min] & 238 & 15.37 & 15.24 & +21.2\% [-4.1, +53.1] & 52 & 0.107 & 0.127 \\
Games [min] & 238 & 19.84 & 27.99 & -21.1\% [-42.4, +8.0] & 43 & 0.138 & 0.150 \\
Social communication [min] & 238 & 45.61 & 62.66 & +41.0\% [+19.9, +65.8] & 67 & $<$0.001 & $<$0.001* \\
Information seeking [min] & 238 & 5.99 & 9.48 & +56.6\% [+26.8, +93.4] & 70 & $<$0.001 & $<$0.001* \\
Productivity [min] & 238 & 8.46 & 10.76 & +41.7\% [+19.8, +67.8] & 60 & $<$0.001 & $<$0.001* \\
Shopping [min] & 238 & 4.93 & 5.54 & +18.0\% [-1.0, +40.6] & 60 & 0.064 & 0.104 \\
Hedonic [min] & 238 & 0.64 & 0.64 & +26.3\% [+2.0, +56.4] & 29 & 0.032 & 0.060$^{\dagger}$ \\
\addlinespace
\multicolumn{8}{l}{\textit{Session pattern ($\Msess$)}} \\
Average session duration [min] & 238 & 25.76 & 31.16 & +12.5\% [+6.3, +19.2] & 63 & $<$0.001 & $<$0.001* \\
Brief check-ins [per day] & 238 & 34.01 & 30.52 & -6.5\% [-13.4, +0.8] & 56 & 0.080 & 0.109 \\
Session duration variability [CV] & 238 & 1.57 & 1.47 & -0.102 [-0.151, -0.052] & 63 & $<$0.001 & $<$0.001* \\
\addlinespace
\multicolumn{8}{l}{\textit{Daily rhythm ($\Mrhy$)}} \\
Effective active hours [hours] & 238 & 16.78 & 16.46 & -0.312 [-0.667, +0.042] & 56 & 0.084 & 0.109 \\
Night share [share] & 238 & 0.081 & 0.088 & +0.007 [-0.004, +0.018] & 52 & 0.212 & 0.212 \\
\bottomrule
\end{tabular}%
}
\label{tab:first_lockdown_table_mobile}
\end{table}

\begin{table}[htbp]
\centering
\scriptsize
\setlength{\tabcolsep}{3pt}
\caption{Behaviour in 2020 compared with 2019,\textbf{ desktop, February-December}; the participants of the regressions (combined Germany and France). Paired $t$-test on the regression scale of each feature (log1p for times and check-ins; plain difference for effective active hours, night share and variability). Change: \% change of the typical user for log1p features, difference 2020 $-$ 2019 in the feature unit otherwise, with 95\% CI; the 2019 and 2020 columns are means of the raw feature, which a few heavy users pull up, whereas the change is that of the typical user, so for times and check-ins the two can differ in size or even in direction. Same sign: share of users whose own change has the same direction as the mean change (the sign of the test). $q$: BH-FDR across the features of this table; * $q<.05$, $^{\dagger}$ $.05\le q<.10$ (weak evidence).}
\resizebox{\textwidth}{!}{%
\begin{tabular}{lrrrrrrr}
\toprule
Feature & $N$ & 2019 & 2020 & Change [95\% CI] & Same sign [\%] & $p$ & $q$ \\
\midrule
\multicolumn{8}{l}{\textit{Volume ($\Mvol$)}} \\
Time per active day [min] & 873 & 143.67 & 149.05 & +2.9\% [+0.6, +5.4] & 58 & 0.015 & 0.057$^{\dagger}$ \\
\addlinespace
\multicolumn{8}{l}{\textit{Time per activity ($\MvolAct$)}} \\
Entertainment [min] & 873 & 20.53 & 22.16 & +3.8\% [-3.2, +11.4] & 55 & 0.294 & 0.404 \\
Games [min] & 873 & 8.01 & 8.42 & -3.6\% [-13.3, +7.3] & 47 & 0.504 & 0.546 \\
Social communication [min] & 873 & 28.06 & 28.29 & -7.6\% [-14.1, -0.7] & 51 & 0.032 & 0.070$^{\dagger}$ \\
Information seeking [min] & 873 & 11.39 & 12.60 & +7.3\% [+3.6, +11.1] & 56 & $<$0.001 & 0.001* \\
Productivity [min] & 873 & 24.75 & 25.43 & +2.2\% [-2.3, +6.9] & 52 & 0.342 & 0.404 \\
Shopping [min] & 873 & 11.86 & 12.45 & +5.3\% [+0.6, +10.3] & 56 & 0.028 & 0.070$^{\dagger}$ \\
Hedonic [min] & 873 & 4.15 & 3.95 & -4.0\% [-11.5, +4.2] & 43 & 0.331 & 0.404 \\
\addlinespace
\multicolumn{8}{l}{\textit{Session pattern ($\Msess$)}} \\
Average session duration [min] & 873 & 68.38 & 70.07 & +1.9\% [+0.0, +3.9] & 55 & 0.049 & 0.091$^{\dagger}$ \\
Brief check-ins [per day] & 873 & 12.81 & 13.66 & +2.4\% [-0.4, +5.2] & 54 & 0.096 & 0.156 \\
Session duration variability [CV] & 873 & 1.06 & 1.08 & +0.020 [+0.003, +0.036] & 55 & 0.017 & 0.057$^{\dagger}$ \\
\addlinespace
\multicolumn{8}{l}{\textit{Daily rhythm ($\Mrhy$)}} \\
Effective active hours [hours] & 873 & 14.40 & 14.27 & -0.137 [-0.249, -0.026] & 54 & 0.016 & 0.057$^{\dagger}$ \\
Night share [share] & 873 & 0.048 & 0.049 & +0.000 [-0.002, +0.003] & 42 & 0.776 & 0.776 \\
\bottomrule
\end{tabular}%
}
\label{tab:full_year_table_desktop}

\end{table}

\begin{table}[htbp]
\centering
\scriptsize
\setlength{\tabcolsep}{3pt}

\caption{Behaviour in 2020 compared with 2019,\textbf{ mobile, February-December;} the participants of the regressions (combined Germany and France). Paired $t$-test on the regression scale of each feature (log1p for times and check-ins; plain difference for effective active hours, night share and variability). Change: \% change of the typical user for log1p features, difference 2020 $-$ 2019 in the feature unit otherwise, with 95\% CI; the 2019 and 2020 columns are means of the raw feature, which a few heavy users pull up, whereas the change is that of the typical user, so for times and check-ins the two can differ in size or even in direction. Same sign: share of users whose own change has the same direction as the mean change (the sign of the test). $q$: BH-FDR across the features of this table; * $q<.05$, $^{\dagger}$ $.05\le q<.10$ (weak evidence).}
\resizebox{\textwidth}{!}{%
\begin{tabular}{lrrrrrrr}
\toprule
Feature & $N$ & 2019 & 2020 & Change [95\% CI] & Same sign [\%] & $p$ & $q$ \\
\midrule
\multicolumn{8}{l}{\textit{Volume ($\Mvol$)}} \\
Time per active day [min] & 360 & 149.60 & 161.52 & +9.9\% [+4.4, +15.7] & 59 & $<$0.001 & $<$0.001* \\
\addlinespace
\multicolumn{8}{l}{\textit{Time per activity ($\MvolAct$)}} \\
Entertainment [min] & 360 & 14.48 & 14.52 & +12.6\% [-1.1, +28.1] & 54 & 0.072 & 0.094$^{\dagger}$ \\
Games [min] & 360 & 22.43 & 25.27 & -0.7\% [-20.3, +23.6] & 46 & 0.949 & 0.949 \\
Social communication [min] & 360 & 43.36 & 49.73 & +16.1\% [+6.2, +27.0] & 62 & 0.001 & 0.002* \\
Information seeking [min] & 360 & 6.03 & 8.59 & +53.3\% [+35.6, +73.4] & 71 & $<$0.001 & $<$0.001* \\
Productivity [min] & 360 & 8.53 & 9.57 & +24.3\% [+11.4, +38.6] & 56 & $<$0.001 & $<$0.001* \\
Shopping [min] & 360 & 4.98 & 6.14 & +20.5\% [+10.2, +31.8] & 59 & $<$0.001 & $<$0.001* \\
Hedonic [min] & 360 & 0.34 & 0.50 & +39.5\% [+21.9, +59.8] & 43 & $<$0.001 & $<$0.001* \\
\addlinespace
\multicolumn{8}{l}{\textit{Session pattern ($\Msess$)}} \\
Average session duration [min] & 360 & 25.59 & 26.57 & +7.3\% [+3.4, +11.3] & 64 & $<$0.001 & $<$0.001* \\
Brief check-ins [per day] & 360 & 32.79 & 29.86 & -7.1\% [-11.6, -2.4] & 57 & 0.004 & 0.006* \\
Session duration variability [CV] & 360 & 1.63 & 1.58 & -0.048 [-0.098, +0.002] & 54 & 0.058 & 0.083$^{\dagger}$ \\
\addlinespace
\multicolumn{8}{l}{\textit{Daily rhythm ($\Mrhy$)}} \\
Effective active hours [hours] & 360 & 17.98 & 17.82 & -0.160 [-0.348, +0.029] & 57 & 0.096 & 0.114 \\
Night share [share] & 360 & 0.084 & 0.085 & +0.001 [-0.006, +0.007] & 49 & 0.824 & 0.893 \\
\bottomrule
\end{tabular}%
}
\label{tab:full_year_table_mobile}
\end{table}

\begin{figure}
    \centering
    \includegraphics[width=1\linewidth]{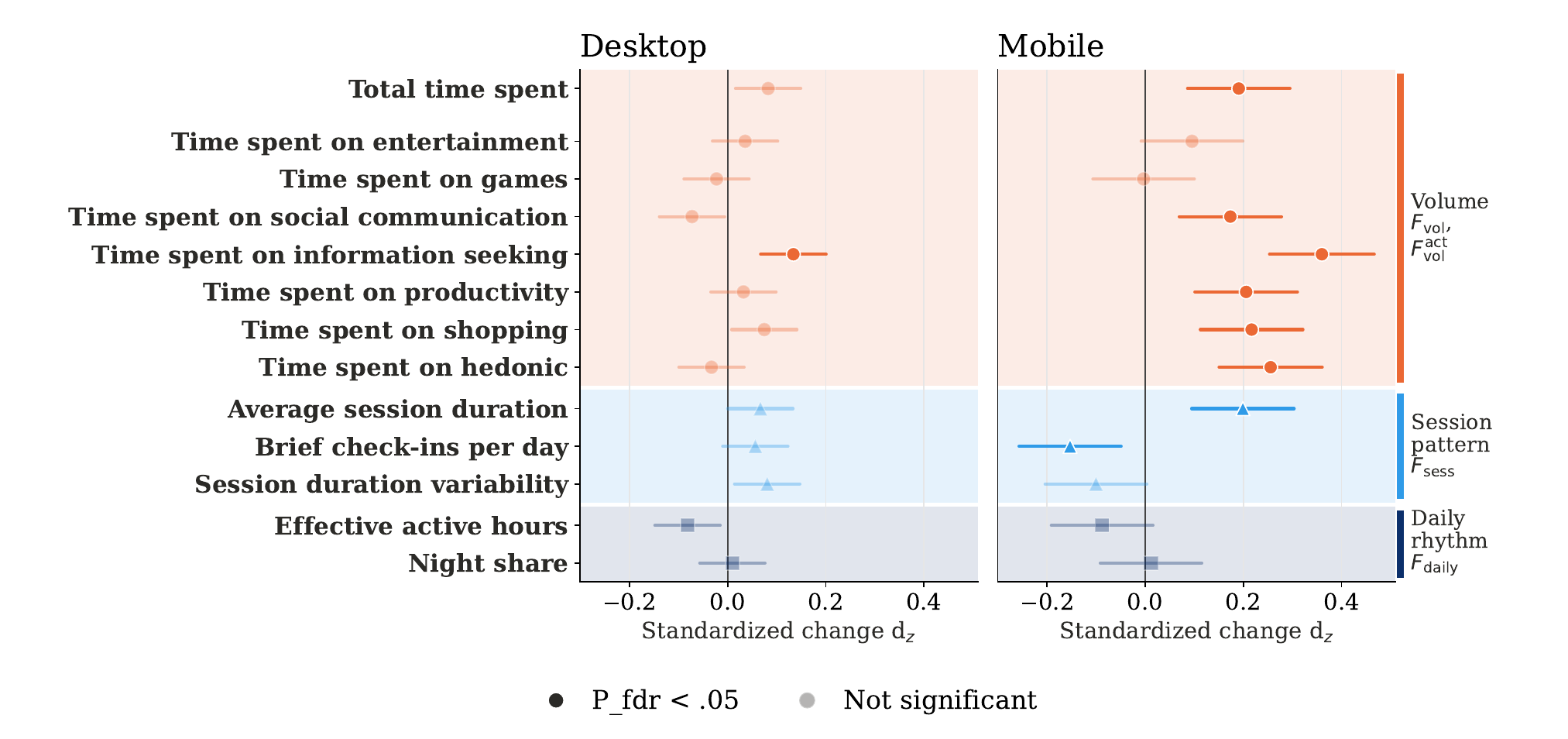}
    \caption{Changes in digital behavior between 2019 and 2020 during covid year. Standardized mean paired differences ($d_z$, with $d_z>0$ indicates higher in 2020) with 95\% CI, for desktop and mobile activity comparing the first lockdown period in 2020 with corresponding calendar period in 2019. Estimates are based on the participants from Germany and France combined. Overall and activity-specific volume was measured as active time per active day. Filled markers indicate $P_{\mathrm{FDR}}<.05$ (paired $t$-test, Benjamini--Hochberg correction across features within each device); faded markers indicate $P_{\mathrm{FDR}}\geq.05$. Colors and shaded bands denote feature families (volume/activity usage, session pattern, daily rhythms).}
    \label{fig:full_year_feature_change}
\end{figure}

\begin{figure}
    \centering
    \includegraphics[width=1\linewidth]{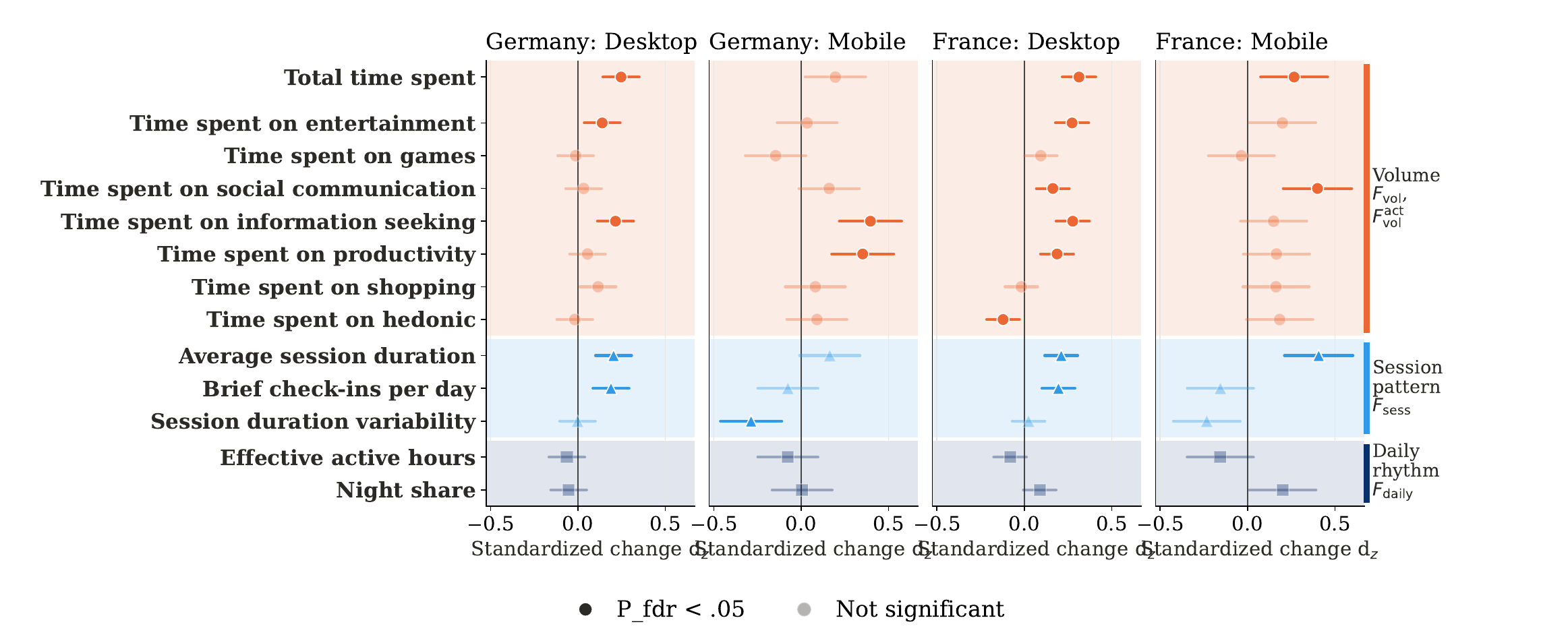}
    \caption{Changes in digital behavior between 2019 and 2020 during the first lockdown. Standardized mean paired differences ($d_z$, with $d_z>0$ indicates higher in 2020) with 95\% CI, for desktop and mobile activity comparing the first lockdown period in 2020 with corresponding calendar period in 2019. Estimates are based on the participants' individual Germany and France data. Overall and activity-specific volume was measured as active time per active day. Filled markers indicate $P_{\mathrm{FDR}}<.05$ (paired $t$-test, Benjamini--Hochberg correction across features within each device); faded markers indicate $P_{\mathrm{FDR}}\geq.05$. Colors and shaded bands denote feature families (volume/activity usage, session pattern, daily rhythms).}
    \label{fig:first_lockdow_indiv_country_feature_change}
\end{figure}

\begin{figure}
    \centering
    \includegraphics[width=1\linewidth]{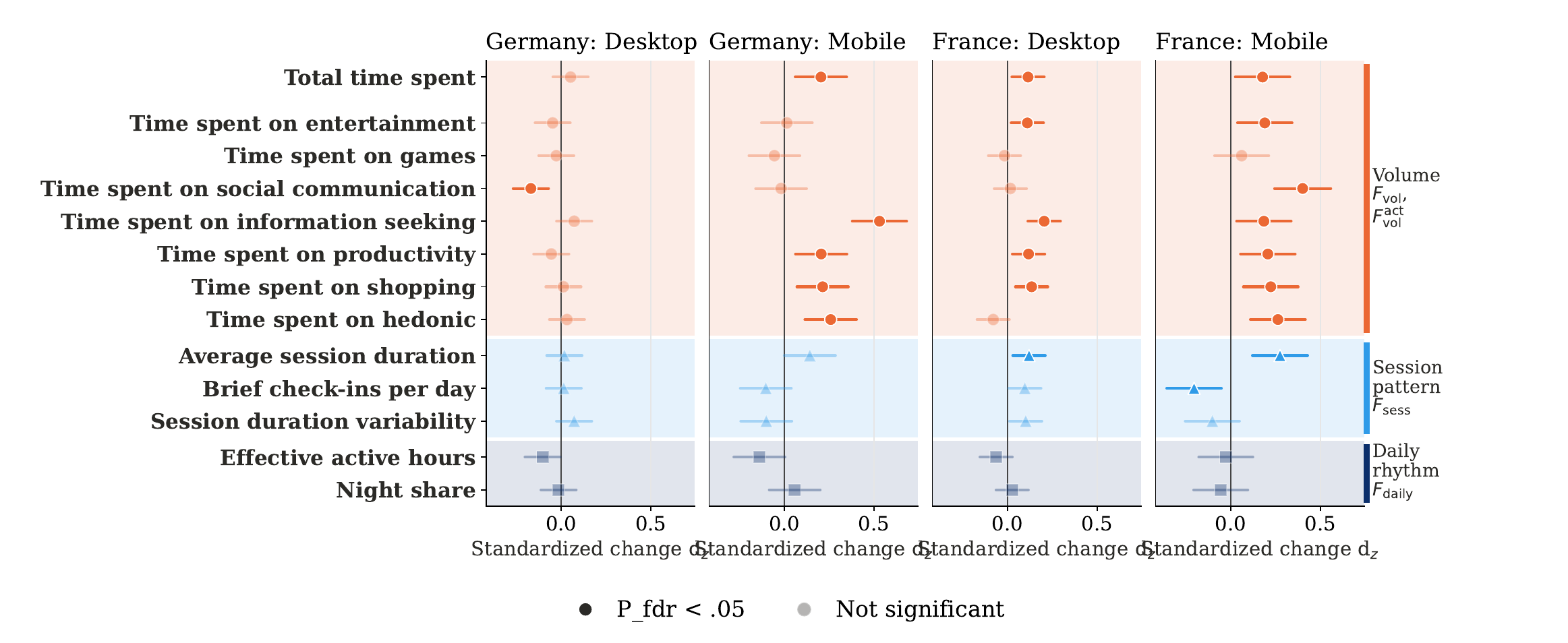}
    \caption{Changes in digital behavior between 2019 and 2020 during the covid year. Standardized mean paired differences ($d_z$, with $d_z>0$ indicates higher in 2020) with 95\% CI, for desktop and mobile activity comparing the first lockdown period in 2020 with corresponding calendar period in 2019. Estimates are based on the participants' individual Germany and France data. Overall and activity-specific volume was measured as active time per active day. Filled markers indicate $P_{\mathrm{FDR}}<.05$ (paired $t$-test, Benjamini--Hochberg correction across features within each device); faded markers indicate $P_{\mathrm{FDR}}\geq.05$. Colors and shaded bands denote feature families (volume/activity usage, session pattern, daily rhythms).}
    \label{fig:full_year_indiv_country_feature_change}
\end{figure}

\subsection{Nested model comparisons}
\label{app:model_comparison_lockdown}

Nested-model comparisons were conducted on a common complete-case sample for each device and psychosocial outcome, adjusting for gender, age group and country. Median sample sizes across the four outcomes were 791.5 for desktop and 235.5 for mobile. Tables 9 to 12 summarize the additional variance explained by each feature block. Joint HC3-robust Wald $F$-tests were used to assess the added predictors, with Benjamini--Hochberg correction across the four outcomes for each comparison.

\paragraph{ Nested model comparisons.}
To test whether usage structure adds to volume, we compare, for example, $\Mvol$ with
\begin{equation}
Y_i = \beta_0 + \beta_1\,\Delta V_i + \sum_{k=1}^{2}\beta_{k+1}\,\Delta R_{ik} + \boldsymbol{\gamma}^{\top}\mathbf{C}_i + \varepsilon_i ,
\end{equation}
that is, $\Mvol$ extended by the daily-rhythm block, which is $\Mrhy$. We report the gain in $R^2$ and test the joint null hypothesis $\beta_2=\beta_3=0$ for the added block with a heteroskedasticity-robust (HC3) Wald $F$ test. The session pattern ($\Msess$) and both blocks together ($\Mstr$) are tested in the same way. For the activity-specific models, each activity is analyzed separately on its users, and the base model contains only the change in time on that activity,
\begin{equation}
Y_i = \beta_0 + \beta_1\,\Delta V_{ia} + \sum_{k=1}^{2}\beta_{k+1}\,\Delta R_{iak} + \boldsymbol{\gamma}^{\top}\mathbf{C}_i + \varepsilon_i ,
\end{equation}
so that the activity's daily rhythm ($\MrhyAct$) is compared with the volume of that same activity ($\MvolAct$); $\MsessAct$ and $\MstrAct$ are tested analogously with the three session features and with all five features, respectively.

\begin{table}[htbp]
\centering
\scriptsize
\setlength{\tabcolsep}{3pt}
\caption{Nested model comparisons, \textbf{desktop}, First Lockdown. $\Delta R^2$: gain in $R^2$ when the block is added; $\Delta R^2_{adj}$ [bootstrap 95\% CI]: gain in adjusted $R^2$ (exploratory, descriptive); $F$: robust (HC3) joint Wald test of the added block (inferential); $q$: BH-FDR across the four outcomes (raw $p$ and corrected $q$ both shown); * $q<.05$, $^{\dagger}$ $.05\le q<.10$ (weak evidence).}
\begin{tabular}{llrrrrrr}
\toprule
Test & Outcome & $N$ & $\Delta R^2$ & $\Delta R^2_{adj}$ [95\% CI] & $F$ (df) & $p$ & $q$ \\
\midrule
$\Msess$ beyond $\Mvol$ & Mental Health & 804 & 0.002 & -0.001 [-0.003, 0.014] & 0.60 (3, 794) & 0.613 & 0.725 \\
 & Sleep Quality & 456 & 0.006 & -0.000 [-0.005, 0.027] & 1.13 (3, 446) & 0.336 & 0.725 \\
 & Loneliness & 794 & 0.004 & 0.001 [-0.003, 0.020] & 0.95 (3, 784) & 0.417 & 0.725 \\
 & Financial Strain & 789 & 0.002 & -0.002 [-0.003, 0.012] & 0.44 (3, 779) & 0.725 & 0.725 \\
\addlinespace
$\Mrhy$ beyond $\Mvol$ & Mental Health & 804 & 0.002 & -0.001 [-0.002, 0.014] & 0.59 (2, 795) & 0.552 & 0.552 \\
 & Sleep Quality & 456 & 0.004 & -0.000 [-0.004, 0.020] & 0.94 (2, 447) & 0.391 & 0.521 \\
 & Loneliness & 794 & 0.002 & -0.000 [-0.002, 0.013] & 0.97 (2, 785) & 0.381 & 0.521 \\
 & Financial Strain & 789 & 0.004 & 0.001 [-0.002, 0.017] & 1.52 (2, 780) & 0.219 & 0.521 \\
\addlinespace
$\Mstr$ beyond $\Mvol$ & Mental Health & 804 & 0.005 & -0.001 [-0.004, 0.021] & 0.61 (5, 792) & 0.695 & 0.695 \\
 & Sleep Quality & 456 & 0.010 & -0.001 [-0.007, 0.034] & 0.96 (5, 444) & 0.441 & 0.673 \\
 & Loneliness & 794 & 0.008 & 0.002 [-0.003, 0.027] & 1.19 (5, 782) & 0.314 & 0.673 \\
 & Financial Strain & 789 & 0.006 & -0.000 [-0.004, 0.024] & 0.86 (5, 777) & 0.505 & 0.673 \\
\bottomrule
\end{tabular}
\label{tab:nested_first_lockdown_desktop}
\end{table}

\begin{table}[htbp]
\centering
\scriptsize
\setlength{\tabcolsep}{3pt}
\caption{Nested model comparisons, \textbf{mobile}, First Lockdown. $\Delta R^2$: gain in $R^2$ when the block is added; $\Delta R^2_{adj}$ [bootstrap 95\% CI]: gain in adjusted $R^2$ (exploratory, descriptive); $F$: robust (HC3) joint Wald test of the added block (inferential); $q$: BH-FDR across the four outcomes (raw $p$ and corrected $q$ both shown); * $q<.05$, $^{\dagger}$ $.05\le q<.10$ (weak evidence).}
\begin{tabular}{llrrrrrr}
\toprule
Test & Outcome & $N$ & $\Delta R^2$ & $\Delta R^2_{adj}$ [95\% CI] & $F$ (df) & $p$ & $q$ \\
\midrule
$\Msess$ beyond $\Mvol$ & Mental Health & 238 & 0.034 & 0.023 [-0.003, 0.086] & 2.96 (3, 228) & 0.033 & 0.080$^{\dagger}$ \\
 & Sleep Quality & 140 & 0.030 & 0.009 [-0.018, 0.126] & 0.90 (3, 130) & 0.444 & 0.592 \\
 & Loneliness & 237 & 0.006 & -0.006 [-0.011, 0.036] & 0.59 (3, 227) & 0.620 & 0.620 \\
 & Financial Strain & 234 & 0.032 & 0.020 [-0.005, 0.086] & 2.82 (3, 224) & 0.040 & 0.080$^{\dagger}$ \\
\addlinespace
$\Mrhy$ beyond $\Mvol$ & Mental Health & 238 & 0.062 & 0.056 [0.013, 0.135] & 7.51 (2, 229) & $<$0.001 & 0.003* \\
 & Sleep Quality & 140 & 0.059 & 0.047 [0.001, 0.137] & 5.14 (2, 131) & 0.007 & 0.009* \\
 & Loneliness & 237 & 0.010 & 0.001 [-0.007, 0.046] & 1.36 (2, 228) & 0.259 & 0.259 \\
 & Financial Strain & 234 & 0.042 & 0.035 [0.002, 0.107] & 5.26 (2, 225) & 0.006 & 0.009* \\
\addlinespace
$\Mstr$ beyond $\Mvol$ & Mental Health & 238 & 0.074 & 0.057 [0.014, 0.141] & 3.59 (5, 226) & 0.004 & 0.015* \\
 & Sleep Quality & 140 & 0.067 & 0.032 [-0.002, 0.167] & 2.12 (5, 128) & 0.067 & 0.089$^{\dagger}$ \\
 & Loneliness & 237 & 0.015 & -0.006 [-0.014, 0.061] & 0.89 (5, 225) & 0.489 & 0.489 \\
 & Financial Strain & 234 & 0.057 & 0.038 [0.005, 0.120] & 2.94 (5, 222) & 0.014 & 0.027* \\
\bottomrule
\end{tabular}
\label{tab:nested_first_lockdown_mobile}
\end{table}

\begin{table}[htbp]
\centering
\scriptsize
\setlength{\tabcolsep}{3pt}
\caption{Nested model comparisons, \textbf{desktop}, COVID Year. $\Delta R^2$: gain in $R^2$ when the block is added; $\Delta R^2_{adj}$ [bootstrap 95\% CI]: gain in adjusted $R^2$ (exploratory, descriptive); $F$: robust (HC3) joint Wald test of the added block (inferential); $q$: BH-FDR across the four outcomes (raw $p$ and corrected $q$ both shown); * $q<.05$, $^{\dagger}$ $.05\le q<.10$ (weak evidence).}
\begin{tabular}{llrrrrrr}
\toprule
Test & Outcome & $N$ & $\Delta R^2$ & $\Delta R^2_{adj}$ [95\% CI] & $F$ (df) & $p$ & $q$ \\
\midrule
$\Msess$ beyond $\Mvol$ & Mental Health & 873 & 0.004 & 0.001 [-0.002, 0.014] & 1.47 (3, 863) & 0.222 & 0.445 \\
 & Sleep Quality & 495 & 0.006 & -0.000 [-0.005, 0.027] & 0.95 (3, 485) & 0.417 & 0.557 \\
 & Loneliness & 862 & 0.003 & 0.000 [-0.003, 0.014] & 1.47 (3, 852) & 0.223 & 0.445 \\
 & Financial Strain & 858 & 0.002 & -0.002 [-0.003, 0.012] & 0.53 (3, 848) & 0.658 & 0.658 \\
\addlinespace
$\Mrhy$ beyond $\Mvol$ & Mental Health & 873 & 0.003 & 0.001 [-0.002, 0.012] & 1.43 (2, 864) & 0.240 & 0.319 \\
 & Sleep Quality & 495 & 0.008 & 0.004 [-0.004, 0.030] & 1.84 (2, 486) & 0.160 & 0.319 \\
 & Loneliness & 862 & 0.008 & 0.006 [-0.001, 0.024] & 3.82 (2, 853) & 0.022 & 0.089$^{\dagger}$ \\
 & Financial Strain & 858 & 0.001 & -0.001 [-0.002, 0.010] & 0.41 (2, 849) & 0.661 & 0.661 \\
\addlinespace
$\Mstr$ beyond $\Mvol$ & Mental Health & 873 & 0.009 & 0.003 [-0.001, 0.023] & 1.86 (5, 861) & 0.098 & 0.197 \\
 & Sleep Quality & 495 & 0.012 & 0.002 [-0.005, 0.039] & 1.20 (5, 483) & 0.306 & 0.408 \\
 & Loneliness & 862 & 0.017 & 0.012 [0.003, 0.036] & 3.92 (5, 850) & 0.002 & 0.006* \\
 & Financial Strain & 858 & 0.003 & -0.003 [-0.004, 0.017] & 0.56 (5, 846) & 0.733 & 0.733 \\
\bottomrule
\end{tabular}
\label{tab:nested_full_year_desktop}
\end{table}

\begin{table}[htbp]
\centering
\scriptsize
\setlength{\tabcolsep}{3pt}
\caption{Nested model comparisons\textbf{, mobile, COVID Year}. $\Delta R^2$: gain in $R^2$ when the block is added; $\Delta R^2_{adj}$ [bootstrap 95\% CI]: gain in adjusted $R^2$ (exploratory, descriptive); $F$: robust (HC3) joint Wald test of the added block (inferential); $q$: BH-FDR across the four outcomes (raw $p$ and corrected $q$ both shown); * $q<.05$, $^{\dagger}$ $.05\le q<.10$ (weak evidence).}
\begin{tabular}{llrrrrrr}
\toprule
Test & Outcome & $N$ & $\Delta R^2$ & $\Delta R^2_{adj}$ [95\% CI] & $F$ (df) & $p$ & $q$ \\
\midrule
$\Msess$ beyond $\Mvol$ & Mental Health & 360 & 0.017 & 0.009 [-0.004, 0.054] & 1.85 (3, 350) & 0.138 & 0.276 \\
 & Sleep Quality & 216 & 0.010 & -0.005 [-0.012, 0.053] & 0.62 (3, 206) & 0.604 & 0.715 \\
 & Loneliness & 357 & 0.004 & -0.005 [-0.007, 0.025] & 0.45 (3, 347) & 0.715 & 0.715 \\
 & Financial Strain & 355 & 0.019 & 0.011 [-0.005, 0.054] & 2.09 (3, 345) & 0.101 & 0.276 \\
\addlinespace
$\Mrhy$ beyond $\Mvol$ & Mental Health & 360 & 0.020 & 0.015 [-0.003, 0.056] & 3.70 (2, 351) & 0.026 & 0.103 \\
 & Sleep Quality & 216 & 0.026 & 0.017 [-0.007, 0.082] & 2.52 (2, 207) & 0.083 & 0.124 \\
 & Loneliness & 357 & 0.011 & 0.005 [-0.004, 0.037] & 2.10 (2, 348) & 0.124 & 0.124 \\
 & Financial Strain & 355 & 0.012 & 0.007 [-0.004, 0.047] & 2.29 (2, 346) & 0.103 & 0.124 \\
\addlinespace
$\Mstr$ beyond $\Mvol$ & Mental Health & 360 & 0.039 & 0.027 [0.004, 0.085] & 3.18 (5, 348) & 0.008 & 0.032* \\
 & Sleep Quality & 216 & 0.045 & 0.023 [-0.007, 0.120] & 1.70 (5, 204) & 0.137 & 0.188 \\
 & Loneliness & 357 & 0.012 & -0.001 [-0.008, 0.042] & 1.01 (5, 345) & 0.411 & 0.411 \\
 & Financial Strain & 355 & 0.026 & 0.012 [-0.004, 0.068] & 1.67 (5, 343) & 0.141 & 0.188 \\
\bottomrule
\end{tabular}
\label{tab:nested_full_year_mobile}
\end{table}

\begin{figure}
    \centering
    \includegraphics[width=1\linewidth]{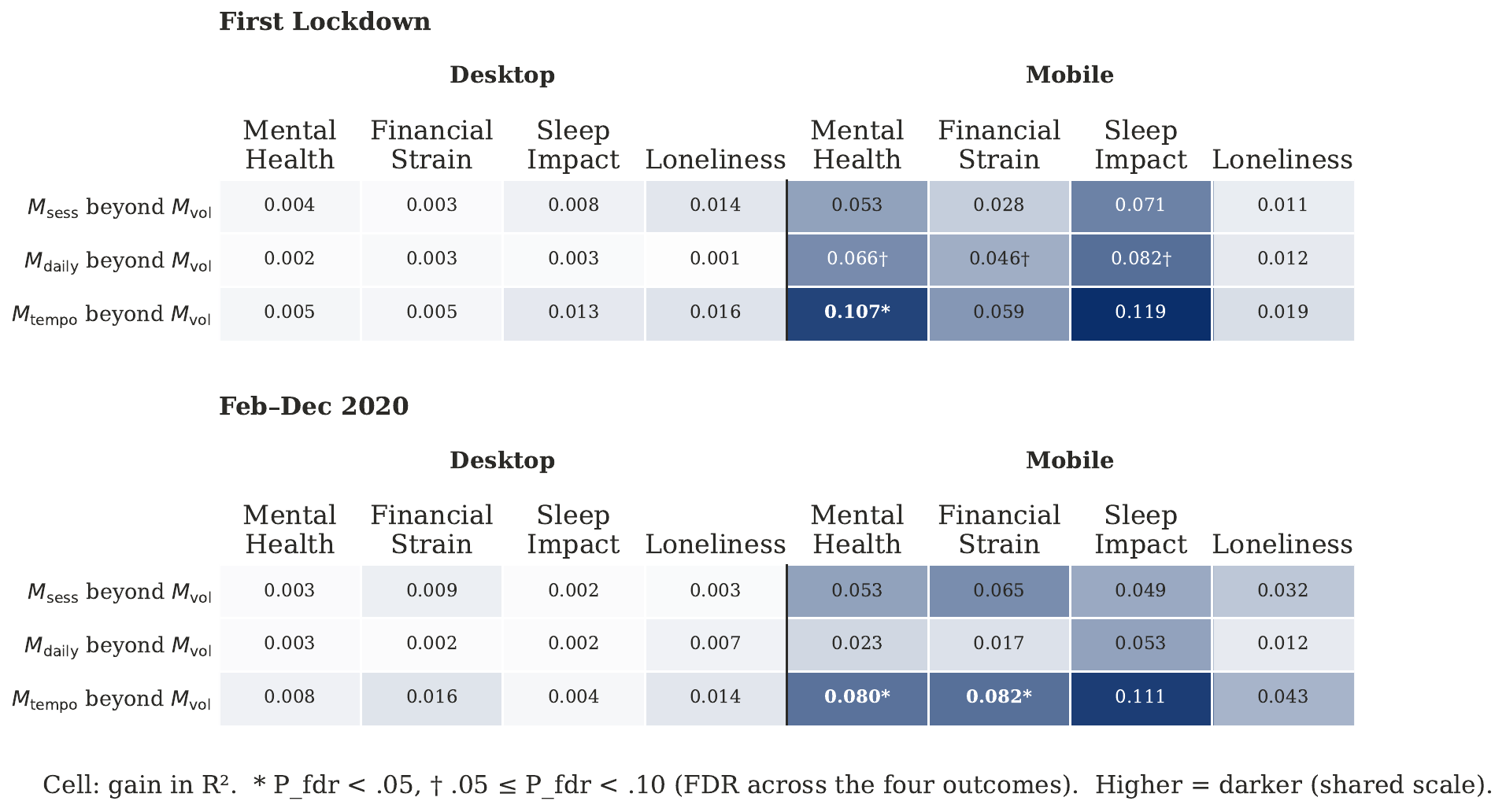}
    \caption{\textbf{Does the structure of use explain psychosocial experiences beyond volume?} Session pattern ($\Msess$), daily rhythm ($\Mrhy$) and both together (usage structure, $\Mstr$) added to total time per active day ($\Mvol$). Cell colour and number: gain in R² when the block is added to the base model; columns: outcome (higher = worse) within device (desktop, mobile); rows of panels: first lockdown and February–December 2020. \textbf{Germany only}. All models control for gender and age group and are compared on a common sample. * joint HC3-robust Wald test significant at Benjamini–Hochberg q < .05, † .05 ≤ q < .10 (BH-FDR across the four outcomes). The colour scale is shared by all panels.
}
    \label{fig:nested_germany}
\end{figure}

\begin{figure}
    \centering
    \includegraphics[width=1\linewidth]{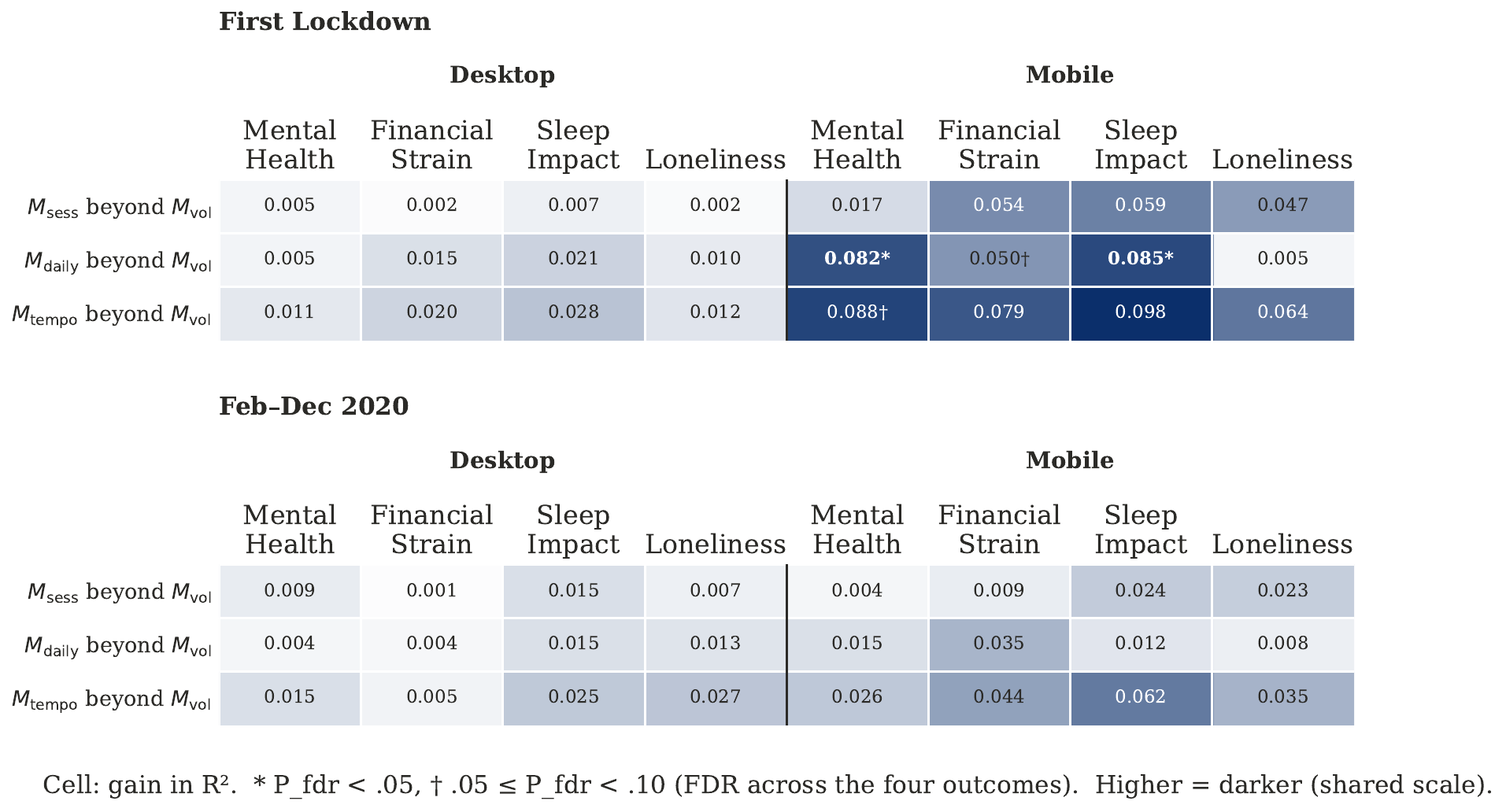}
    \caption{\textbf{Does the structure of use explain psychosocial experiences beyond volume?} Session pattern ($\Msess$), daily rhythm ($\Mrhy$) and both together (usage structure, $\Mstr$) added to total time per active day ($\Mvol$). Cell colour and number: gain in R² when the block is added to the base model; columns: outcome (higher = worse) within device (desktop, mobile); rows of panels: first lockdown and February–December 2020. \textbf{France only}. All models control for gender and age group and are compared on a common sample. * joint HC3-robust Wald test significant at Benjamini–Hochberg q < .05, † .05 ≤ q < .10 (BH-FDR across the four outcomes). The colour scale is shared by all panels.
}
    \label{fig:nested_france}
\end{figure}

\clearpage

\begin{table*}[!t]
\centering
\footnotesize
\setlength{\tabcolsep}{3pt}
\renewcommand{\arraystretch}{1.1}
\caption{Significant ( $P_{\mathrm{FDR}}<.05$) and weak ($^{\dagger}$, $.05\le P_{\mathrm{FDR}}<.10$) associations between changes in digital behavior and psychosocial outcomes, first lockdown. Models: $\Mvol$, overall volume; $\Msess$, session pattern; $\Mrhy$, daily rhythm; $\MsessAct$ and $\MrhyAct$, session pattern and daily rhythm within each of the seven activities (individual models, one per activity, fitted on the users of that activity; the activity is given in bold). $\beta$ is the regression coefficient with its 95\% confidence interval (CI); CIs and two-sided $P$ values use heteroskedasticity-robust (HC3) standard errors. $P_{\mathrm{FDR}}$ values are Benjamini--Hochberg FDR-adjusted within outcome $\times$ device $\times$ feature family ($\Mvol$ contains a single test, $P_{\mathrm{FDR}}$ is N/A). All models adjust for gender, age group, and country; all overall models except $\Mvol$ also adjust for the change in time per active day, whereas activity-specific models adjust for the activity-specific change in volume}
\label{tab:sig_country_first_lockdown}
\begin{tabular}{@{}>{\raggedright\arraybackslash}p{0.07\textwidth}>{\raggedright\arraybackslash}p{0.08\textwidth}>{\raggedright\arraybackslash}p{0.125\textwidth}>{\raggedright\arraybackslash}p{0.235\textwidth}lrrr@{}}
\toprule
\textbf{Device} & \textbf{Model} & \textbf{Outcome} & \textbf{Predictor} & \textbf{$\beta$ [95\% CI]} & \textbf{$P$} & \textbf{$P_{\mathrm{FDR}}$} & \textbf{$N$} \\
\midrule

Desktop & $\Mvol$ & Lonely & Time spent per active day & 0.127~[0.038,~0.217] & 0.005 & N/A & 794 \\
\addlinespace[2pt]
\midrule

 & $\MsessAct$ & Financial Strain & Brief check-ins per day (\textbf{Productivity}) & 0.235~[0.070,~0.400] & 0.005 & 0.072$^{\dagger}$ & 789 \\
 & $\MsessAct$ & Financial Strain & Session duration variability (\textbf{Shopping}) & 0.136~[0.037,~0.234] & 0.007 & 0.072$^{\dagger}$ & 789 \\
\addlinespace[2pt]
 & $\MrhyAct$ & Financial Strain & Night share (\textbf{Entertainment}) & 0.130~[0.036,~0.224] & 0.007 & 0.096$^{\dagger}$ & 783 \\
\addlinespace
Mobile & $\Mrhy$ & Mental Health & Effective active hours & 0.751~[0.362,~1.140] & $<$0.001 & $<$0.001 & 238 \\
 & $\Mrhy$ & Financial Strain & Effective active hours & 0.288~[0.065,~0.511] & 0.011 & 0.023 & 234 \\
 & $\Mrhy$ & Sleep & Effective active hours & 0.643~[0.224,~1.062] & 0.003 & 0.005 & 140 \\
\addlinespace[2pt]
 & $\MrhyAct$ & Mental Health & Effective active hours (\textbf{Shopping}) & 0.555~[0.154,~0.956] & 0.007 & 0.084$^{\dagger}$ & 233 \\
 & $\MrhyAct$ & Mental Health & Night share (\textbf{Hedonic}) & 0.492~[0.108,~0.876] & 0.012 & 0.084$^{\dagger}$ & 126 \\
 & $\MrhyAct$ & Financial Strain & Night share (\textbf{Games}) & 0.196~[0.070,~0.322] & 0.002 & 0.032 & 190 \\
 & $\MrhyAct$ & Lonely & Night share (\textbf{Hedonic}) & 0.277~[0.095,~0.458] & 0.003 & 0.040 & 126 \\
\bottomrule
\end{tabular}
\end{table*}

\begin{table*}[!t]
\centering
\footnotesize
\setlength{\tabcolsep}{3pt}
\renewcommand{\arraystretch}{1.1}
\caption{Significant ( $P_{\mathrm{FDR}}<0.05$) and weak ($^{\dagger}$, $0.05\le P_{\mathrm{FDR}}<0.10$) associations between changes in digital behavior and psychosocial outcomes, February--December 2020. Model shorthands, estimation, and adjustment as in Table~\ref{tab:sig_country_first_lockdown}.}
\label{tab:sig_country_full_year}
\begin{tabular}{@{}>{\raggedright\arraybackslash}p{0.07\textwidth}>{\raggedright\arraybackslash}p{0.08\textwidth}>{\raggedright\arraybackslash}p{0.125\textwidth}>{\raggedright\arraybackslash}p{0.235\textwidth}lrrr@{}}
\toprule
\textbf{Device} & \textbf{Model} & \textbf{Outcome} & \textbf{Predictor} & \textbf{$\beta$ [95\% CI]} & \textbf{$P$} & \textbf{$P_{\mathrm{FDR}}$} & \textbf{$N$} \\
\midrule

Desktop & $\Mvol$ & Lonely & Time spent per active day & 0.110~[0.020,~0.200] & .016 & N/A & 862 \\
\addlinespace[2pt]
\midrule
 & $\Mrhy$ & Lonely & Effective active hours & 0.132~[0.036,~0.229] & .007 & .015 & 862 \\
\addlinespace[2pt]
 & $\MrhyAct$ & Lonely & Effective active hours (\textbf{Shopping}) & 0.150~[0.046,~0.254] & .005 & .067$^{\dagger}$ & 862 \\
\addlinespace
Mobile & $\Msess$ & Financial Strain & Brief check-ins per day & 0.207~[0.027,~0.387] & 0.024 & 0.073$^{\dagger}$ & 355 \\
\addlinespace[2pt]
 & $\Mrhy$ & Mental Health & Effective active hours & 0.422~[0.091,~0.752] & 0.012 & 0.025 & 360 \\
 & $\Mrhy$ & Financial Strain & Effective active hours & 0.179~[0.013,~0.345] & 0.035 & 0.070$^{\dagger}$ & 355 \\
\addlinespace[2pt]
 & $\MsessAct$ & Lonely & Average session duration (\textbf{Hedonic}) & $-$0.307~[$-$0.521,~$-$0.093] & 0.005 & 0.070$^{\dagger}$ & 252 \\
 & $\MsessAct$ & Lonely & Average session duration (\textbf{Social Communication}) & 0.209~[0.058,~0.360] & 0.007 & 0.070$^{\dagger}$ & 357 \\
 & $\MsessAct$ & Lonely & Average session duration (\textbf{Shopping}) & $-$0.181~[$-$0.329,~$-$0.034] & 0.016 & 0.097$^{\dagger}$ & 355 \\
 & $\MsessAct$ & Lonely & Session duration variability (\textbf{Hedonic}) & 0.240~[0.040,~0.439] & 0.018 & 0.097$^{\dagger}$ & 252 \\
\bottomrule
\end{tabular}
\end{table*}

\begingroup
\footnotesize
\setlength{\tabcolsep}{2.5pt}
\renewcommand{\arraystretch}{1.1}
\begin{longtable}{@{}p{0.10\textwidth}p{0.09\textwidth}p{0.29\textwidth}p{0.08\textwidth}p{0.19\textwidth}rrr@{}}
\caption{Significant (FDR $q<.05$) associations between changes in digital behavior and psychosocial outcomes in the country-specific models for Germany and France, for the first lockdown and the COVID year (February--December). Within each outcome, overall models are listed before activity-specific models. Models: $\Mvol$, $\Msess$ and $\Mrhy$, overall volume, session pattern and daily rhythm; $\MvolAct$, $\MsessAct$ and $\MrhyAct$, the same for individual activities (the activity is given in parentheses); (joint), the secondary joint model with all seven activities. $\beta$ is the regression coefficient with its 95\% confidence interval (CI); CIs and two-sided $p$ values use heteroskedasticity-robust (HC3) standard errors. $q$ values are Benjamini--Hochberg FDR-adjusted within outcome $\times$ device $\times$ feature family. Sociodemographic covariates are omitted.}
\label{tab:country_results}\\
\toprule
\textbf{Outcome} & \textbf{Model} & \textbf{Predictor} & \textbf{Device} & \textbf{$\beta$ [95\% CI]} & \textbf{$p$} & \textbf{$q$} & \textbf{$N$} \\
\midrule
\endfirsthead
\toprule
\textbf{Outcome} & \textbf{Model} & \textbf{Predictor} & \textbf{Device} & \textbf{$\beta$ [95\% CI]} & \textbf{$p$} & \textbf{$q$} & \textbf{$N$} \\
\midrule
\endhead
\midrule
\multicolumn{8}{r}{\textit{Continued on next page}} \\
\endfoot
\bottomrule
\endlastfoot
\multicolumn{8}{@{}l}{\textbf{Germany}} \\
\midrule
\multicolumn{8}{@{}l}{\textit{First lockdown}} \\
\midrule
Mental Health & $\MvolAct$ & Time per active day (Social communication) & Mobile & 0.741~[0.378,~1.103] & $<$0.001 & $<$0.001 & 129 \\
 & $\MvolAct$ & Time per active day (Games) & Desktop & $-$0.511~[$-$0.799,~$-$0.224] & $<$0.001 & 0.004 & 236 \\
 & $\MrhyAct$ & Effective active hours (Games) & Desktop & $-$0.844~[$-$1.394,~$-$0.294] & 0.003 & 0.037 & 236 \\
\addlinespace
Financial Strain & \multicolumn{7}{l}{\textit{No significant associations}} \\
\addlinespace
Sleep & \multicolumn{7}{l}{\textit{No significant associations}} \\
\addlinespace
Lonely & \multicolumn{7}{l}{\textit{No significant associations}} \\
\midrule
\multicolumn{8}{@{}l}{\textit{COVID year}} \\
\midrule
Mental Health & $\MvolAct$ & Time per active day (Productivity) & Mobile & 0.923~[0.474,~1.372] & $<$0.001 & $<$0.001 & 191 \\
 & $\MsessAct$ & Brief check-ins per day (Information seeking) & Mobile & 0.897~[0.336,~1.457] & 0.002 & 0.036 & 191 \\
\addlinespace
Financial Strain & $\Msess$ & Brief check-ins per day & Mobile & 0.284~[0.056,~0.512] & 0.015 & 0.044 & 188 \\
\cmidrule(l){2-8}
 & $\MvolAct$ & Time per active day (Productivity) & Mobile & 0.346~[0.101,~0.591] & 0.006 & 0.040 & 188 \\
\addlinespace
Sleep & \multicolumn{7}{l}{\textit{No significant associations}} \\
\addlinespace
Lonely & \multicolumn{7}{l}{\textit{No significant associations}} \\
\midrule
\multicolumn{8}{@{}l}{\textbf{France}} \\
\midrule
\multicolumn{8}{@{}l}{\textit{First lockdown}} \\
\midrule
Mental Health & $\Mrhy$ & Effective active hours & Mobile & 0.738~[0.281,~1.195] & 0.002 & 0.003 & 108 \\
\cmidrule(l){2-8}
 & $\MrhyAct$ & Effective active hours (Entertainment) & Mobile & 0.885~[0.358,~1.413] & 0.001 & 0.014 & 106 \\
 & $\MrhyAct$ & Effective active hours (Productivity) & Desktop & 0.418~[0.166,~0.669] & 0.001 & 0.016 & 438 \\
\addlinespace
Financial Strain & $\Mrhy$ & Effective active hours & Mobile & 0.355~[0.046,~0.663] & 0.024 & 0.048 & 106 \\
\cmidrule(l){2-8}
 & $\MrhyAct$ & Effective active hours (Entertainment) & Mobile & 0.552~[0.206,~0.899] & 0.002 & 0.025 & 104 \\
 & $\MrhyAct$ & Effective active hours (Games) & Desktop & 0.351~[0.119,~0.583] & 0.003 & 0.042 & 298 \\
\addlinespace
Sleep & $\MrhyAct$ & Night share (Social communication) & Desktop & $-$0.426~[$-$0.695,~$-$0.157] & 0.002 & 0.018 & 255 \\
 & $\MrhyAct$ & Night share (Productivity) & Desktop & $-$0.452~[$-$0.745,~$-$0.158] & 0.003 & 0.018 & 258 \\
 & $\MrhyAct$ & Night share (Shopping) & Desktop & $-$0.312~[$-$0.529,~$-$0.095] & 0.005 & 0.023 & 258 \\
\addlinespace
Lonely & $\Mvol$ & Time per active day & Desktop & 0.151~[0.023,~0.279] & 0.021 & 0.021 & 433 \\
\cmidrule(l){2-8}
 & $\MrhyAct$ & Effective active hours (Shopping) & Desktop & 0.346~[0.176,~0.516] & $<$0.001 & $<$0.001 & 433 \\
 & $\MrhyAct$ & Effective active hours (Productivity) & Desktop & 0.256~[0.115,~0.397] & $<$0.001 & 0.003 & 433 \\
 & $\MrhyAct$ & Effective active hours (Information seeking) & Desktop & 0.218~[0.074,~0.363] & 0.003 & 0.014 & 433 \\
\midrule
\multicolumn{8}{@{}l}{\textit{COVID year}} \\
\midrule
Mental Health & $\MrhyAct$ & Effective active hours (Shopping) & Desktop & 0.431~[0.166,~0.697] & 0.002 & 0.021 & 474 \\
 & $\MrhyAct$ & Effective active hours (Productivity) & Desktop & 0.374~[0.110,~0.637] & 0.005 & 0.038 & 474 \\
\addlinespace
Financial Strain & $\Mrhy$ & Night share & Mobile & $-$0.248~[$-$0.447,~$-$0.050] & 0.014 & 0.029 & 167 \\
\cmidrule(l){2-8}
 & $\MrhyAct$ & Night share (Social communication) & Mobile & $-$0.301~[$-$0.472,~$-$0.130] & $<$0.001 & 0.008 & 167 \\
\addlinespace
Sleep & \multicolumn{7}{l}{\textit{No significant associations}} \\
\addlinespace
Lonely & $\Mrhy$ & Effective active hours & Desktop & 0.175~[0.023,~0.327] & 0.024 & 0.047 & 469 \\
\end{longtable}
\endgroup

\clearpage

\subsection{Regression Tables}

% \subsubsection{First Lockdown}

% \input{latex_regression_tables/pooled_first_lockdown_country_regression_tables}

% \clearpage

% \input{latex_regression_tables/pooled_full_year_country_regression_tables}

\subsection{Behavioral dynamic response construction and descriptive statistics}
\label{app:trajectory_construction}

Weekly behavioral trajectories were constructed separately for each
participant, device, year, and activity category, including overall
digital activity. Recorded active time was aggregated by calendar
day, with zero activity assigned to days without recorded visits.
Daily activity was log-transformed using $\log(1+x)$, where $x$
denotes active time in seconds for desktop and minutes for mobile.

For each year, the individual pre-lockdown baseline was calculated
as the mean daily log-transformed activity from 1 February until
the day preceding the country-specific lockdown date (22 March
in Germany and 17 March in France). Post-lockdown onset activity was
aggregated into consecutive seven-day intervals, retaining only
complete weeks available in both years.

Seasonality-adjusted weekly displacement was calculated as

\begin{equation}
D_{iw} =
(\bar{\ell}_{i,2020,w}-B_{i,2020})
-
(\bar{\ell}_{i,2019,w}-B_{i,2019}),
\end{equation}

where $\bar{\ell}_{i,y,w}$ denotes mean daily log-transformed
activity in relative week $w$ of year $y$, and $B_{i,y}$ denotes
the corresponding year-specific pre-lockdown baseline.
Week 0 represents the first seven days following lockdown onset.

Four measures were derived from each seasonality-adjusted
trajectory to characterize the magnitude, timing, direction,
and persistence of behavioral responses
(Table~\ref{tab:trajectory_definitions}).

The overall trajectory sample comprised 804 desktop participants
(366 in Germany and 438 in France) and 238 mobile participants
(130 in Germany and 108 in France). Activity-specific analyses
included participants with positive recorded activity in the
corresponding category in either 2019 or 2020 and valid
trajectory measures.

\begin{table*}[!t]
\centering
\footnotesize
\setlength{\tabcolsep}{5pt}
\renewcommand{\arraystretch}{1.3}
\caption{Definitions of seasonality-adjusted behavioral
response-dynamics measures.}
\label{tab:trajectory_definitions}

\begin{tabular}{
    p{0.17\textwidth}
    p{0.23\textwidth}
    p{0.37\textwidth}
    p{0.13\textwidth}
}
\toprule
\textbf{Measure} &
\textbf{Definition} &
\textbf{Interpretation} &
\textbf{Units} \\
\midrule

Peak magnitude &
$P_i=\max_w |D_{iw}|$ &
Largest absolute seasonality-adjusted displacement,
irrespective of direction. &
Log-activity units \\

Time to peak &
$T_i=\arg\max_w |D_{iw}|$ &
Relative week in which the largest absolute
displacement occurred. &
Weeks \\

Late displacement &
$L_i=\frac{D_{i,W-1}+D_{i,W}}{2}$ &
Mean signed displacement during the final two complete
weeks, indicating the direction and magnitude of
remaining seasonality-adjusted change. &
Log-activity units \\

Post-peak return &
$R_i=\frac{P_i-|L_i|}{P_i}$ &
Proportion of peak displacement no longer present
towards the end of the observation period. &
Proportion \\

\bottomrule
\end{tabular}

\par\vspace{3pt}
\begin{minipage}{\textwidth}
\footnotesize
\textit{Note.}
$D_{iw}$ denotes the seasonality-adjusted weekly
log-activity displacement for participant $i$ in week $w$.
$W$ denotes the final complete matched week.
Week 0 corresponds to the first seven days following
lockdown onset. Peak magnitude is non-negative.
Post-peak return ranges from 0 to 1 when defined;
values are treated as missing when $P_i\leq10^{-10}$.
Higher post-peak return indicates a smaller remaining
absolute displacement relative to peak magnitude,
rather than a faster recovery rate or improvement
in psychosocial well-being.
\end{minipage}
\end{table*}

Descriptive statistics of the four overall response-dynamics
measures are presented in Table~\ref{tab:trajectory_descriptive}.
The median time to peak was week 3 across all country--device
samples, while mean post-peak return ranged from 0.503 to 0.545.
Mean late displacement was positive on desktop and closer to
zero on mobile in both countries. However, the distributions
of late displacement indicated substantial individual variation,
including both positive and negative responses.

The final overall trajectory sample comprised 804 desktop participants (366 Germany; 438 France) and 238 mobile participants (130 Germany; 108 France) with complete values for all four trajectory measures. Activity-specific sample sizes varied according to observed browsing activity and the availability of eligible matched weeks. All subsequent analyses used seasonality-adjusted trajectories.

\begin{table*}[!t]
\centering
\footnotesize
\setlength{\tabcolsep}{6pt}
\renewcommand{\arraystretch}{1.15}

\caption{Descriptive statistics of overall seasonality-adjusted
behavioral response-dynamics measures by country and device
during the first lockdown.}
\label{tab:trajectory_descriptive}

\begin{tabular}{lllrrr}
\toprule
\textbf{Country} &
\textbf{Device} &
\textbf{Measure} &
\textbf{$N$} &
\textbf{Mean (SD)} &
\textbf{Median [Q1, Q3]} \\
\midrule

Germany & Desktop & Peak magnitude
& 366 & 3.810 (2.528) & 3.382 [1.782, 5.458] \\
& & Time to peak
& 366 & 2.787 (1.721) & 3.000 [1.000, 4.000] \\
& & Late displacement
& 366 & 0.606 (2.711) & 0.443 [$-0.466$, 2.000] \\
& & Post-peak return
& 366 & 0.503 (0.272) & 0.494 [0.281, 0.718] \\

\addlinespace

& Mobile & Peak magnitude
& 130 & 1.811 (1.337) & 1.347 [0.770, 2.450] \\
& & Time to peak
& 130 & 2.785 (1.787) & 3.000 [1.000, 4.000] \\
& & Late displacement
& 130 & 0.022 (1.342) & 0.026 [$-0.465$, 0.592] \\
& & Post-peak return
& 130 & 0.520 (0.275) & 0.491 [0.299, 0.767] \\

\midrule

France & Desktop & Peak magnitude
& 438 & 4.018 (2.713) & 3.545 [1.797, 5.791] \\
& & Time to peak
& 438 & 3.221 (2.024) & 3.000 [1.000, 5.000] \\
& & Late displacement
& 438 & 0.932 (2.709) & 0.598 [$-0.210$, 2.041] \\
& & Post-peak return
& 438 & 0.533 (0.280) & 0.524 [0.321, 0.771] \\

\addlinespace

& Mobile & Peak magnitude
& 108 & 2.133 (1.777) & 1.551 [0.831, 2.593] \\
& & Time to peak
& 108 & 3.287 (2.101) & 3.000 [1.000, 5.000] \\
& & Late displacement
& 108 & 0.099 (1.731) & 0.105 [$-0.349$, 0.656] \\
& & Post-peak return
& 108 & 0.545 (0.289) & 0.535 [0.276, 0.794] \\

\bottomrule
\end{tabular}

\par\vspace{3pt}
\begin{minipage}{\textwidth}
\footnotesize
\textit{Note.}
Measures are reported on their original scales, prior to
standardization. Peak magnitude and late displacement are
expressed in log-activity units, time to peak in weeks
(with week 0 representing the first complete seven-day
interval following lockdown onset), and post-peak return
as a proportion between 0 and 1.
SD denotes standard deviation; Q1 and Q3 denote the
25th and 75th percentiles, respectively.
No missing values were observed for the four overall
response-dynamics measures within these samples.
\end{minipage}
\end{table*}

\clearpage

\subsection{Behavioral response profiles and clustering}
\label{app:response_profiles}

Behavioral response profiles were identified using k-means
clustering of the four seasonality-adjusted response-dynamics
measures. Measures were standardized to zero mean and unit
variance separately within each country, device, and activity
category, including overall digital activity.

Clustering was performed for groups containing at least
30 participants with complete trajectory measures and at least
three distinct standardized feature vectors. Three clusters
were specified ($k=3$), using 50 initializations and a fixed
random seed of 42.

Cluster classifications were based on the ratio of absolute
mean late displacement to mean peak magnitude:

\begin{equation}
r_c = \frac{|\bar{L}_c|}{\bar{P}_c},
\end{equation}

where $\bar{L}_c$ and $\bar{P}_c$ denote the mean late
displacement and peak magnitude of cluster $c$, respectively.
Clusters with $r_c<0.40$ were classified as limited/transient
responses. Remaining clusters were classified as persistent
increases or persistent decreases according to the sign
of their mean late displacement.

When multiple clusters received the same classification,
they were retained as distinct subtypes rather than merged.
Subtype numbering was determined by ascending mean peak
magnitude, with mean time to peak used to resolve ties.
Directional descriptions (increase-like or decrease-like)
were based on the sign of mean late displacement and did
not alter the original cluster classifications.

Table~\ref{tab:overall_response_profiles} presents the
distribution and mean trajectory measures of the overall
behavioral response profiles. Clustering was performed
independently within each country; pooled regression analyses
used these original profile assignments without reclustering.

\begin{table*}[!t]
\centering
\footnotesize
\setlength{\tabcolsep}{4pt}
\renewcommand{\arraystretch}{1.15}
\caption{Distribution and characteristics of overall behavioral
response profiles by country and device.}
\label{tab:overall_response_profiles}

\resizebox{\textwidth}{!}{%
\begin{tabular}{lllrrrrr}
\toprule
\textbf{Country} &
\textbf{Device} &
\textbf{Response profile} &
\textbf{$N$ (\%)} &
\textbf{Peak magnitude} &
\textbf{Time to peak} &
\textbf{Late displacement} &
\textbf{Post-peak return} \\
\midrule

Germany & Desktop & Limited/transient, subtype 1
& 128 (35.0) & 3.091 & 4.047 & -1.072 & .328 \\
& & Limited/transient, subtype 2
& 158 (43.2) & 3.196 & 1.468 & .197 & .730 \\
& & Persistent increase
& 80 (21.9) & 6.171 & 3.375 & 4.100 & .333 \\

\addlinespace
& Mobile & Limited/transient
& 61 (46.9) & 1.647 & 1.262 & -.049 & .741 \\
& & Persistent increase
& 53 (40.8) & 1.535 & 4.170 & .792 & .323 \\
& & Persistent decrease
& 16 (12.3) & 3.347 & 4.000 & -2.256 & .329 \\

\midrule

France & Desktop & Limited/transient, subtype 1
& 141 (32.2) & 2.781 & 4.872 & -.446 & .363 \\
& & Limited/transient, subtype 2
& 222 (50.7) & 3.781 & 1.802 & .374 & .731 \\
& & Persistent increase
& 75 (17.1) & 7.045 & 4.320 & 5.174 & .267 \\

\addlinespace
& Mobile & Limited/transient
& 59 (54.6) & 1.579 & 2.034 & .000 & .754 \\
& & Persistent increase
& 39 (36.1) & 2.219 & 4.641 & 1.174 & .286 \\
& & Persistent decrease
& 10 (9.3) & 5.062 & 5.400 & -3.507 & .317 \\

\bottomrule
\end{tabular}%
}

\par\vspace{3pt}
\begin{minipage}{\textwidth}
\footnotesize
\textit{Note.}
Percentages are calculated within each country and device.
Values for the four response-dynamics measures represent
cluster means on their original scales, rather than
standardized clustering scores.
Clusters were fitted independently within each country
and device. Subtypes represent distinct clusters sharing
the same descriptive classification.
\end{minipage}
\end{table*}
\clearpage

\subsection{Primary regression models}
\label{app:response_primary_models}

Table~\ref{tab:response_primary_results} presents associations
between behavioral response dynamics, response profiles,
and psychosocial outcomes during the first lockdown.
Overall models adjusted for changes in total usage volume,
whereas individual activity-specific models adjusted for
changes in the corresponding activity volume.

Associations with $P_{\mathrm{FDR}}<.10$ are reported for
pooled and country-specific analyses. No associations
involving overall response profiles or pooled
activity-specific response profiles met this threshold.

\begin{table*}[!t]
\centering
\footnotesize
\setlength{\tabcolsep}{3pt}
\renewcommand{\arraystretch}{1.1}

\caption{Associations between behavioral response dynamics,
response profiles, and psychosocial outcomes during the
first lockdown in pooled and country-specific primary models
($P_{\mathrm{FDR}}<.10$).
A dagger indicates $.05\leq P_{\mathrm{FDR}}<.10$.}
\label{tab:response_primary_results}

\resizebox{\textwidth}{!}{%
\begin{tabular}{@{}
>{\raggedright\arraybackslash}p{0.07\textwidth}
>{\raggedright\arraybackslash}p{0.13\textwidth}
>{\raggedright\arraybackslash}p{0.125\textwidth}
>{\raggedright\arraybackslash}p{0.235\textwidth}
lrrr@{}}
\toprule

\textbf{Device} &
\textbf{Model} &
\textbf{Outcome} &
\textbf{Predictor} &
\textbf{$\beta$ [95\% CI]} &
\textbf{$P$} &
\textbf{$P_{\mathrm{FDR}}$} &
\textbf{$N$} \\
\midrule

\multicolumn{8}{@{}l}{\textbf{Pooled analyses}} \\

Mobile & $M_{\mathrm{traj}}^{\mathrm{act}}$ &
Financial strain &
Post-peak return (\textbf{Games}) &
$-0.279$ $[-0.464,-0.094]$ & .003 & .045 & 200 \\

Mobile & $M_{\mathrm{traj}}^{\mathrm{act}}$ &
Financial strain &
Time to peak (\textbf{Shopping}) &
$0.305$ $[0.102,0.508]$ & .003 & .045 & 233 \\

\midrule
\multicolumn{8}{@{}l}{\textbf{Germany}} \\

Desktop & $M_{\mathrm{traj}}$ &
Mental-health impact &
Peak magnitude (Overall) &
$0.374$ $[0.060,0.687]$ & .019 & .078$^{\dagger}$ & 366 \\

Mobile & $M_{\mathrm{traj}}$ &
Sleep impact &
Late displacement (Overall) &
$0.727$ $[0.113,1.340]$ & .020 & .081$^{\dagger}$ & 75 \\

Mobile & $M_{\mathrm{traj}}^{\mathrm{act}}$ &
Financial strain &
Post-peak return (\textbf{Games}) &
$-0.409$ $[-0.654,-0.164]$ & .001 & .030 & 109 \\

Desktop & $M_{\mathrm{profile}}^{\mathrm{act}}$ &
Sleep impact &
Limited/transient (increase-like) vs reference
(\textbf{Hedonic}) &
$1.574$ $[0.584,2.563]$ & .002 & .026 & 126 \\

Mobile & $M_{\mathrm{profile}}^{\mathrm{act}}$ &
Financial strain &
Persistent increase vs limited/transient
(\textbf{Games}) &
$1.413$ $[0.554,2.272]$ & .001 & .018 & 109 \\

Mobile & $M_{\mathrm{profile}}^{\mathrm{act}}$ &
Loneliness &
Limited/transient (decrease-like) vs reference
(\textbf{Information seeking}) &
$0.710$ $[0.194,1.227]$ & .007 & .099$^{\dagger}$ & 129 \\

\midrule
\multicolumn{8}{@{}l}{\textbf{France}} \\

Mobile & $M_{\mathrm{traj}}$ &
Sleep impact &
Time to peak (Overall) &
$0.922$ $[0.182,1.662]$ & .015 & .058$^{\dagger}$ & 65 \\

Desktop & $M_{\mathrm{traj}}^{\mathrm{act}}$ &
Loneliness &
Post-peak return (\textbf{Information seeking}) &
$0.247$ $[0.097,0.398]$ & .001 & .036 & 433 \\

Mobile & $M_{\mathrm{traj}}^{\mathrm{act}}$ &
Mental-health impact &
Late displacement (\textbf{Shopping}) &
$0.627$ $[0.210,1.044]$ & .003 & .090$^{\dagger}$ & 107 \\

Desktop & $M_{\mathrm{profile}}^{\mathrm{act}}$ &
Mental-health impact &
Persistent decrease vs limited/transient
(\textbf{Shopping}) &
$-1.001$ $[-1.675,-0.328]$ & .004 & .050 & 438 \\

Desktop & $M_{\mathrm{profile}}^{\mathrm{act}}$ &
Loneliness &
Persistent increase vs limited/transient
(\textbf{Social communication}) &
$0.556$ $[0.163,0.950]$ & .006 & .078$^{\dagger}$ & 431 \\

\bottomrule
\end{tabular}%
}

\par\vspace{3pt}
\begin{minipage}{\textwidth}
\footnotesize
\textit{Note.}
$M_{\mathrm{traj}}$: overall continuous response-dynamics models;
$M_{\mathrm{traj}}^{\mathrm{act}}$: individual activity-specific
continuous response-dynamics models;
$M_{\mathrm{profile}}^{\mathrm{act}}$: individual activity-specific
response-profile models.
Estimates use HC3-robust standard errors.
All models adjust for gender and age group, with additional
adjustment for country in pooled analyses.
Overall models control for changes in total usage volume,
and activity-specific models control for changes in the
corresponding activity volume.
$P_{\mathrm{FDR}}$ denotes Benjamini--Hochberg-adjusted
$P$ values, calculated separately by outcome, device,
geographical scope, feature family, and model specification.
For activity-specific models, correction was applied across
behavioral coefficients from the seven activity categories.
Profile contrasts are relative to the fitted reference profile.
Significance classifications are based on unrounded adjusted
$P$ values. Supplementary joint models and additional pairwise
comparisons are reported separately.
\end{minipage}
\end{table*}

\clearpage

\subsection{Supplementary joint activity-specific models}
\label{app:response_joint_models}

Supplementary analyses examined associations between
psychosocial outcomes and behavioral responses across
multiple activity categories simultaneously. Unlike the
primary activity-specific models, which considered each
activity separately and adjusted for its corresponding
usage-volume change, joint models included behavioral
predictors across the seven activity categories and
adjusted for changes in overall usage volume.

Continuous response-dynamics measures and categorical
response profiles were examined in separate models.
Continuous models included indicators of activity-specific
trajectory eligibility, while profile models distinguished
participants without eligible trajectories or assigned
response profiles.

Of the 24 intended models for each feature family,
15 were successfully estimated. Models that did not
satisfy the sample-size or model-rank requirements were
excluded. In particular, country-specific mobile joint
models and pooled mobile models for sleep impact could
not be estimated under these requirements.

Five associations met the threshold of
$P_{\mathrm{FDR}}<.10$ in the supplementary joint models
(Table~\ref{tab:response_joint_results}).
Three profile associations observed in the primary
activity-specific models were also observed in the
corresponding joint models: hedonic activity and sleep
impact in Germany, and shopping and social communication
with mental-health impact and loneliness, respectively,
in France.

The joint continuous models additionally identified
positive associations between post-peak return in desktop
information seeking and financial strain in both pooled
and France-specific analyses. These supplementary
associations should be interpreted in light of the
different predictor sets, volume controls, and analytic
samples used in the joint and primary models.

\begin{table*}[!t]
\centering
\footnotesize
\setlength{\tabcolsep}{3pt}
\renewcommand{\arraystretch}{1.1}

\caption{Associations between behavioral response dynamics,
response profiles, and psychosocial outcomes during the first
lockdown in supplementary joint activity-specific models
($P_{\mathrm{FDR}}<.10$).
A dagger indicates $.05\leq P_{\mathrm{FDR}}<.10$.}
\label{tab:response_joint_results}

\resizebox{\textwidth}{!}{%
\begin{tabular}{@{}
>{\raggedright\arraybackslash}p{0.07\textwidth}
>{\raggedright\arraybackslash}p{0.13\textwidth}
>{\raggedright\arraybackslash}p{0.125\textwidth}
>{\raggedright\arraybackslash}p{0.235\textwidth}
lrrr@{}}
\toprule

\textbf{Device} &
\textbf{Model} &
\textbf{Outcome} &
\textbf{Predictor} &
\textbf{$\beta$ [95\% CI]} &
\textbf{$P$} &
\textbf{$P_{\mathrm{FDR}}$} &
\textbf{$N$} \\
\midrule

\multicolumn{8}{@{}l}{\textbf{Pooled analyses}} \\

Desktop & $M_{\mathrm{traj}}^{\mathrm{joint}}$ &
Financial strain &
Post-peak return (\textbf{Information seeking}) &
$0.206$ $[0.082,0.330]$ & .001 & .032 & 789 \\

\midrule
\multicolumn{8}{@{}l}{\textbf{Germany}} \\

Desktop & $M_{\mathrm{profile}}^{\mathrm{joint}}$ &
Sleep impact &
Limited/transient (increase-like) vs reference
(\textbf{Hedonic}) &
$1.754$ $[0.734,2.774]$ & .001 & .011 & 198 \\

\midrule
\multicolumn{8}{@{}l}{\textbf{France}} \\

Desktop & $M_{\mathrm{traj}}^{\mathrm{joint}}$ &
Financial strain &
Post-peak return (\textbf{Information seeking}) &
$0.319$ $[0.136,0.502]$ & $<.001$ & .018 & 431 \\

Desktop & $M_{\mathrm{profile}}^{\mathrm{joint}}$ &
Mental-health impact &
Persistent decrease vs limited/transient
(\textbf{Shopping}) &
$-1.153$ $[-1.806,-0.500]$ & $<.001$ & .008 & 438 \\

Desktop & $M_{\mathrm{profile}}^{\mathrm{joint}}$ &
Loneliness &
Persistent increase vs limited/transient
(\textbf{Social communication}) &
$0.595$ $[0.168,1.023]$ & .006 & .089$^{\dagger}$ & 433 \\

\bottomrule
\end{tabular}%
}

\par\vspace{3pt}
\begin{minipage}{\textwidth}
\footnotesize
\textit{Note.}
$M_{\mathrm{traj}}^{\mathrm{joint}}$ denotes supplementary
joint activity-specific continuous response-dynamics models,
and $M_{\mathrm{profile}}^{\mathrm{joint}}$ denotes
supplementary joint activity-specific response-profile models.
Models simultaneously include behavioral predictors across
activity categories and adjust for changes in overall usage
volume, gender, and age group, with additional adjustment
for country in pooled analyses.
Estimates use HC3-robust standard errors.
Benjamini--Hochberg correction was applied across behavioral
coefficients within each outcome, device, geographical scope,
and feature family, separately from the primary models.
Profile coefficients represent contrasts relative to the
fitted reference profile.
\end{minipage}
\end{table*}

\subsection{Additional pairwise response-profile comparisons}
\label{app:response_pairwise}

Additional pairwise comparisons were conducted between
behavioral response profiles using HC3-robust linear
contrasts from the primary profile regression models.
These comparisons included both contrasts involving the
reference profile and contrasts between non-reference
profiles.

Benjamini--Hochberg correction was applied across all
unique profile comparisons within each outcome, device,
geographical scope, feature family, and model specification.
For activity-specific models, correction included comparisons
across the seven activity categories.

Of the 710 estimable pairwise comparisons, three met
the threshold of $P_{\mathrm{FDR}}<.10$
(Table~\ref{tab:response_pairwise_results}).
All three corresponded to associations identified in the
primary reference-profile models. No additional contrasts
between non-reference profiles met this threshold.

\begin{table*}[!t]
\centering
\footnotesize
\setlength{\tabcolsep}{3pt}
\renewcommand{\arraystretch}{1.15}

\caption{Pairwise comparisons between behavioral response
profiles during the first lockdown
($P_{\mathrm{FDR}}<.10$).
A dagger indicates $.05\leq P_{\mathrm{FDR}}<.10$.}
\label{tab:response_pairwise_results}

\resizebox{\textwidth}{!}{%
\begin{tabular}{@{}
ll
>{\raggedright\arraybackslash}p{0.12\textwidth}
>{\raggedright\arraybackslash}p{0.27\textwidth}
lrrr@{}}
\toprule

\textbf{Country} &
\textbf{Device} &
\textbf{Outcome} &
\textbf{Profile contrast} &
\textbf{$\beta$ [95\% CI]} &
\textbf{$P$} &
\textbf{$P_{\mathrm{FDR}}$} &
\textbf{$N$} \\
\midrule

Germany & Desktop &
Sleep impact &
Limited/transient subtype 1 vs subtype 3
(\textbf{Hedonic}) &
$-1.574$ $[-2.563,-0.584]$ & .002 & .038 & 126 \\

Germany & Mobile &
Financial strain &
Limited/transient vs persistent increase
(\textbf{Games}) &
$-1.413$ $[-2.272,-0.554]$ & .001 & .027 & 109 \\

France & Desktop &
Mental-health impact &
Limited/transient vs persistent decrease
(\textbf{Shopping}) &
$1.001$ $[0.328,1.675]$ & .004 & .075$^{\dagger}$ & 438 \\

\bottomrule
\end{tabular}%
}

\par\vspace{3pt}
\begin{minipage}{\textwidth}
\footnotesize
\textit{Note.}
Coefficients represent adjusted differences between
the first and second profiles in each contrast.
Comparisons were derived from the primary activity-specific
profile models, adjusting for corresponding activity-volume
change, gender, and age group.
Estimates use HC3-robust linear contrasts.
Reference and non-reference comparisons were included
in the same multiple-testing correction families,
separately from the primary regression coefficients.
\end{minipage}
\end{table*}

% An appendix contains supplementary information that is not an essential part of the text itself but which may be helpful in providing a more comprehensive understanding of the research problem or it is information that is too cumbersome to be included in the body of the paper.

% %%=============================================%%
% %% For submissions to Nature Portfolio Journals %%
% %% please use the heading ``Extended Data''.   %%
% %%=============================================%%

% %%=============================================================%%
% %% Sample for another appendix section			       %%
% %%=============================================================%%

% %% \section{Example of another appendix section}\label{secA2}%
% %% Appendices may be used for helpful, supporting or essential material that would otherwise 
% %% clutter, break up or be distracting to the text. Appendices can consist of sections, figures, 
% %% tables and equations etc.

\end{document}